\documentclass[11pt]{article}
\pdfoutput=1
\usepackage[utf8]{inputenc}
\usepackage{multirow}
\usepackage{amsmath, amsfonts, amssymb}
\usepackage{array}
    \newcolumntype{C}[1]{>{\centering\arraybackslash}m{#1}}
\usepackage{comment}
\usepackage{graphicx}
\usepackage{pdflscape}
\usepackage{psfrag}
\usepackage{amsthm}
\usepackage{enumerate}
\usepackage{arydshln}
\usepackage{pifont}
\usepackage{ulem}
    
\usepackage{soul}
\usepackage{slashed}
\usepackage{subcaption}
\usepackage{mathrsfs}
\usepackage{ytableau}
\usepackage{rotating}
 \usepackage{a4wide}
  \usepackage{tikz}
  \usepackage{tikz-cd}
  \usetikzlibrary{shapes.geometric}
  \usepackage{tcolorbox}
  \usepackage[table]{xcolor}
  \usepackage{colortbl}
  \definecolor{dark-gray}{gray}{0.20}
  \definecolor{gray}{gray}{0.30}
  \definecolor{light-gray}{gray}{0.80}
  \definecolor{dark-red}{rgb}{0.7,0,0}
  \definecolor{dark-green}{rgb}{0.1,0.4,0}
  \definecolor{dark-blue}{rgb}{0.3,0.3,0.7}
  \definecolor{light-blue}{rgb}{0.8,0.8,1}
      \definecolor{swamp}{RGB}{240, 199, 197}
      
  \usepackage{pifont}

\usepackage{newunicodechar} 
\usepackage{setspace}

\usepackage{ifthen}
\renewcommand*{\arraystretch}{0.9}
\usepackage{longtable}

\definecolor{sym-green}{RGB}{190,225,190}
\definecolor{sym-yellow}{RGB}{255,235,191}

\newcommand{\gbox}[1]{%
    \tcbox[
        on line,
        colback=sym-green,
        colframe=sym-green,
        boxrule=0pt,
        arc=2pt,
        boxsep=2pt,
        left=1pt,right=1pt,
        top=2pt,bottom=2pt
    ]{$\displaystyle #1$}%
}

\newcommand{\ybox}[1]{%
    \tcbox[
        on line,
        colback=sym-yellow,
        colframe=sym-yellow,
        boxrule=0pt,
        arc=2pt,
        boxsep=2pt,
        left=1pt,right=1pt,
        top=2pt,bottom=2pt
    ]{$\displaystyle #1$}%
}

\newcommand{\be}{\begin{equation}}
\newcommand{\ee}{\end{equation}}
\newcommand{\bea}{\begin{eqnarray}}
\newcommand{\eea}{\end{eqnarray}}
\newcommand{\beqa}{\begin{eqnarray}}
\newcommand{\eeqa}{\end{eqnarray}}

\newcommand{\yes}{\ensuremath{\checkmark}}
\newcommand{\no}{\ensuremath{\times}}

\newcommand{\R}{\mathbf{R}}

\newcommand{\Z}{\mathbf{Z}}
\newcommand{\IS}{\mathbf{S}}
\def\ov{\overline}

\AtBeginDocument{

}

\numberwithin{equation}{section}

\usepackage{jheppub}

\usepackage{cleveref}

\hypersetup{
	colorlinks=true,
	linkcolor=dark-blue,
	citecolor=dark-red,
	urlcolor=dark-green,
	linktoc=page
}

\theoremstyle{definition}

\theoremstyle{remark}

\crefname{appendix}{Appendix}{Appendices}

\title{\centering The Art of Carving: \\Dynamics of non-supersymmetric heterotic branes \\from junctions of stable subcritical heterotic theories}
\author{Chiara Altavista$^1$,}
\author{Edoardo Anastasi$^1$,}
\author{Roberta Angius$^2$,}
\author{Angel Uranga$^1$,}
\author{Chuying Wang$^1$} 
\affiliation{$^1$ Instituto de F\'{i}sica Te\'{o}rica IFT-UAM/CSIC,
C/ Nicol\'{a}s Cabrera 13-15, 28049 Madrid, Spain}
\affiliation{$^2$II. Institut f\"ur Theoretische Physik, Univ. Hamburg,  Notkestrasse 9, 22607 Hamburg, Germany}

\emailAdd{chiara.altavista@estudiante.uam.es, edoardo.anastasi@ift.csic.es, roberta.angius@uni-hamburg.de, angel.uranga@csic.es, chuying.wang@ift.csic.es}
\abstract{We construct junctions of uncompactified string theories of different dimensions. In particular, we construct explicit junctions of non-tachyonic subcritical heterotic theories ending on 10d heterotic theories (both supersymmetric or not) or on other subcritical heterotics. These configurations provide explicit realizations of string cobordisms relating theories in different spacetime dimensions, as implied by the cobordism conjecture.The junctions also describe the gluing of the near horizon region of non-supersymmetric heterotic branes with the asymptotic spacetime of the 10d host theory (or of subcritical hosts). This provides new tools to study the dynamics and properties of these branes, in particular the brane content of non-supersymmetric 10d or subcritical heterotics, and the existence of configurations of branes ending on branes in a given host theory.

The junctions involving subcritical non-tachyonic heterotic branches are carved out by tachyon condensation from parent junctions involving 10 tachyonic heterotic branches. The analysis is carried out in terms of a generalization of worldsheet bordisms going up and down the RG flow. Our junctions allow to recover the known topological modular form (TMF) classes of the non-tachyonic (10d or subcritical) heterotics, and to extract those of the 10d tachyonic theories and of two additional 2d subcritical non-tachyonic heterotics, which are all found to be in the trivial TMF class.
}

\begin{document}
\emergencystretch 3em
\hypersetup{pageanchor=false}
\makeatletter
\let\old@fpheader\@fpheader
\preprint{IFT-26-198, ZMP-HH/26-46}

\makeatother

\maketitle

\hypersetup{
    pdftitle={},
    pdfauthor={},
    pdfsubject={}
}

\newcommand{\remove}[1]{\textcolor{red}{\sout{#1}}}

\newcommand{\red}[1][\text{(check)}]{\textcolor{red}{#1}}

\newcommand{\D}[1][\gamma]{\mathbf{D}_{\bf #1}}
\newcommand{\bvec}[1][\gamma]{\vec{b}_{\bf #1}}
\newcommand{\RFM}[2][T]{%
  \ifthenelse{\equal{#1}{T}}%
    {\frac{T^{#2}}{\Gamma}}%
    {\frac{\mathbb{R}^{#2}}{\mathcal{B}}}
}
\newcommand{\Tr}[2]{{\rm Tr_{\bf #1}}(#2)}
\newcommand{\TrB}[1]{\Tr{B}{#1}}
\newcommand{\TrF}[1]{\Tr{F}{#1}}
\newcommand{\Vcas}{V_{\text{Cas}}}

\section{Introduction}

The motivation of this work is two-fold. First, we launch an exploration of the cobordism conjecture for uncompactified string theories in different spacetime dimensions (i.e. involving critical 10d, but also subcritical, theories), via the construction of junctions of such theories. Second, we provide a new handle to study the non-supersymmetric branes of the 10d supersymmetric heterotic theories, in terms of junctions of the subcritical non-tachyonic heterotic strings describing their near-horizon regime and the asymptotic 10d host heterotic strings. Let us introduce these topics and our approach to them, in turns.

\subsection*{Cobordism junctions for string theories of different dimensions}

The cobordism conjecture \cite{McNamara:2019rup} (see \cite{Delgado:2026oec} for a recent review) states the triviality of all (suitably defined) cobordism charges of any consistent quantum gravity configuration, and predicts a rich set of spacetime dynamical configurations connecting different theories. Already in the simplest case of uncompactified string theories, the conjecture implies the existence of end of the world (ETW) boundaries where spacetime comes to an end (such as the Ho\v{r}ava-Witten wall of 11d M-theory \cite{Horava:1995qa,Horava:1996ma}, or the type I'  \cite{Polchinski:1995df} O8/D8 system in (possibly massive) 10d type IIA theory\footnote{Further dynamical realizations of cobordism ETW boundaries in a variety of settings can be found in \cite{Buratti:2021yia,Buratti:2021fiv,Angius:2022aeq,Blumenhagen:2022mqw,Angius:2022mgh,Angius:2023xtu,Blumenhagen:2023abk,Angius:2023uqk,Angius:2024zjv,Delgado:2023uqk,Calderon-Infante:2026ymy,Makridou:2026jzy}.}). The conjecture likewise predicts 9d interfaces separating different 10d string theories, such as the domain walls between 10d type IIA/IIB theories \cite{Heckman:2025wqd,Anastasi:2026cus,Torres:2026vxx}, or the 10d supersymmetric heterotics \cite{Altavista:2026aauw}. A general difficulty of these configurations in chiral theories is that the change of chirality (due to either the ETW boundary, or the domain wall) often requires strong coupling phenomena at the boundary/interface to gap the non-anomalous chiral sets of fields.

A further class of configurations, pioneered in \cite{Altavista:2026edv} and \cite{Tachikawa:2026top} (see also \cite{Altavista:2026brr}),  are junctions of different 10d string theories, and networks thereof \cite{Altavista:2026muc}. In such junctions, \cite{Altavista:2026edv} introduced a novel mechanism, dubbed chiral flow, in which different chiral fields of the theory in a branch flow onto chiral fields of different branches across the junction. Junctions with consistent chiral flow do not require strong coupling mechanisms to gap the chiral fields, and hence admit a reliable worldsheet description. In fact, a key technique in the construction of junctions in \cite{Altavista:2026edv} is a branched generalization of the worldsheet cobordisms connecting different theories by `going up and down the RG flow' in the 2d worldsheet theory \cite{Gaiotto:2019asa}. Based on its consistent chiral flow, \cite{Altavista:2026edv} proposed a 3-branch junction of 10d $E_8\times E_8$, the $Spin(32)/\Z_2$ and the $SO(16)\times SO(16)$ theories, which was immediately constructed in \cite{Tachikawa:2026top}. This construction involved the powerful modern understanding of bosonization/fermionization (in particular \cite{BoyleSmith:2023xkd}). One of the motivations of this work is to generalize this construction and explore the zoo of possible junctions of 10d heterotic strings, including the tachyonic ones. 

A further motivation for this work is the observation that the general validity of the cobordism conjecture leads to a novel striking prediction. There is a rich set of string theories in spacetime dimensions different from 10d, rendered consistent by the introduction of a suitable linear dilaton background (spacelike for subcritical theories in less than 10d, or timelike for supercritical theories in more than 10d). Since these are consistent quantum gravity theories, the cobordism conjecture implies the existence of non-trivial configurations relating them to the 10d critical theories\footnote{In fact, the lightlike tachyon condensation processes initiated in \cite{Hellerman:2006hf,Hellerman:2006ff,Hellerman:2007fc,Hellerman:2007ym,Hellerman:2007zz,Hellerman:2008wp,Hellerman:2010dv}
(see also \cite{Berasaluce-Gonzalez:2013sna,Garcia-Etxebarria:2014txa,Garcia-Etxebarria:2015ota,Angius:2022mgh} for later developments) can be regarded as the construction of domain walls between supercritical and 10d theories.}, and among themselves.

In this work we explore the construction of junctions of string theories in different dimensions, with particular emphasis on junctions of subcritical\footnote{Even though we will not work this out explicitly, the same techniques can be used to describe junctions involving branches of subcritical tachyonic heterotics, or of supercritical heterotics.} non-tachyonic heterotic theories among themselves, or junctions of such subcritical theories ending on 10d heterotics (supersymmetric or not, tachyonic or not). This largely enhances the set of junctions of heterotic theories in their maximal dimension, and realizes explicit cobordism relations among theories in different dimensions. While a full classification lies beyond the scope of this work, we present explicit constructions for a broad class of junctions of several distinct types.

Our technique to build such junctions is rooted in the realization in \cite{Kaidi:2020jla} (see also \cite{Hellerman:2007zz} for an early model) that non-tachyonic subcritical heterotic theories can be regarded as the endpoints of closed tachyon condensation in 10d tachyonic heterotics. Hence, our strategy to build junctions involving subcritical non-tachyonic branches is as follows. First, we start by using the construction in \cite{Tachikawa:2026top} to realize junctions of 10d heterotics, with one or several tachyonic branches; this leads to a fairly large set of junctions of 10d heterotic theories (supersymmetric or not, tachyonic or not), which is already an interesting result. We subsequently use tachyon condensation on one or several tachyonic branches to {\bf carve out} junctions of non-tachyonic subcritical heterotics (among themselves or with 10d heterotics). This leads to a rich zoo of junctions of heterotic theories of different dimensions. A spin-off of this approach is that it answers a question posed in \cite{Altavista:2026edv}, about the fate of tachyon condensation on tachyonic branches in junctions of 10d heterotics.

\subsection*{Heterotic branes from junctions}

The second motivation for this work is to use the above constructed junctions to provide new tools to describe the non-supersymmetric branes of the 10d supersymmetric heterotics \cite{Kaidi:2023tqo, Kaidi:2024cbx}, and to construct generalizations thereof. 

\begin{figure}[htb]
\begin{center}
\includegraphics[scale=.35]{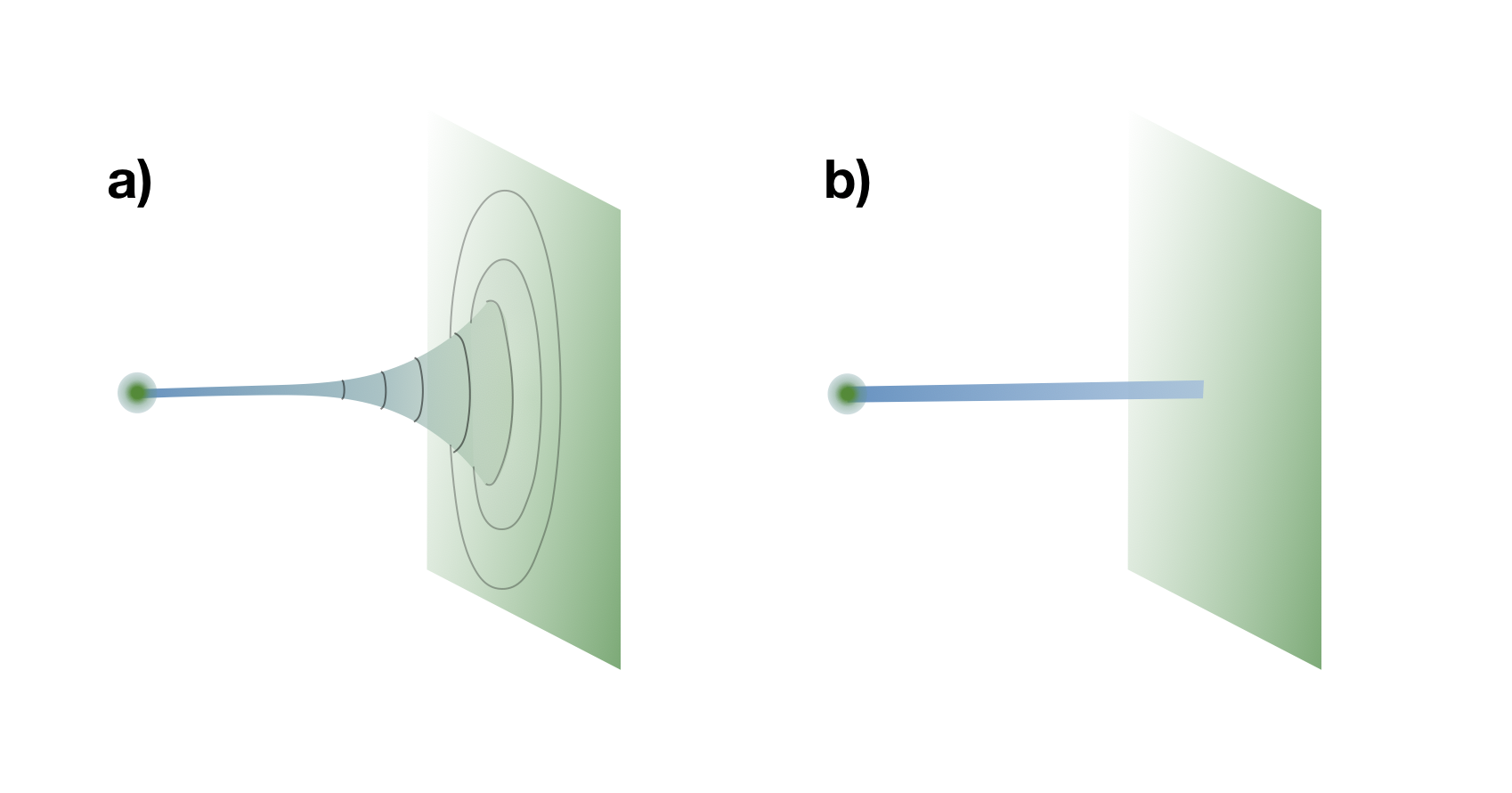}
\caption{\small a) The near horizon region of a heterotic brane, glued to the asymptotic 10d spacetime. b) Its description in terms of a junction of a subcritical non-tachyonic heterotic theory ending on a 10d host theory.}
\label{fig:near-horizon}
\end{center}
\end{figure}

The argument supporting that junctions are a useful technique is the following. The near-horizon limit of such branes admits a worldsheet description in terms of subcritical non-tachyonic heterotics \cite{Kaidi:2023tqo, Kaidi:2024cbx}. This is depicted in Figure \ref{fig:near-horizon}a, where we show its near-horizon region glued to the asymptotical 10d spacetime. Our proposal is that this configuration admits a description in terms of a junction of a subcritical non-tachyonic heterotic theory ending on a 10d host theory, see Figure \ref{fig:near-horizon}b. The relation between these two pictures is similar to the description of a brane ending on a higher-dimensional brane as a bion spike in the worldvolume theory of the latter \cite{Callan:1997kz}; the difference is that in the present case we have a similar phenomenon for full string theories, not embedded in any ambient theory.

We thus make the remarkable proposal that branes in host heterotic theories can be described as junctions of the corresponding subcritical non-tachyonic heterotic ending on the host heterotic theory. This provides a new handle on the properties of such branes. Indeed, a difficulty of the description in \cite{Kaidi:2023tqo, Kaidi:2024cbx} is that it is restricted to the near-horizon limit, and therefore does not allow for the computation of some brane properties, in particular their tension. Our description in terms of junctions provides a natural framework to address this, since it captures not only the near-horizon region but also its gluing to the asymptotically flat 10d spacetime

A further implication of our proposal is that it can be generalized for host theories beyond the 10d supersymmetric heterotics, by using our large class of junctions of subcritical heterotics among themselves or ending on a 10d host (supersymmetric or not, tachyonic or not). Indeed, the general lesson is that, in the junction of a non-tachyonic heterotic ending on a higher-dimensional (e.g. 10d) host theory, the boundary of the former is associated to a brane in the latter. This allows us to derive several new results: First, we characterize the brane content in the different heterotic string theories, recovering it for the 10d supersymmetric theories, and generalizing it to the 10d $SO(16)\times SO(16)$ theory and the 10d tachyonic heterotics, as well as the subcritical non-tachyonic heterotics themselves. Second, we map junctions of subcritical non-tachyonic heterotics into junctions of branes in a host heterotic theory (admitting those branes). This provides important information about the dynamics and worldvolume theory on these branes.

\subsection*{The TMF side of the story}

The above junctions of 10d and of subcritical heterotics also have interesting formal implications. There is growing evidence that the deformation classes of 2d $(0,1)$ theories (which characterize which heterotics can be related by a cobordism describable using a worldsheet description) correspond to the topological modular form (TMF) classes (the so-called Segal-Stolz-Teichner proposal \cite{Segal89,Segal07,Stolz:2004,Stolz:2011zj}), see e.g. \cite{Gaiotto:2018ypj,Gaiotto:2019asa,Gaiotto:2019gef,Tachikawa:2021mvw,Tachikawa:2021mby,Tachikawa:2023nne,Tachikawa:2023lwf,Tachikawa:2024ucm,Saxena:2024eil,Kaidi:2024cbx,Tachikawa:2026top}, and \cite{tachikawa-lectures} for a review. This has allowed to characterize the relation between the TMF classes of the three non-tachyonic heterotic theories \cite{Tachikawa:2024ucm}. Concretely, the difference of classes of the two 10d supersymmetric heterotics is equal to the class of the $SO(16)\times SO(16)$ theory, and is associated to the generator of the TMF group $A_{-32}\equiv\Z_3$. Also, the classes of several subcritical non-tachyonic heterotics have been argued in \cite{Kaidi:2024cbx} to correspond to the generator of the TMF groups $A_{-31}$, $A_{-32}$, $A_{-28}$, which are all given by $\Z_2$, reproducing the $\Z_2$ charges of the corresponding branes. 

As described in \cite{Tachikawa:2026top} in the context of the 10d non-tachyonic heterotics, junctions admitting a worldsheet description realize relations among TMF classes of the participating theories. We extend this and check that our junctions are consistent with the TMF classes of the non-tachyonic 10d and subcritical heterotics. We moreover use our junctions to determine the TMF classes of the 10d tachyonic heterotics, and the two 2d subcritical non-tachyonic heterotics, not associated with heterotic branes, which contain `tachyons' which are massless in 2d. We find that the TMF classes of these theories (as well as those of any tachyonic theories in intermediate dimensions) are all trivial, as we also confirm by a direct argument relating the worldsheet theory to a 2d theory breaking supersymmetry spontaneously.

\subsection*{Organization of this paper}
 
The paper is organized as follows. In Section \ref{sec:review} we provide some background material. In section \ref{sec:nonsusy-heterotics} we review the non-supersymmetric 10d heterotics, the non-tachyonic subcritical heterotics, and their relation via closed tachyon condensation; in section \ref{sec:nonsusy-branes} we review non-supersymmetric branes in the 10d supersymmetric heterotics, and their interplay with the subcritical non-tachyonic heterotic theories; in section \ref{sec:tachikawa-construction} we review the construction of junctions in \cite{Tachikawa:2026top}. In Section \ref{sec:junctions-10d} we describe various kinds of junctions of three 10d heterotics, organized according to the theories on their branches. In section \ref{sec:junction-one-nonsusy-two-susy} we have one 10d tachyonic heterotic with two 10d supersymmetric heterotics; in section \ref{sec:junction-one-nonsusy-two-tachyonic} we have one 10d tachyonic heterotic and two identical 10d tachyonic heterotics of a different kind; in section \ref{sec:junction-one-nonsusy-two-so16} we have one 10d tachyonic heterotic and two 10d $SO(16)\times SO(16)$ theories; in section \ref{sec:triple-junctions} we have three identical 10d non-supersymmetric heterotics; in section \ref{sec:tmf-10d} we describe the implications for TMF classes of 10d heterotic theories.

In Section \ref{sec:junctions-subcritical} we describe tachyon condensation on one or several branches to carve out junctions of non-tachyonic subcritical heterotics. In section \ref{sec:tachyon-condensation-junction} we carve out junctions describing one non-tachyonic subcritical heterotic ending on a 10d heterotic theory (supersymmetric or not, tachyonic or not); in section \ref{sec:subcritical-subcritical} we carve out junctions describing non-tachyonic subcritical heterotic ending on another (higher-dimensional) non-tachyonic subcritical heterotic theory; in section \ref{sec:triple-junction-subcritical} we study tachyon condensation and find obstructions to maximally carve out triple junctions of certain non-tachyonic subcritical heterotics; in section \ref{sec:tmf-subcritical} we explain this in terms of the TMF classes of those non-tachyonic subcritical heterotics, and derive other TMF results; in section \ref{sec:alternative} we provide alternative descriptions of the junctions, in particular as being carved out of a single 10d tachyonic heterotic, or as directly constructed in their subcritical dimension, without the need to invoke tachyon condensation.

In Section \ref{sec:heterotic-branes} we describe the relations with charged heterotic branes. In section \ref{sec:branes-10d} we explain that a junction of a branch theory ending on a 10d host theory can be traded for a brane living on the latter theory. We use it to recover the non-supersymmetric brane content of the 10d supersymmetric heterotic theories, and to predict that of the 10d $SO(16)\times SO(16)$ theory, and of the 10d tachyonic heterotics. In section \ref{sec:dynamics} we explore implications for the non-tachyonic subcritical heterotic theories and their associated branes. We extract the brane content of the non-tachyonic subcritical heterotics themselves, and we propose the existence of configurations of charged branes ending on higher-dimensional charged branes in any heterotic theory containing both. We offer some final remarks in Section \ref{sec:conclu}. 

We have collected some background material and side results in several appendices. In Appendix \ref{app:fermionization} we review the construction of fermionized theories, and the construction of orbifolds arising in the construction of the junctions \cite{Altavista:2026aaa}, along with several illustrative examples. Appendix \ref{app:z2z2} contains the construction of many of the junctions of 10d tachyonic heterotics in the main text using the $\Z_2\times\Z_2$ orbifold construction in \cite{Altavista:2026edv}, and the tachyon condensation to carve out junctions of non-tachyonic subcritical heterotics; in particular it also displays the obstruction to carve out triple junctions of three identical non-tachyonic subcritical heterotics, in agreement with the arguments in the main text. Finally, Appendix \ref{app:tmf} reviews some basic facts of TMFs used in the main text.

\section{Background material}
\label{sec:review}

In this section we provide some background material for later use in this work.

\subsection{Review of non-susy heterotics}
\label{sec:nonsusy-heterotics}

In this section we review the construction of non-supersymmetric heterotic string theories, both in the critical 10d spacetime and in subcritical versions, as well as their relations.

\subsubsection{The 10d non-susy heterotics}
\label{sec:nonsusy-10d-heterotics}

The 10d tachyonic heterotic theories are obtained as follows. We have (in the lightcone gauge) 8 scalars $X^m$ and 8 right-moving fermions ${\tilde \psi}^m$, and 32 left-moving fermions $\lambda_a$, $a=1,\ldots, 32$. We start with the diagonal modular invariant theory. 

We now define a set of $\Z_2$ symmetries acting on the 32 left-moving fermions. They can be very compactly described using a binary code notation for the labels of $\lambda_a$, see \cite{Polchinski:1998rr}, but we choose to spell it out explicitly. We define a set of generators $\omega_1,\ldots ,\omega_5$ acting with signs on sets of 16 fermions, according to table \ref{table:signs}. Each of these generators act on precisely 16 fermions, and so does any product of them, so the whole set of symmetries they generate are anomaly free and can be gauged. 

\begin{table}[htb] \footnotesize
\renewcommand{\arraystretch}{1.25}
\begin{center}
\begin{tabular}{|c|c|}
\hline
$\omega_1$ & $----------------++++++++++++++++$ \\
\hline
$\omega_2$ & $--------++++++++--------++++++++$ \\
\hline 
$\omega_3$ & $----++++----++++----++++----++++$ \\
\hline 
$\omega_4$ & $--++--++--++--++--++--++--++--++$ \\
\hline 
$\omega_5$ & $-+-+-+-+-+-+-+-+-+-+-+-+-+-+-+-+$ \\
\hline \end{tabular}
\end{center} \caption{Explicit table of $\Z_2$ generators. The entries correspond to the signs picked up by $\lambda_1,\ldots,\lambda_{32}$ under the corresponding generators.
\label{table:signs} }
\end{table}

The different 10d tachyonic heterotic theories, which we are going to denote by ${\cal T}_r$, $r=0,\ldots, 5$, are defined by gauging the group $\Gamma_r= (\Z_2)^r$ generated by $\omega_1, \ldots,\omega_r$. The resulting theories are shown in table \ref{table:heterotics} (we also include the diagonal $SO(32)$ theory, corresponding to $r=0$) \footnote{In this work, we will not be careful about the global structure of the gauge group (unless explicitly stated), with the notable exception  the $Spin(32)/\Z_2$ heterotic, so as to avoid confusion with the non-supersymmetric 10d $SO(32)$ heterotic.}.

\begin{table}[htb]
\footnotesize
\renewcommand{\arraystretch}{1.25}
\centering
\begin{tabular}{|c|c|c|c|}
\hline
${\cal T}_r$ & Gauge group & Tachyons & Fermions \\
\hline\hline
$r=0$ & $SO(32)$ & $(\mathbf{32})$ & --- \\
\hline
\multirow{2}{*}{$r=1$}
& \multirow{2}{*}{$E_8\times SO(16)$}
& \multirow{2}{*}{$(\mathbf{1,16})$}
& $(\mathbf{1,128})_+$ \\
& & & $(\mathbf{1,128'})_-$ \\
\hline
\multirow{2}{*}{$r=2$}
& \multirow{2}{*}{$SO(24)\times SO(8)$}
& \multirow{2}{*}{$(\mathbf{1,8})$}
& $(\mathbf{24,8_v})_+$ \\
& & & $(\mathbf{1,128'})_-$ \\
\hline
\multirow{4}{*}{$r=3$}
& \multirow{4}{*}{$[E_7\times SU(2)]^2$}
& \multirow{4}{*}{$(\mathbf{1,2,1,2})$}
& $(\mathbf{56,2,1,1})_+$ \\
& & & $(\mathbf{1,1,56,2})_+$ \\
& & & $(\mathbf{56,1,1,2})_-$ \\
& & & $(\mathbf{1,2,56,1})_-$ \\
\hline
\multirow{4}{*}{$r=4$}
& \multirow{4}{*}{$SU(16)\times U(1)$}
& \multirow{4}{*}{$(\mathbf{1},\pm 1)$}
& $(\mathbf{120},+2)_+$ \\
& & & $(\mathbf{\overline{120}},-2)_+$ \\
& & & $(\mathbf{120},-2)_-$ \\
& & & $(\mathbf{\overline{120}},+2)_-$ \\
\hline
\multirow{2}{*}{$r=5$}
& \multirow{2}{*}{$(E_8)_2$}
& \multirow{2}{*}{$(\mathbf{1})$}
& $(\mathbf{248})_+$ \\
& & & $(\mathbf{248})_-$ \\
\hline
\hline
\multirow{3}{*}{}
& \multirow{3}{*}{$SO(16)\times SO(16)$}
& \multirow{3}{*}{---}
& $(\mathbf{16},\mathbf{16})_-$ \\
& & & $(\mathbf{128},1)_+$ \\
& & & $(1,\mathbf{128})_+$ \\
\hline
\end{tabular}
\caption{Massless and tachyonic field content of the non-supersymmetric 10d heterotic strings, including the six tachyonic theories, ordered by decreasing numbers of tachyons, and the non-tachyonic $SO(16)\times SO(16)$ theory. The subindex in $(E_8)_2$ refers to the level of the current algebra in that theory. The subindex in the rightmost column denotes the 10d chirality of the corresponding fermion.}
\label{table:heterotics}
\end{table}

We skip the detailed computation of the spectrum of these theories, but just mention that the tachyons arise from the product of the right-moving NS groundstate with the left-moving states $\lambda^{a}_{-1/2}|0\rangle$ where $a$ labels the entries which are invariant under the whole $(\Z_2)^r$, so as to survive all the projections. Since there are $2^{5-r}$ invariant left-moving fermions in the theory ${\cal T}_r$, this is also its total number of tachyons.

For completeness let us also discuss how the non-tachyonic 10d heterotics fit in the above picture. The 10d $Spin(32)/\Z_2$ is obtained from the diagonal $SO(32)$ theory by gauging $(-1)^{F_L}$, where $F_L$ is the left-moving worldsheet fermion number, so that the action flips the sign of all the 32 left-moving fermions.  The 10d $E_8\times E_8$ theory is obtained from the latter by further gauging $(-1)^{F_{16}}$, where $F_{16}$ is the worldsheet fermion number of a subset of 16 left-moving fermions (clearly $(-1)^{F_L}(-1)^{F_{16}}=(-1)^{F_{16}'}$, where $F_{16}'$ is the worldsheet fermion number of the complementary set of 16 fermions). Equivalently, by directly gauging a $\Z_2 \times \Z_2$ generated by $\langle (-1)^{F_{16}}, (-1)^{F'_{16}} \rangle$ in the diagonal $SO(32)$ theory. Finally, the 10d non-supersymmetric non-tachyonic $SO(16)\times SO(16)$ theory can be obtained by the same orbifold as the $E_8\times E_8$, but with adding discrete torsion in the $\Z_2\times \Z_2$ generated by $(-1)^{F_{16}}$ and the $(-1)^F$ of the diagonal theory (where $F=F_L+F_R$ is the overall worldsheet fermion number). 

There are several relations of the 10d supersymmetric theories with the non-supersymmetric ones. For instance, starting with the 10d $E_8\times SO(16)$ theory and gauging $(-1)^{F_L}$ one clearly recovers the $E_8\times E_8$ theory. A more systematic viewpoint of such relations comes from the modern understanding of bosonization and fermionization, which we review in the next section.

\subsubsection{Construction via fermionization}
\label{sec:10d-heterotics-fermionization}

\providecommand{\ext}[1]{\overline{#1}}
\providecommand{\Arf}{\mathrm{Arf}}

In this section we review \cite{BoyleSmith:2023xkd} to explain the 10d non-supersymmetric heterotics and their interplay with the 10d supersymmetric ones from a more general CFT viewpoint, in particular the perspective of fermionization. Further details are in appendix \ref{app:fermionization-pf}.

The left-moving sector of a 10d heterotic string worldsheet theory is a 2d unitary CFT $T$ with central charge $c_L=16$. This includes all the GSO projections (i.e. $\Z_2$ gaugings) except for that of overall fermion number, which involves the right-moving sector. The CFT $T$ is said to be bosonic if its definition requires the 2d spacetime to be endowed only with an orientation; if its definition requires a spin structure, we call it fermionic. The bosonic and fermionic cases correspond to the 10d supersymmetric and non-supersymmetric heterotics, hence we use both terminologies in this work.

The modern understanding of bosonization establishes that, for chiral CFTs with  multiple of 8, $c\in 8\Z$, any fermionic theory $T_F$ can be constructed 
from a suitable bosonic theory $T_B$ equipped with a non-anomalous $\Z_2$ symmetry $g$, by a gauging procedure. The intuition is that the gauging of $\Z_2$ can be used to introduce an effective spin structure as the $\Z_2$-valued holonomies on non-trivial cycles in the 2d worldsheet (e.g. in the torus partition function). Conversely, the bosonic theory\footnote{This holds properly if $T_F$ contains no dimension-zero operators in the R sector, otherwise the resulting theory $T_B$ ends up with several disconnected vacua (see \cite{BoyleSmith:2023xkd} for details).} is recovered from the fermionic one by summing over these spin structures, namely by gauging\footnote{Modulo the backfiring bosonization phenomenon \cite{BoyleSmith:2024qgx}.} the $\Z_2$ associated to $(-1)^F$. Hence we have

\begin{equation}
  T_B = T_F/(-1)^F,\qquad
  T_F = \bigl[T_B\times Q\bigr]/\Z_2 ,
  \label{eq:review-bos-ferm}
\end{equation}
Here $Q$ is the spin-invertible theory with partition function $(-1)^{\Arf(q+a)-\Arf(q)}$, where $a$ is the $\Z_2$ background, and one
gauges the diagonal $\Z_2$. The $\Arf$ invariant can be defined as the mod-2 number of fermion zero modes on the 2d worldsheet with a given spin structure (see e.g. \cite{Karch:2019lnn} for a review); in the torus partition function, it equals 0 for all spin structures except for the doubly periodic one, for which it equals 1. The same procedure can be used for a fermionic theory with $c\notin 8\Z$, by tensoring it with $k$ free Majorana-Weyl (MW) fermions $\psi$, choosing $k$ so that $c+k/2\in 8\Z$.

This approach allows the classification of chiral fermionic CFTs with $c\le 16$, as follows. For bosonic theories, for $c=8$, the only theory is the level-1 $E_8$ current algebra, while for $c=16$ there are the $E_8\times E_8$ and the $Spin(32)/\Z_2$ theories, from the familiar arguments of classification of even self-dual lattices $E_8$ (and products thereof) and $D_{16}^+$ (with the superscript denoting the spinor weight added to the $D_{16}$ root lattice). 

Fermionic theories are constructed by classifying non-anomalous $\Z_2$ symmetries of these bosonic theories. These act as automorphisms of the current algebra. Inner automorphism can be described as an action on a vertex operator of the lattice $\Lambda$
\begin{equation}
  e^{i p\cdot X}\;\longmapsto\; e^{2\pi i\,\delta\cdot p}\,e^{ip\cdot X},\quad {\rm with}\; 2\delta\in \Lambda^*
  \label{eq:review-shift}
\end{equation}
with $\Lambda^*$ being dual lattice. The symmetry is non-anomalous if and only if $\delta^2\equiv 2h\in\Z$ (the familiar level matching condition in the orbifold upon gauging  the symmetry). 

\begin{table}[htb]
\begin{center}
\renewcommand{\arraystretch}{1.25}
\begin{tabular}{ccccc}
$T_B$ & $g$ & shift vector $\delta$ & free-fermion action & fixed algebra\\
\hline\hline
$(E_8)_1$ & $a$ & $(1,0^7)$ & $+1$ on NS, $-1$ on R sector & $D_8$\\
\hline\hline
$(E_8)_1\times (E_8)_1$ & $a_1$ & $(1,0^7;\,0^8)$ & $-1$ on R sector of $\lambda$ & $D_8\oplus E_8$\\
 & $a_1a_2$ & $(1,0^7;\,1,0^7)$ & $-1$ on R sectors of $\lambda$ and $\lambda'$ & $D_8\oplus D_8$\\
 & $b_1b_2$ & $((\tfrac12)^{2},0^6;\,(\tfrac12)^{2},0^6)$ & $\lambda^{1..4}\to-\lambda^{1..4}$, $\lambda'^{1..4}\to-\lambda'^{1..4}$ & $(E_7\oplus A_1)^{\oplus2}$\\
 & $\sigma$ & --- (outer) & $\lambda^A\leftrightarrow\lambda'^A$ & $(E_8)_2$ (diagonal)\\
 \hline\hline
$\ext{(D_{16})_1}$ & $\langle0\rangle_1$ & $(1,0^{15})$ & $+1$ on NS, $-1$ on R sector & $D_{16}$\\
 & $\langle4\rangle$ & $((\tfrac12)^{4},0^{12})$ & $\lambda^{1..8}\to-\lambda^{1..8}$ & $D_4\oplus D_{12}$\\
 & $\langle8\rangle$ & $((\tfrac12)^{8},0^{8})$ & $\lambda^{1..16}\to-\lambda^{1..16}$ & $D_8\oplus D_8$\\
 & $\langle0,16\rangle_0$ & $((\tfrac14)^{16})$ & $\Psi^j\to i\,\Psi^j$, $j=1,\dots,16$ & $A_{15}\oplus\mathfrak{u}(1)$\\
\hline
\end{tabular}
\caption{Non-anomalous $\Z_2$ symmetries of the chiral bosonic CFTs with $c\le 16$. All automorphisms are inner, except for the outer automorphism $\sigma$, which exchanges the two $(E_8)_1$ sectors.}
\label{tab:review-Z2}
\end{center}
\end{table}

The non-anomalous $\Z_2$ symmetries classified in~\cite{BoyleSmith:2023xkd} are listed in Table~\ref{tab:review-Z2}, with an explanation of their action in the lattice formulation and in the free-fermion formulation in section \ref{sec:nonsusy-10d-heterotics}. Let us spell them out in more detail:

\begin{itemize}

\item For $(E_8)_1$,  there are only two $\Z_2$ automorphisms, $a$ and $b$, with fixed algebras $D_8$ and $E_7\times A_1$. The latter has $h=\tfrac14$ and is  anomalous. On the other hand, $a$ has $h=\tfrac 12 $ and is anomaly-free, and is the central element $-1\in\mathrm{Spin}(16)$; in the free-fermion formulation, acting as $+1$ on the NS sector of the 16 fermions and $-1$ on their R  sector.

\item For $(E_8)_1\times(E_8)_1$, there are four inequivalent non-anomalous $\Z_2$. The first three are $a_1$, $a_1a_2$, and $b_1b_2$, which are the corresponding combinations of $a$ and $b$ for each of the two $(E_8)_1$ factors. In the free-fermion formulation, $b$ is the rotation $\lambda^{1,\dots,4}\to-\lambda^{1,\dots,4}$, lifted to the R sector by $\gamma^1\gamma^2\gamma^3\gamma^4$. The fourth class is the outer automorphism $\sigma$ exchanging the two $E_8$ factors.

\item For $\ext{(D_{16})_1}$, we only have inner automorphisms. The classes $\langle n\rangle$, $n=2,\dots,8$, act on the vector as
  $\mathrm{diag}(-1^{2n},+1^{32-2n})$, with $n$ even so as to be an order 2 action on the spinor module (and with the subindex in $\langle 0\rangle_1$ indicating an extra sign on the latter action). The anomaly-free ones are $\langle0\rangle_1$, $\langle4\rangle$, and $\langle8\rangle$. In free-fermion language, $\langle n\rangle$ flips the sign of $2n$ of the 32 fermions, and its anomaly is $h=n/8$, hence reproducing the $\Z_8$ anomaly for chiral fermion $\Z_2$ symmetries.

 \item There is a fourth inner anomaly-free automorphism for $\ext{(D_{16})_1}$, denoted by $\langle0,16\rangle$. In the free-fermion realization, it groups the fermions into $16$ Weyl fermions $\Psi^j=\lambda^{2j-1}+i\lambda^{2j}$ and acts as $\Psi^j\to i\Psi^j$. This is order 4 on $\Psi$ but order two on every
  state of $\ext{(D_{16})_1}$.
  
\end{itemize}

We now consider the fermionization $F[B,g]$ of the $c=16$ bosonic theory $B$ using the symmetry $\Z_2$ generated by the element $g$. Applying~\eqref{eq:review-bos-ferm} to each entry of table~\ref{tab:review-Z2}, and splitting off the $n_f$ free MW fermions, gives the following results in table \ref{table:heterotic-fermionization} (we refer the reader to \cite{BoyleSmith:2023xkd} and appendix \ref{app:fermionization-pf} for details). At the level of the table, the resulting 10d heterotics are readily identified by the gauge symmetry associated to the current algebras, including the $SO(n_f)$ symmetry arising from the free MW fermions. Importantly for our purposes, the latter also lead to $n_f$ tachyons of the 10d heterotic theory. The general structure underlying the fermionization of the 10d supersymmetric heterotics to the 10d tachyonic theories is the equivalence of CFTs
\beqa
G_1=[H_k\times SO(n)_1]/(-1)^{F_L}
\label{cft-equivalences}
\eeqa
Namely, the left-moving $c=16$ CFT $H_k\times SO(n)_1$ is the fermionization of the bosonic CFT $G_1$ by some $\Z_2$ symmetry, so that upon gauging $(-1)^{F_L}$ (i.e. summing over spin structures, so that they become independent of the spin structure) we get back to the theory $G_1$. 

\begin{table}[htb] \footnotesize
\renewcommand{\arraystretch}{1.25}
\begin{center}
\resizebox{\linewidth}{!}{%
\begin{tabular}{|c|c|c||c|c|c|}
\hline 
$F(B;g)$ & CFT & 10d Heterotic & $F(B;g)$ & CFT & 10d Heterotic \\ 
\hline\hline
$F[\ext{(D_{16})_1};\langle0\rangle_1]$ & $32\psi$ & $SO(32)$ & 
$F[(E_8)_1^2;a_1]$ & $16\psi\times(E_8)_1$ & $E_8\times SO(16)$ \\
\hline
$F[\ext{(D_{16})_1};\langle4\rangle]$ & $8\psi\times\ext{(D_{12})_1}$ & $SO(24)\times SO(8)$ &
$F[(E_8)_1^2;b_1b_2]$ & $4\psi\times\ext{(E_7)_1\times(E_7)_1}$ & $[E_7\times SU(2)]^2$\\
\hline
$F[\ext{(D_{16})_1};\langle0,16\rangle_0]$ & $2\psi\times\ext{(A_{15})_1}$ & $U(16)$ &
$F[(E_8)_1^2;\sigma]$ & $\psi\times\ext{(E_8)_2}$ & $(E_8)_2$ \\
\hline
$F[\ext{(D_{16})_1};\langle8\rangle]$ & $\ext{(D_8)_1\times(D_8)_1}\times\Arf$ & $SO(16)\times SO(16)$ &
$F[(E_8)_1^2;a_1a_2]$ & $\ext{(D_8)_1\times(D_8)_1}$ & $SO(16)\times SO(16)$\\
\hline
\end{tabular}%
}
\end{center}
\caption{\small Fermionization of the bosonic CFTs with $c=16$, the corresponding fermionic theories, and the corresponding 10d heterotic string theories. Here $\ext{G_k}$ denotes a modular-invariant extension of the affine algebra.}
\label{table:heterotic-fermionization} 
\end{table}

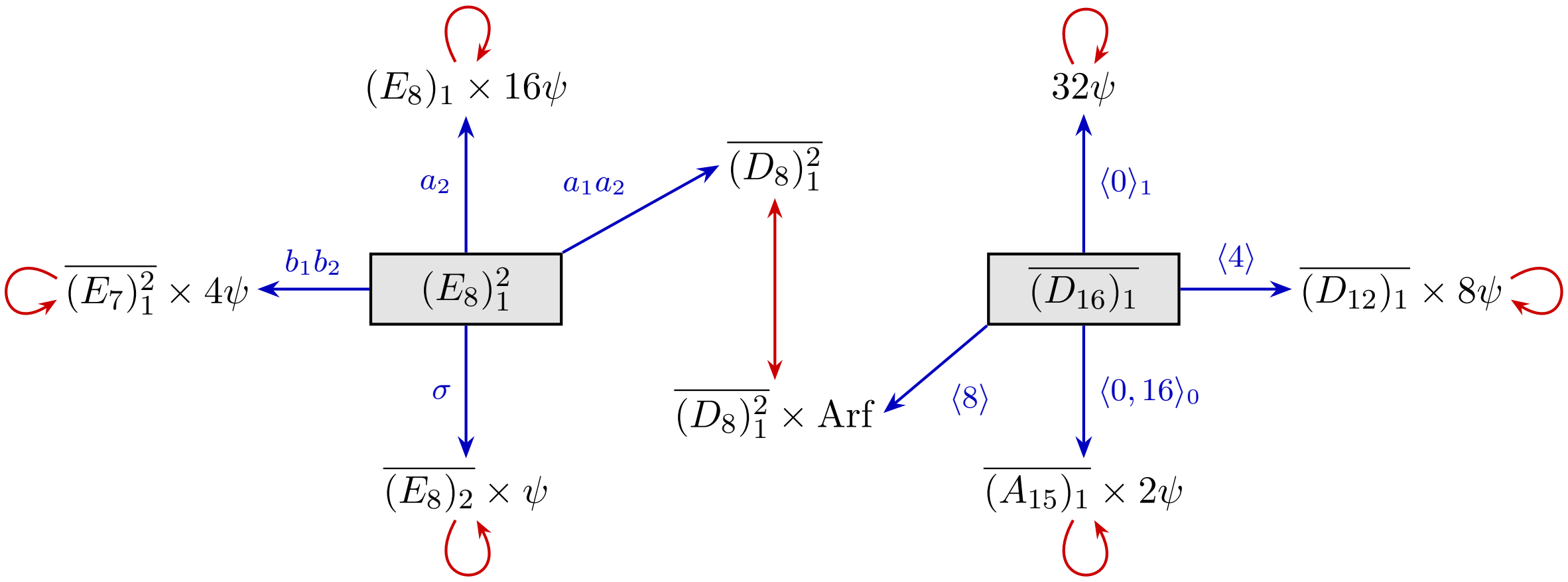
\begin{figure}[t]
\centering
\begin{tikzpicture}[x=0.88cm,y=0.95cm,
  bos/.style={draw,thick,fill=gray!15,minimum width=1.9cm,minimum height=0.7cm,inner sep=3pt},
  fer/.style={inner sep=2pt},
  ferm/.style={-{Stealth[length=2.2mm]},blue!75!black,thick},
  arf/.style={{Stealth[length=2mm]}-{Stealth[length=2mm]},red!80!black,thick},
  loopA/.style={-{Stealth[length=1.8mm]},red!80!black,thick},
  lab/.style={font=\footnotesize,blue!75!black}
]
\newcommand{\loopup}[1]{\draw[loopA] ([xshift=-3pt]#1.north) .. controls +(-0.45,0.75) and +(0.45,0.75) .. ([xshift=3pt]#1.north);}
\newcommand{\loopdown}[1]{\draw[loopA] ([xshift=-3pt]#1.south) .. controls +(-0.45,-0.75) and +(0.45,-0.75) .. ([xshift=3pt]#1.south);}
\newcommand{\loopleft}[1]{\draw[loopA] ([yshift=3pt]#1.west) .. controls +(-0.75,0.45) and +(-0.75,-0.45) .. ([yshift=-3pt]#1.west);}
\newcommand{\loopright}[1]{\draw[loopA] ([yshift=3pt]#1.east) .. controls +(0.75,0.45) and +(0.75,-0.45) .. ([yshift=-3pt]#1.east);}
\node[bos] (EE) at (-3.9,0) {$(E_8)_1^2$};
\node[fer] (E8psi) at (-3.9,2.1) {$(E_8)_1\times16\psi$};
\node[fer] (E7) at (-7.4,0) {$\ext{(E_7)_1^2}\times4\psi$};
\node[fer] (E8two) at (-3.9,-2.1) {$\ext{(E_8)_2}\times\psi$};
\node[fer] (D8D8) at (-0.4,1.3) {$\ext{(D_8)_1^2}$};
\node[fer] (D8D8A) at (-0.4,-1.3) {$\ext{(D_8)_1^2}\times\Arf$};
\draw[ferm] (EE) -- node[lab,left]{$a_2$} (E8psi);
\draw[ferm] (EE) -- node[lab,above]{$b_1b_2$} (E7);
\draw[ferm] (EE) -- node[lab,left]{$\sigma$} (E8two);
\draw[ferm] (EE.north east) -- node[lab,above left]{$a_1a_2$} (D8D8.west);
\draw[arf] (D8D8) -- (D8D8A);
\loopup{E8psi}
\loopleft{E7}
\loopdown{E8two}
\node[bos] (D16) at (3.1,0) {$\ext{(D_{16})_1}$};
\node[fer] (F32) at (3.1,2.1) {$32\psi$};
\node[fer] (D12) at (6.7,0) {$\ext{(D_{12})_1}\times8\psi$};
\node[fer] (A15) at (3.1,-2.1) {$\ext{(A_{15})_1}\times2\psi$};
\draw[ferm] (D16) -- node[lab,right]{$\langle0\rangle_1$} (F32);
\draw[ferm] (D16) -- node[lab,above]{$\langle4\rangle$} (D12);
\draw[ferm] (D16) -- node[lab,right]{$\langle0,16\rangle_0$} (A15);
\draw[ferm] (D16.south west) -- node[lab,below right]{$\langle8\rangle$} (D8D8A.east);
\loopup{F32}
\loopright{D12}
\loopdown{A15}
\end{tikzpicture}
\caption{Web of chiral CFTs with $c=16$, adapted from~\cite{BoyleSmith:2023xkd}. Bosonic theories are boxed. Blue arrows denote
fermionization with respect to the indicated non-anomalous $\Z_2$, and red arrows denote stacking with the Arf theory. A red loop indicates that the
theory is invariant under Arf stacking, up to an outer automorphism. Arf stacking on the bosonic theories is not shown.}
\label{fig:review-web}
\end{figure}

Stacking with the Arf theory acts trivially, up to an outer automorphism, on
$16\psi$, $32\psi$, $16\psi\times E_8$, $8\psi\times D_{12}$, $4\psi\times E_7\times E_7$, $2\psi\times A_{15}$ and $\psi\times\ext{(E_8)_2}$, while it is
non-trivial on $\ext{(D_8)_1\times(D_8)_1}$, which is therefore reached from both $c=16$ bosonic theories. The resulting web for $c=16$ is shown in Figure~\ref{fig:review-web}. 

We finish with a comment on notation. When dealing with operations on the left-moving sector of the heterotics, it is customary to denote them by their CFT notation in the middle columns of table \ref{table:heterotic-fermionization}. However, although we work directly on the worldsheet, we would like to emphasize their implications for the construction of spacetime configurations with non-trivial cobordisms and junctions. Hence we will consistently refer to the different theories, even their purely left-moving sectors, by the usual nomenclature for the 10d heterotics, in the left columns of table \ref{table:heterotic-fermionization}.

\subsubsection{The non-tachyonic subcritical heterotics}
\label{sec:review-subcritical-heterotics}

In the previous section we have reviewed the heterotic theories in 10d, including the tachyonic and non-tachyonic ones. In this section we review the construction of non-tachyonic subcritical heterotic theories in 2d, 6d, 8d, 9d, with a spacelike linear dilaton, following \cite{Kaidi:2020jla} (see \cite{McGuigan:1991qp,Giveon:2004zz,Davis:2005qe,Seiberg:2005nk} for earlier work on 2d heterotics, and \cite{Hellerman:2007zz} for the 9d heterotic).

The non-tachyonic subcritical heterotic theories are all described by a worldsheet theory with the structure
\beqa
\R^{p,1}\times \R_{\rho}\times H_k
\label{cft-subcritical}
\eeqa
where the spacetime dimension of the theory is $(p+2)$, which includes $(p+1)$ Poincar\'e invariant directions and the spacelike direction $\rho$, along which there is a spacelike linear dilaton to saturate the central charge. Also, $H_k$ indicates a level $k$ current algebra left-moving CFT. The theories and some of their properties and spectra are given in table \ref{table:subcritical}.

The structure of these theories is closely related to those of the 10d tachyonic heterotics for reasons reviewed in section \ref{sec:tachyon-condensation}. They are also closely related to the non-supersymmetric branes of the 10d supersymmetric heterotics, as we review in section \ref{sec:nonsusy-branes}. 

\begin{table}[htb] \footnotesize
\renewcommand{\arraystretch}{1.25}
\begin{center}
\begin{tabular}{|c|c|c|c|}
\hline 
Dimension & $H_k$ & Scalars & Fermions \\ \hline\hline
2 & $SO(24)'$ & ${\bf 24}$ &$-$ \\ \hline
2 & $SO(24)$ & $-$ & ${\bf 24}$ \\ \hline
2 & $SO(8)\times E_8$ & ${\bf 8}_v$ & $({\bf 8}_s)_+ + ({\bf 8}_c)_-$\\ \hline
6 & $E_7\times E_7$ & $-$ & $({\bf 56},{\bf 1})_+ + ({\bf 1}, {\bf 56})_-$\\ \hline
8 & $SU(16)$ & $-$ & ${\bf 120}_+ + {\bf {\ov {120}}}_-$ \\ \hline
9 & $(E_8)_2$ & $-$ & ${\bf 248}$ \\ \hline
\end{tabular}
\end{center}
\caption{\small The non-tachyonic subcritical heterotic strings. We have used a prime to distinguish two variants of the 2d heterotic with $SO(24)$ gauge symmetry. As usual, spacetime chirality of the fermions is indicated with a subindex, and the subinces in $(E_8)_2$ indicates a level-2 current algebra realization.}
\label{table:subcritical} 
\end{table}

We finish with a last remark. The above theories correspond to non-tachyonic subcritical heterotics, but there exist other subcritical heterotic theories in higher dimensions, but with spacetime tachyons. Actually, both kinds of theories are related via the closed tachyon condensation discussed in the next section. Since this modification is relatively trivial, we will focus on the non-tachyonic versions of the subcritical heterotics (unless explicitly stated).

\subsubsection{Tachyon condensation}
\label{sec:tachyon-condensation}

In this section we review the discussion in \cite{Kaidi:2020jla}, following up the work in  \cite{Hellerman:2007zz}, showing that the subcritical heterotic theories in the previous section are obtained via closed tachyon condensation from the tachyonic 10d heterotics in section \ref{sec:nonsusy-10d-heterotics}. The derivation in \cite{Kaidi:2020jla} implied dressing up the tachyon profile with a light-like dependence, following \cite{Hellerman:2006ff} \footnote{See also \cite{Hellerman:2006hf,Hellerman:2007fc,Hellerman:2007ym,Hellerman:2007zz,Hellerman:2008wp,Hellerman:2010dv,Berasaluce-Gonzalez:2013sna,Garcia-Etxebarria:2014txa,Garcia-Etxebarria:2015ota,Angius:2022mgh,Altavista:2026edv} and recent developments.}. This light-like tachyon profile is ultimately renormalized, upon integrating out massive 2d fields, to produce the spacelike tachyon to provide the missing central charge of the subcritical theory. The spacelike tachyon produces a strong coupling region at finite distance in the Einstein metric, identified with the heterotic branes reviewed in section \ref{sec:nonsusy-branes}.
In this review, we provide a simplified description of tachyon condensation without including this dependence, so these two effects are implicit in the discussion. 

Let us discuss the tachyon condensation. The process is identical to that in supercritical heterotics \cite{Hellerman:2006ff}: the tachyon removes some spacetime dimensions and simultaneously reduces an $SO$ symmetry to a smaller rank. Let us consider the 10d tachyonic heterotics ${\cal T}_r$ of section \ref{sec:nonsusy-10d-heterotics}, and  denote the left-moving fermions transforming in the vector of $SO(2^{5-r})$ by $\lambda^a$ for $a = 1, \dots, 2^{5-r}$. Then the tachyon condensation is implemented via a superpotential term 
\beqa
W \sim \sum_{a}  \lambda^a\, X^a.
\label{tachyon-term-simple}
\eeqa
where $a=1\ldots 2^{5-r}$ and $X^a$ denote the superfield for some of the 10d coordinates. Since the $\lambda^a$ are precisely the fermions invariant under all the fermionic $(\Z_2)^r$ symmetries, the superpotential is invariant and survives in the worldsheet theory of the corresponding 10d tachyonic heterotic.

The superpotential makes the coordinates $X^a$ massive, together with their partner right-moving fermions $\tilde{\psi}^a$ and $\lambda^a$. Let us mention that when the superpotential is dressed up with a lightlike dependence on $X^+$, upon integrating out the massive 2d fields it ultimately turns into a spacelike linear dilaton, which compensates for the central charge of the resulting subcritical theory. The subcritical heterotic theories are all described by a worldsheet theory with the structure (\ref{cft-subcritical}) and are given in table \ref{table:subcritical}.

From the viewpoint of tachyon condensation from the 10d theories, we cover the list as follows.
For $r=2,3,4,5$ we have 10d theories with $8,4,2,1$ tachyons, which allow to remove $8,4,2,1$ directions, so we end up in 2d, 6d, 8d, or 9d, with no left-over tachyons. These are the non-tachyonic subcritical heterotics with no scalars in table \ref{table:subcritical}. The pattern of breaking of the 10d gauge symmetry down to the subcritical ones can be followed quite precisely using the tachyon condensation, by simply changing the theory from the $H_k\times SO(2^{5-r})$ to $H_k\times\R_\rho$.

For the theories with $r=0,1$ we have 10d theories with $32, 16$ tachyons, namely the diagonal $SO(32)$, and the $E_8\times SO(16)$ theories. We cannot condense all the tachyons, because there are not enough spacetime dimensions to be removed. So at most we can remove 8 dimensions using 8 tachyons, and get subcritical 2d theories. For the $r=0$ theory, the symmetry $SO(32)$ breaks down to $SO(24)$ and the remaining 24 tachyons are actually 24 massless scalars in 2d (in the vector of $SO(24)$), as befits one of the 2d heterotics in table \ref{table:subcritical}. For the $r=1$ theory, the $E_8\times SO(16)$ breaks down to $E_8\times SO(8)$, and the remaining 8 tachyons become 8 massless scalars in the ${\bf 8}_v$ of $SO(8)$. In addition, the ${\bf 128}_++{\bf {\ov{128}}}_-$ of $SO(16)$ lead to the $({\bf 8}_s)_+ + ({\bf 8}_c)_-$ of the $SO(8)$. This kind of descent relation (formally analogous to dimensional reduction in the presence of a non-trivial bundle) explains the fermion spectrum in all the subcritical theories obtained after tachyon condensation.

A final comment, already mentioned in the previous section, is in order. We have discussed the tachyon condensation down to the stable subcritical heterotic theories, but we could have chosen less tachyon condensation and stopped at some subcritical heterotic theories with some extra tachyons and in some higher number of dimensions. For instance, start with the 10d $SO(32)$ theory and condense only 7 tachyons instead of 8, to reach a 3d subcritical heterotic with group $SO(25)$ and with one real left-over tachyon. We will not consider such not fully condensed subcritical theories and rather focus on the non-tachyonic versions.

\subsection{Non-susy branes in 10d susy heterotics}
\label{sec:nonsusy-branes}

In this section we follow \cite{Kaidi:2023tqo,Kaidi:2024cbx} to review the construction and properties of certain non-supersymmetric branes in the 10d supersymmetric heterotics, and their interplay with the subcritical heterotics in the previous section.

In \cite{Kaidi:2023tqo,Kaidi:2024cbx} it was noticed that there are some non-supersymmetric $p$-branes in the 10d supersymmetric heterotic theories. Specifically for the 10d $E_8\times E_8$ theory we have a 7- and a 4-brane, and in the  $Spin(32)/\Z_2$ theory there is a 6- and a 0-brane. They can be described as non-trivial bundles of the 10d gauge group $G=(E_8\times E_8)\rtimes \Z_2$ or $Spin(32)/\Z_2$ over the $\IS^{8-p}$ surrounding the brane. The bundle is essentially constructed by choosing an $SO(8-p)$ subgroup of $G$ and embedding the tangent bundle of the $\IS^{8-p}$ in the gauge degrees of freedom. We now review the spacetime description of these branes, and the worldsheet description of their near horizon limit.

\subsubsection{The non-supersymmetric branes: Spacetime description}
\label{sec:nonsusy-branes-spacetime}

{\bf The 0-brane}

Let us start with the 0-brane of the $Spin(32)/\Z_2$ theory. It is described as an $SO(8)$ bundle (of the decomposition $SO(32)\to SO(24)\times SO(8)$) over $\IS^8$ with
\beqa
\int_{\IS^8} \text{tr} F^4=1
\eeqa
This topological charge is associated to $\pi_7(Spin(32)/\Z_2)=\Z$. Notice that, because of the 10d Green-Schwarz coupling term $B_2\wedge\text{tr} F^4$, there is a non-trivial 2-form charge in the compactification on $\IS^8$, so one needs to cancel it by including a semi-infinite fundamental string ending on the 0-brane. This is just the open heterotic string in \cite{Polchinski:2005bg}, i.e. the 0-brane is just the boundary of an open heterotic string. The construction admits a generalization to a stack of $N$ 0-branes, so their charges are $\Z$-valued.

{\bf The 4-brane}

The 4-brane of the $E_8\times E_8$ theory is described as an $SO(4)\,(\simeq SU(2)\times SU(2))$ bundle (of the decomposition $E_8\times E_8\to E_7\times E_7\times SU(2)\times SU(2))$ over $\IS^4$, corresponding to two $SU(2)$ bundles with instanton numbers $(+1,-1)$
\beqa
\int_{\IS^4}\text{tr} F_{(1)}^2=-\int_{\IS^4}\text{tr} F_{(2)}^2=1
\label{4brane-instantons}
\eeqa
The configuration can be understood as an $SU(2)$ instanton of the first $E_8$, which turns into an NS5-brane, which escapes the  Ho\u{r}ava-Witten as an M5-brane stretching along the interval, reaches the second $E_8$, and turns into an $SU(2)$ instanton of the second $E_8$. This was studied from the supergravity viewpoint in \cite{Bergshoeff:2006bs}, and was also exploited in \cite{Angius:2024pqk}. Naively one may think that the 4-brane charge is $\Z$-valued, by simply increasing the instanton numbers in (\ref{4brane-instantons}); actually, the interplay with the exchange $\Z_2$ symmetry of the two $E_8$ factors turns it into a $\Z_2$ charge \cite{Kaidi:2024cbx}. 

{\bf The 6-brane}

The 6-brane of the $Spin(32)/\Z_2$ theory is a monopole of the $\Z_2$ part of the $Spin(32)/\Z_2$ gauge group. Hence, it is defined as an $SO(2)$  bundle (of the $SO(2)=U(1)$ in the decomposition $SO(32)\to SU(16)\times U(1)$) over $\IS^2$. This is described by taking
\beqa
\frac{F}{2\pi}=\bigoplus_{i=1}^{16}
\begin{pmatrix} 0 & \frac 12 \\ -\frac & 0 \end{pmatrix} 
\frac{d(vol)_{\IS^2}}{4\pi},
\eeqa
which describes a magnetic flux preserving $U(16) \subset SO(32)$ symmetry. Clearly the 6-brane is $\Z_2$-charged, since piling up an even number of them results in a usual $SO(32)$ bundle.

{\bf The 7-brane}

The 7-brane of the $E_8\times E_8$ theory is a vortex of the $\Z_2$ part of the gauge group $(E_8\times E_8)\rtimes \Z_2$, which exchanges the two $E_8$ factors upon moving along the $\IS^1$ surrounding the 7-brane. So the bundle is flat but non-trivial. The 7-brane is $\Z_2$-charged, since piling up an even number of them results in a trivial monodromy, i.e. trivial gauge bundle.

\subsubsection{The non-supersymmetric branes: Worldsheet description}
\label{sec:nonsusy-branes-worldsheet}

In \cite{Kaidi:2023tqo,Kaidi:2024cbx} there is a proposal of worldsheet theories describing the near horizon limit of certain non-supersymmetric branes in the 10d supersymmetric heterotics. The 2d UV theory is constructed by noticing the equivalences (\ref{cft-equivalences}) of CFTs, which we repeat for convenience
\beqa
G_1=[H_k\times SO(n)_1]/(-1)^{F_L}
\label{cft-equivalences-branes}
\eeqa
where $G$ is the 10d group of the corresponding supersymmetric heterotic, $n=8-p$, $H_k$ is a level $k$ current algebra discussed below, and $F_L$ is the fermion number of the left-moving sector. We slightly postpone to section \ref{sec:relations} the explanation for this equivalence, and provide its brane interpretation.

In the brane interpretation, we choose $n=8-p$ for a $p$-brane, and we turn on an $SO(n)$ gauge bundle equal to the tangent bundle of the $\IS^n$ surrounding it. This corresponds to the $SO(n)_1$ sector above, which has an enhanced $(1,1)$ supersymmetry, and is gapped because of the positive curvature \footnote{For $n=1$, i.e. the 7-brane, the $\IS^1$ has no curvature and its removal requires turning on some relevant operator describing a background for a winding tachyon.} of $\IS^n$. We are thus left with only the radial coordinate $\rho$, which acquires a spacelike linear dilaton upon integrating out the massive 2d fields, and we obtain the theory (\ref{cft-branes}). Hence, upon running to the IR in the 2d theory, the structure of the CFT reduces to 
\beqa
\R^{p,1}\times \R_{\rho}\times H_k
\label{cft-branes}
\eeqa
where $\R^{p,1}$ denotes the free CFT sector describing the $(p+1)$ dimensions along the brane, and $\R_\rho$ is the spacelike linear dilaton theory. The sets of ingredients for the different $p$-branes are shown in table \ref{table:branes}. As in \cite{Kaidi:2023tqo,Kaidi:2024cbx} we list the global structure of the groups, although it will not be needed (unless explicitly stated).

\begin{table}[htb] \footnotesize
\renewcommand{\arraystretch}{1.25}
\begin{center}
\begin{tabular}{|c|c|c|c|c|}
\hline 
$p$-brane & $p=7$ & $p=6$ & $p=4$ & $p=0$ \\
\hline
$G$ & $(E_8\times E_8)\rtimes \Z_2$ & $Spin(32)/\Z_2$ & $(E_8\times E_8)\rtimes \Z_2$ & $Spin(32)/\Z_2$ \\
\hline
$H_k$ & $(E_8)_2$ & $SU(16)/\Z_4$ & $(E_7\times E_7)/\Z_2$ & $Spin(24)/\Z_2$ \\
\hline \end{tabular}
\end{center}
\caption{\small The non-supersymmetric branes and  data for their worldsheet CFTs. The current algebras $H_k$ are realized at level $k=1$ except for the 7-brane, where it is realized at level $k=2$.}
\label{table:branes} 
\end{table}

\subsubsection{Two interesting relations}
\label{sec:relations}

At this point, two interesting connections arise. On one hand, the groups $H_k$ in table \ref{table:branes} are precisely the symmetries that arise in some of the 10d non-supersymmetric tachyonic theories in \ref{sec:review-subcritical-heterotics}, see table \ref{table:heterotics}. The $(E_8)_2$, $SU(16)$, $E_7\times E_7$ and $SO(24)$ symemetries correspond to subgroups of the 10d non-susy tachyonic theories with 1, 2, 4 and 8 tachyons. 

This resemblance is not by chance. It follows because the equivalences of CFTs (\ref{cft-equivalences-branes}), exploited for the worldsheet description of the branes \cite{Kaidi:2023tqo,Kaidi:2024cbx}, are actually the fermionization relations (\ref{eq:review-bos-ferm}), (\ref{cft-equivalences}) exploited for the construction of some of the 10d non-supersymmetric tachyonic theories. Namely, the left-moving $c=16$ CFT $H_k\times SO(n)_1$ is the fermionization of the bosonic CFT $G_1$ by some $\Z_2$ symmetry, so that upon gauging $(-1)^{F_L}$ (i.e. summing over spin structures, so that they become independent of the spin structure) we get back to the theory $G_1$. 

The second connection is that the worldsheet theories (\ref{cft-branes}) are precisely some of the non-tachyonic subcritical heterotics reviewed in section \ref{sec:review-subcritical-heterotics}, see table \ref{table:subcritical}. On one hand, this may seem natural, because there are the only available choices for the stable worldsheet theories arising upon removing the angular directions of the near-horizon regime of the non-susy heterotic branes. On the other hand, this leads to a surprising double role of the subcritical non-tachyonic heterotic strings, both as describing such near-horizon regimes, and as endpoints of tachyon condensation of 10d tachyonic theories. This will receive a nice interpretation in section \ref{sec:branes-10d-susy}, and was one of the motivations for the present work. In fact, our new understanding will also suggest an explanation of the intriguing fact that there exist two non-critical 2d heterotics (the $SO(24)'$ and the $E_8\times SO(8)$ theories) which do not correspond to the near-horizon limit of any 0-brane of the 10d susy heterotics.

\subsection{Review of the construction of $\Z_2$-based junctions}
\label{sec:tachikawa-construction}

In this section we describe the junction of the three 10d non-tachyonic heterotic string theories, proposed in \cite{Altavista:2026edv}, in particular via the construction of its $(0,1)$ heterotic worldsheet description \cite{Tachikawa:2026top}. In fact, as already mentioned in this latter reference, the construction automatically generalizes to a large class of theories, a feature we will exploit at large in this work. We thus use this general language. 

The construction is based on the use of a $\Z_2$ symmetry, so we refer to the corresponding junctions as `$\Z_2$-based' (see Appendix \ref{app:z2z2} for a $\Z_2\times\Z_2$-based construction used in \cite{Altavista:2026edv}). The key observation is that (the left-moving sector of) the three 10d non-tachyonic heterotics can be described as follows. The $E_8\times E_8$ theory corresponds to a bosonic CFT denoted by $T$. It admits a non-anomalous $\Z_2$ symmetry, such that the quotient bosonic CFT $T/\Z_2$ corresponds to the $Spin(32)/\Z_2$ theory. Finally, the $SO(16)\times SO(16)$ theory arises as the fermionic theory $(T\times q)/\Z_2$, with $q$ is a certain $\Z_2$-symmetric spin invertible theory, namely the fermionization of $T$ with respect to the $\Z_2$, in the construction of section \ref{sec:10d-heterotics-fermionization}. A similar pattern arises if we take $T$ to be the $Spin(32)/\Z_2$ theory, and choose the $\Z_2$ making $T/\Z_2$ become the $E_8\times E_8$ theory, and $(T\times q)/\Z_2$ the $SO(16)\times SO(16)$ theory (with an extra Arf theory, compared to the above one).

The construction below provides a junction between the two general bosonic theories $T$ and $T/\Z_2$ and the fermionic theory $(T\times q)/\Z_2$ corresponding to the fermionization of $T$ by the $\Z_2$. The choices of $T$ and $\Z_2$ in the previous paragraph lead to a junction of the three 10d non-tachyonic heterotics. The construction is however completely general, and holds for any theory $T$ with a non-anomalous $\Z_2$ symmetry. As already noticed in \cite{Tachikawa:2026top}, it in fact also works in the case of $T$ being a fermionic theory, as we use in this work.

The construction of the junction is the following. We introduce the extra $(0,1)$ chiral multiplets $X$, ${\tilde X}$, and two Fermi multiplets $\lambda,\,\tilde{\lambda}$ (by abuse of language, we will use the same notation for the Fermi multiplet and for its fermion). We now extend the $\Z_2$ symmetry of $T$ to a symmetry ${\tilde \Z}_2$ acting also on the extra fields, such that untilded or tilded fields are even or odd. This ${\tilde \Z}_2$ is still non-anomalous, so we can gauge it. Finally we introduce the ${\tilde \Z_2}$-invariant $(0,1)$ superpotential interaction
\beqa
\int d\theta \lambda({\tilde X}^2-X^2-Z)+\int d\theta {\tilde \lambda} X{\tilde X}\, .
\label{tachikawa-supo}
\eeqa
where $Z$ is the 2d $(0,1)$ chiral multiplet describing one of the 10d coordinates. The corresponding scalar potential is
\beqa
V=({\tilde X}^2-X^2-Z)^2+(X{\tilde X})^2.
\eeqa
The minima are determined by
\beqa
X{\tilde X}=0\quad ,\quad {\tilde X}^2-X^2=Z.
\label{vacuum-equations}
\eeqa
The first condition means that at most only one out of $X,{\tilde X}$ can get a non-zero vev. Then, the solution of the second condition involves two possible regimes: 

$\bullet$ At $Z\gg 0$, we must have ${\tilde X}\neq 0$, hence $X=0$. There are two branches ${\tilde X}=\pm \sqrt{Z}$, but ${\tilde \Z}_2$ exchanges them, so we keep one of them and need not impose any projection. The fields $X$ and the combination of ${\tilde X}$ and $Z$ orthogonal to the vacuum manifold are massive, and so are their fermions.  The massive fermions get the same mass (via fermion interaction $\lambda\psi_{\tilde{X}}\langle \tilde{X}\rangle+\tilde{\lambda}\psi_{X}\langle \tilde{X}\rangle$, with hopefully obvious notation). This branch hence supports a single copy of the theory $T$. 

$\bullet$ At $Z\ll 0$, we must have $X\neq 0$, hence ${\tilde X}=0$. There are two branches $X=\pm \sqrt{-Z}$, which are each mapped to itself by the ${\tilde\Z}_2$ action. The extra fields are again massive, so the ${\tilde\Z}_2$ reduces to the original $\Z_2$ of $T$. One may naively think that each of these branches supports a theory $T/\Z_2$, but there is a subtlety. Upon integrating out the fermions, the mass of the Majorana fermion in ${\tilde \lambda}$, ${\tilde X}$ has opposite sign  in the $X>0$ and $X<0$ branches (with fermion interaction $\lambda\psi_X\langle X\rangle+\tilde{\lambda}\psi_{\tilde{X}}\langle X\rangle$). This implies that there is an relative invertible phase between the two branches given by   
\beqa
(-1)^{{\Arf(\sigma+a)}-\Arf(\sigma)} = (-1)^{q_\sigma(a)},
\eeqa
where $a$ is the background for the $\Z_2$ gauge field, and $\sigma$ the spin structure. When $T$ is bosonic, this is precisely the theory $q$ involved in fermionization, c.f. section \ref{sec:10d-heterotics-fermionization} and Appendix \ref{app:fermionization-pf}. Hence, in the $X=+\sqrt{-Z}$ brane we have the theory $T/\Z_2$ and in the $X=-\sqrt{-Z}$ brane we have the theory $(T\times q)/\Z_2$. 

\begin{figure}[htb]
\begin{center}
\includegraphics[scale=.30]{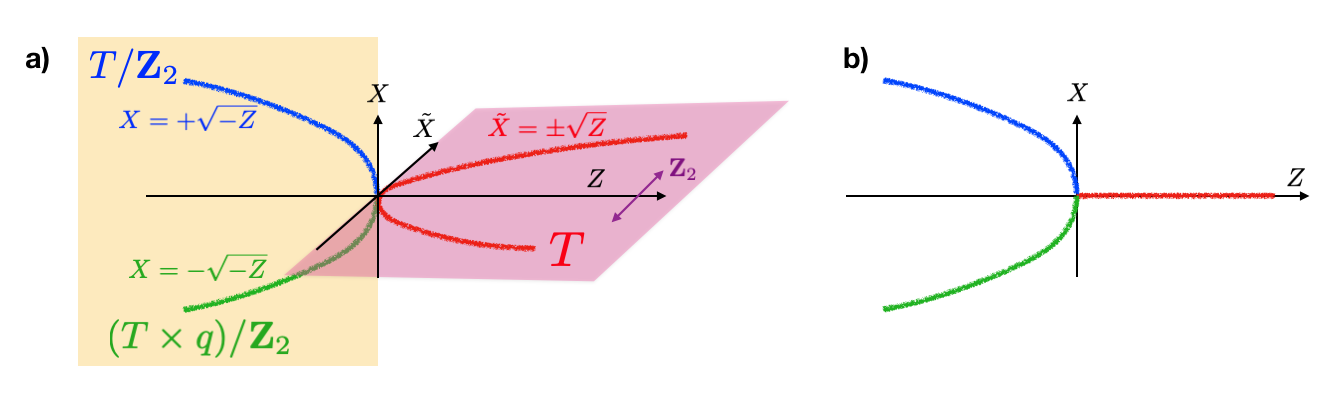}
\caption{\small a) Structure of the trivalent junction of the three theories. b) A simplified description.}
\label{fig:heterotic-junction}
\end{center}
\end{figure}

The configuration is shown in Figure \ref{fig:heterotic-junction}a. For simplicity, in (b) we display only the $(X,Z)$ plane, and project the ${\tilde X}=\sqrt{Z}$ branch onto the $Z$ direction to simplify the depiction.

We will exploit this construction with bosonic $T$ in the following section, and latter generalize to similar $\Z_2$-based junctions with fermionic $T$.

\section{Junctions of three 10d heterotics}
\label{sec:junctions-10d}

\begin{figure}[htb]
\begin{center}
\includegraphics[scale=.35]{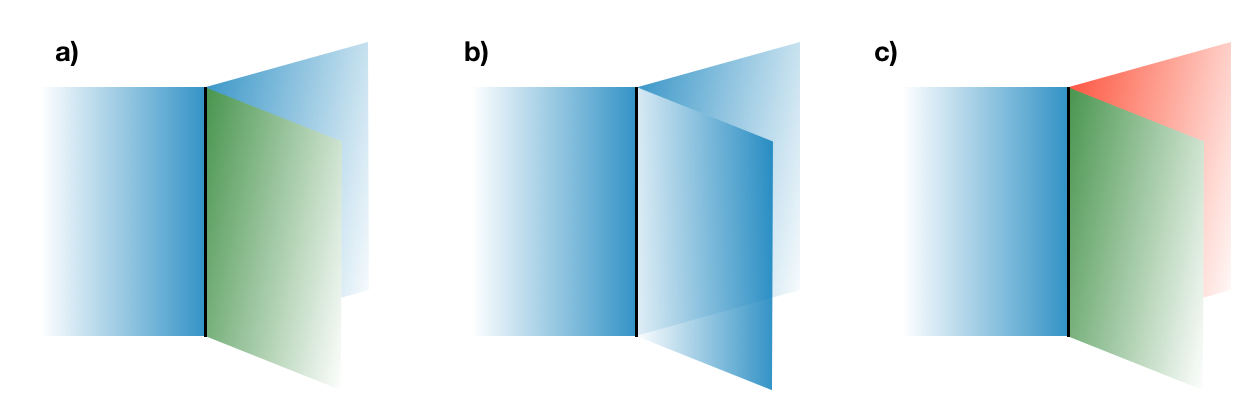}
\caption{\small a) Defect junction. b) Triple junction. c) Totally asymmetric junction.}
\label{fig:classification}
\end{center}
\end{figure}

In this section we exploit the $\Z_2$-based junctions introduced in the previous section to explicitly construct several classes of junctions of 10d heterotic theories. In general, we may classify the junctions according to number of branches supporting the same kind of 10d heterotic theory (up to an Arf factor):

\begin{itemize}

\item We call `defect junctions' (see Figure \ref{fig:classification}a) those in which two theories are of the same kind (up to a relative Arf), and different from the third. This is because the two identical theories can be regarded as a single one in full 10d spacetime (with the Arf factor accounting for the orientation flip), in which the junction with the third branch can be regarded as a codimension-1 defect. We refer to the latter as the branch theory, which thus ends on the host theory describing the combination of the two other branches.  

\item We call `triple junctions' (see Figure \ref{fig:classification}b) those in which all three theories are of the same kind (up to Arf factors). Some triple junctions may be regarded as defect junctions in which two of the branches combine into the host theory, and the third is regarded as the branch theory. 

\item Finally, we call `totally asymmetric junctions' (see Figure \ref{fig:classification}c) those in which the three branches support different heterotic theories. The prototypical example is the junction of the three 10d non-tachyonic heterotics in \cite{Tachikawa:2026top}, c.f. section \ref{sec:tachikawa-construction}.

\end{itemize}

The term `defect junction' also evokes the fact that, upon tachyon condensation c.f. section \ref{sec:junctions-subcritical}, the branch theory will often be associated to a lower-dimensional defect (a heterotic brane) of the host theory c.f. section \ref{sec:heterotic-branes}. In this work we will mainly focus on defect junctions and triple junctions. 

\subsection{Defect junctions with 10d supersymmetric heterotic hosts}
\label{sec:junction-one-nonsusy-two-susy}

In this section we consider junctions of one 10d non-supersymmetric heterotic and two 10d supersymmetric heterotics. The junction of the three non-tachyonic 10d heterotics, reviewed in section \ref{sec:tachikawa-construction}, is a particular example of a totally asymmetric junction, in which the 10d non-supersymmetric branch is the $SO(16)\times SO(16)$ theory. However we will be more interested in defect junctions,  and in this section focus on those with a 10d tachyonic heterotic branch theory, and a 10d supersymmetric heterotic host. Defect junctions with non-supersymmetric heterotic hosts are postponed to sections \ref{sec:junction-one-nonsusy-two-tachyonic} and \ref{sec:junction-one-nonsusy-two-so16} (and defect junctions with 10d non-tachyonic branch theories are not possible, by arguments to be explained in section \ref{sec:tmf-10d}).

Defect junctions with a 10d supersymmetric heterotic host theory admit a very uniform description using the construction of $\Z_2$-based junctions and the fermionization. Recall that the branches in the $\Z_2$-based junctions in section \ref{sec:tachikawa-construction} is a bosonic\footnote{We recall that we use `bosonic' and `fermionic' for the supersymmetric and non-supersymmetric 10d heterotics, according to the corresponding nomenclature for their left-moving sectors, as reviewed in section \ref{sec:10d-heterotics-fermionization}.} theory $T$ with some non-anomalous  $\Z_2$ symmetry, the bosonic quotient theory $T/\Z_2$, and the fermionic theory
$(T\times q)/\Z_2$, i.e. the fermionization of $T$ by the $\Z_2$. As reviewed in section \ref{sec:10d-heterotics-fermionization}, the classification of non-anomalous $\Z_2$ symmetries for the two bosonic CFTs (corresponding to the left-moving sector of the two 10d supersymmetric heterotics), and the resulting fermionic CFTs (corresponding to the 10d non-supersymmetric heterotics), was carried out in \cite{BoyleSmith:2023xkd}. Therefore, using those $\Z_2$ symmetries of the bosonic theory $T$ and extending them to a ${\tilde \Z_2}$ acting also on the tilded coordinates ${\tilde X},{\tilde \lambda}$, we can obtain a number of junctions. We have indicated with checkmarks in the first two rows of table \ref{table:junctions-10d}. Explicitly, and in order of decreasing number of tachyons in the non-supersymmetric branches, we have: 

\begin{table}[h]
\renewcommand{\arraystretch}{1.25}
\centering
\begin{tabular}{c|cccccc}
10d Host$\backslash$  \begin{sideways}  10d Branch  \end{sideways} &  \begin{sideways}$SO(32)$ \end{sideways} & \begin{sideways} $E_8\times SO(16)$  \end{sideways} & \begin{sideways} $SO(24)\times SO(8)$  \end{sideways} & \begin{sideways} $[E_7\times SU(2)]^2$  \end{sideways} & \begin{sideways} $U(16)$  \end{sideways} &  \begin{sideways} $(E_8)_2$  \end{sideways}  \\
\hline\hline
$Spin(32)/\Z_2$   & \yes &  & \yes && \yes & \\
$E_8\times E_8$  &  &   \yes & & \yes & & \yes\\
\hline\hline
$SO(32)$ &\yes &  &  & &&\\
$E_8\times SO(16)$   &\yes  & \yes &  &  &   &   \\
$SO(24)\times SO(8)$ & \yes & \yes  & \yes &  &  &   \\
$[E_7\times SU(2)]^2$   &  & \yes  &  \yes & \yes &  &  \\
$U(16)$ &  &   & \yes  &  \yes & \yes &  \\
$(E_8)_2$   &  &   &   & \yes  &  \yes & \yes \\
\hline\hline
$SO(16)\times SO(16)$ &  & \yes  & \yes  & \yes  & \yes  & \yes   \\
\hline
\end{tabular}
\caption{\small 
The defect junctions of 10d heterotic theories from the $\Z_2$-based construction. The leftmost column provides the 10d host theory and the topmost row provides the 10d branch theory. Checkmarks indicate the junctions possible within our $\Z_2$-based construction, while empty entries indicate junctions not obtained this way, but may be possible in other constructions. Checkmarks in the three blocks of rows indicate defect junctions with 10d supersymmetric heterotic hosts (section \ref{sec:junction-one-nonsusy-two-susy}), with 10d tachyonic heterotic hosts (section \ref{sec:junction-one-nonsusy-two-tachyonic}), or with a 10d $SO(16)\times SO(16)$ theory host (section \ref{sec:junction-one-nonsusy-two-so16}).
}
\label{table:junctions-10d}
\end{table}

\begin{itemize}

\item Junction of two 10d $Spin(32)/\Z_2$ and one 10d $SO(32)$ theories (defect junction of a 10d $SO(32)$ branch theory ending on a 10d $Spin(32)/\Z_2$ host). This is obtained by taking $T$ to be the $Spin(32)/\Z_2$ and the $\Z_2$ symmetry $\langle 0\rangle_1$ in \cite{BoyleSmith:2023xkd}.  

\item Junction of two 10d $E_8\times E_8$ and one 10d $E_8\times SO(16)$ theories (10d $E_8\times SO(16)$ branch ending on a 10d $E_8\times E_8$ host). This is obtained by taking $T$ to be the $E_8\times E_8$ theory, and the $\Z_2$ symmetry $a_2$ in \cite{BoyleSmith:2023xkd}. 

\item Junction of two 10d $Spin(32)/\Z_2$ and one 10d $SO(24)\times SO(8)$ theories (10d $SO(24)\times SO(8)$ branch ending on a 10d $Spin(32)/\Z_2$ host), obtained by taking $T$ to be the $Spin(32)/\Z_2$ and the $\Z_2$ symmetry $\langle 4\rangle$ in \cite{BoyleSmith:2023xkd}.

\item Junction of two 10d $E_8\times E_8$ and one 10d $[E_7\times SU(2)]^2$ theories (10d $[E_7\times SU(2)]^2$ branch ending on a 10d $E_8\times E_8$ host), obtained by taking $T$ to be the $E_8\times E_8$ theory, and the $\Z_2$ symmetry $b_1b_2$ in \cite{BoyleSmith:2023xkd}.

\item Junction of two 10d $Spin(32)/\Z_2$ and one 10d $U(16)$ theories (10d $U(16)$ branch ending on a 10d $Spin(32)/\Z_2$ host), obtained by taking $T$ to be the $Spin(32)/\Z_2$ and the $\Z_2$ symmetry $\langle 0,16\rangle_0$ in \cite{BoyleSmith:2023xkd}.

\item Junction of two 10d $E_8\times E_8$ and one 10d $(E_8)_2$ theories (10d $(E_8)_2$ branch ending on a 10d $E_8\times E_8$ host), obtained by taking $T$ to be the $E_8\times E_8$ theory, and the $\Z_2$ symmetry $\sigma$ in \cite{BoyleSmith:2023xkd}.

\item For completeness, we also include the totally asymmetric junction of one $E_8\times E_8$, one $Spin(32)/\Z_2$ and one $SO(16)\times SO(16)$ theories, which is constructed in analogy with the above ones. This is the original junction proposed in \cite{Altavista:2026edv} and constructed in \cite{Tachikawa:2026top}. It can be obtained by taking $T$ to be the $E_8\times E_8$ theory, and the $\Z_2$ symmetry $a_1a_2$ in \cite{BoyleSmith:2023xkd}, or by taking $T$ to be the $Spin(32)/\Z_2$ and the $\Z_2$ symmetry $\langle 8\rangle$ in \cite{BoyleSmith:2023xkd} (both choices differ in an Arf factor in the resulting $SO(16)\times SO(16)$ theories).

\end{itemize}

The discussion of the chiral flow in these junctions is postponed to section \ref{sec:tmf-10d}.

The common structure of the defect junctions with one tachyonic branch ending on a 10d supersymmetric host can be described as follows. Recall the fermionization relations (\ref{eq:review-bos-ferm}), in particular (\ref{cft-equivalences}), which we recall for convenience,
\beqa
G_1= [H_k\times SO(n)_1]/(-1)^{F_{L}}
\label{fermionization-junction}
\eeqa
which states that the 10d $H_k\times SO(n)_1$ non-supersymmetric heterotic theory arises as a fermionization of the 10d supersymmetric heterotic with gauge group $G$. Then our construction provides a junction of one 10d $H_k\times SO(n)_1$ non-supersymmetric heterotic and two supersymmetric heterotics with gauge group $G$. Namely a defect junction of a 10d $H_k\times SO(n)_1$ tachyonic heterotic branch theory ending on a 10d supersymmetric heterotic host with gauge group $G$.

In short, the 10d $E_8\times E_8$ heterotic host has defect junctions with all 10d tachyonic heterotics corresponding its fermionizations, namely with $E_8\times SO(16)$, $[E_7\times SU(2)]^2$, or $(E_8)_2$ branch theories. The 10d $Spin(32)/\Z_2$ heterotic host has defect junctions with all 10d tachyonic heterotics corresponding to its fermionizations, namely $SO(32)$, $SO(24)\times SO(8)$, or $U(16)$ branch theories. The fermionizations leading to the non-tachyonic $SO(16)\times SO(16)$ theory underlie not a defect junction, but rather the totally asymmetric junction of the three 10d non-tachyonic heterotics.

The above defect junctions involve one tachyonic branch, so it is natural to ask about the fate of the junction upon tachyon condensation, in the spirit of section \ref{sec:tachyon-condensation}. We postpone the discussion to section \ref{sec:tachyon-condensation-junction}, and continue discussing other interesting junctions of 10d non-supersymmetric theories.

\subsection{Defect junctions with 10d tachyonic heterotic hosts}
\label{sec:junction-one-nonsusy-two-tachyonic}

In this section we focus on the construction of junctions of three 10d heterotic theories, focusing on defect junctions with one 10d tachyonic heterotic branch ending on a different 10d tachyonic heterotic host theory. Namely, a junction of three tachyonic heterotics, with two of them being equal, but different from the third (the case of triple junctions of three identical theories will be discussed in section \ref{sec:triple-junctions-tachyonic}).

 We note that the construction of some of these junctions is provided in appendix \ref{app:z2z2} using the $\Z_2\times\Z_2$ orbifold construction in \cite{Altavista:2026edv}. Here we rather provide their construction using the $\Z_2$-based construction, extending that in section \ref{sec:tachikawa-construction}. We emphasize that this in principle only provides a subset of all possible junctions, which we indicate with checkmarks in table \ref{table:junctions-10d}. Other junctions, which correspond to empty slots in the table, may be possible in other constructions (in fact, the considerations in section \ref{sec:tmf-10d} suggest that the whole table can be populated). The reason to stick to a particular construction is that it will allow for a precise analysis of closed tachyon condensation processes and hence to carve out junctions involving non-tachyonic subcritical heterotics in section \ref{sec:junctions-subcritical}.

The idea is hence to use the same $(0,1)$ sector of extra fields as in section \ref{sec:tachikawa-construction}, focusing on the case of fermionic $T$, again with a non-anomalous $\Z_2$ symmetry. The fermionic nature of $T$ modifies aspects of the general discussion in section \ref{sec:tachikawa-construction}, since for instance $T/\Z_2$ can be either bosonic or fermionic, and the interpretation of $(T\times q)/\Z_2$ may in general be not direct in terms of fermionization/bosonization. The discussion is therefore naturally organized in terms of characterizing $\Z_2$ symmetries of fermionic theories such that the orbifolds $T/\Z_2$ and $(T\times q)/\Z_2$ are the same 10d heterotic theory (modulo an Arf). In the following sections we analyze several kinds of such $\Z_2$ symmetries, and use them to construct an interesting set of defect junctions. Note however that we regard these as a large illustrative class, with no claim of being a complete classification, even within $\Z_2$-based constructions (see \cite{Altavista:2026aaa} for interesting steps towards a systematic characterization of $\Z_2$ symmetries of fermionic theories).

\subsubsection{Warmup: Defect junctions for 10d supersymmetric theories revisited}
\label{sec:junction-one-nonsusy-two-susy-revisited}
 
To illustrate the construction of $\Z_2$-based junctions with fermionic $T$, and to show that this class is indeed fairly rich, we start with a natural choice of $\Z_2$ symmetries, which in fact reproduces the defect junctions with 10d supersymmetric host constructed in section \ref{sec:junction-one-nonsusy-two-susy}. 

Let us start with the relation (\ref{fermionization-junction}) between CFTs, which implies that the 10d tachyonic $H_k\times SO(n)_1$ theory arises from the fermionization of the 10d supersymmetric heterotic with group $G$. In the fermionic theory there is a $\Z_2$ generated by $(-1)^{F_L}$, where $F_L$ is the corresponding fermion number. Hence, we can take the theory $T$ to be given by the fermionic theory $H_k\times SO(n)_1$, and take the $\Z_2$ corresponding to $(-1)^F$. Then, the theory $T/\Z_2$ in the junction corresponds to the bosonic theory $G$. Finally, the theory $(T\times q)/\Z_2$  can be shown to correspond to another version of the bosonic theory $G$, with an extra Arf factor. This provides a new perspective from which to recover the defect junctions of 10d tachyonic heterotics ending on 10d supersymmetric heterotic hosts in section \ref{sec:junction-one-nonsusy-two-susy}, indicated as checkmarks in the first two rows of table \ref{table:junctions-10d}.

\subsubsection{Defect junctions with 10d tachyonic hosts: First contact}
\label{sec:tntn1-defect-junctions}

In this section we start considering other kinds of $\Z_2$ symmetries, which lead to generate junctions in which all three branches are fermionic. We note again that we provide a fairly rich list of junctions, but with no claim that the classification is complete, even within the restricted context of the $\Z_2$-based junctions.

We now generalize the strategy of the previous section by considering a fermionic theory $T$, but choose a $\Z_2$ such that $T/\Z_2$ and $(T\times q)/\Z_2$ are two fermionic theories of the same kind. A simple class of such $\Z_2$ symmetries are those already described in section \ref{sec:nonsusy-10d-heterotics}, namely $\Z_2$ symmetries acting on sets of 16 fermions in the free-fermion realization. For instance, taking $T$ to be the $SO(32)$ theory and using a $\Z_2$ generated by $\omega_1$ in table \ref{table:signs}, then $T/\Z_2$ is a 10d $E_8\times SO(16)$ theory and it is easy to show that $(T\times q)/\Z_2$ is another 10d $E_8\times SO(16)$ theory (see appendix \ref{app:fermionic-z2} for details on the construction and further examples). We highlight the fact that there is a relative Arf theory between the two 10d $E_8\times SO(16)$ theories, so that they recombine into a single host theory on which the 10d $SO(32)$ branch theory is ending.

The above discussion admits a straightforward generalization, by taking $T$ to the the ${\cal T}_r$ theory (i.e. that obtained from the $SO(32)$ diagonal theory by gauging the $(\Z_2)^r$ symmetry generated by $\omega_1,\ldots,\omega_r$ in table \ref{table:signs}, and the $\Z_2$ generated by $\omega_{r+1}$, to obtain a junction of one ${\cal T}_r$ and two ${\cal T}_{r+1}$ theories. Namely, a defect junction of one ${\cal T}_r$ branch theory ending on a 10d ${\cal T}_{r+1}$ host theory. These junctions are, explicitly:

\begin{itemize}

\item Defect junction of a 10d $SO(32)$ theory ending on a 10d $E_8\times SO(16)$ host.

\item Defect junction of a 10d $E_8\times SO(16)$ theory ending on a 10d $SO(24)\times SO(8)$ host.

\item Defect junction of a 10d $SO(24)\times SO(8)$ theory ending on a 10d $[E_7\times SU(2)]^2$ host.

\item Defect junction of a 10d $[E_7\times SU(2)]^2$ theory ending on a 10d $U(16)$ host.

\item Defect junction of a 10d $U(16)$ theory ending on a 10d $(E_8)_2$ host.

\end{itemize}

These junctions can be regarded as descending from the first (generated using the ${\tilde Z}_2$ generated by $\omega_1$), by acting with additional fermionic symmetries $\omega_2,\ldots,\omega_{r+1}$ on the 32 fermions of the 10d theories. The junctions in this set are indicated by the checkmarks just  below the diagonal in the second block of rows in table \ref{table:junctions-10d}. We now turn to considering other possible $\Z_2$ symmetries.

\subsubsection{More defect junctions with 10d tachyonic hosts}
\label{sec:tntm-defect-junctions}

We now consider the construction of other defect junctions with 10d tachyonic hosts. This corresponds to characterizing other $\Z_2$ symmetries of the fermionic theory $T$ such that $T/\Z_2$ and $(T\times q)/\Z_2$ both correspond to the same fermionic theory, in particular a tachyonic one. 

Although our aim is not to carry out a complete classification, we would like to mention a strategy to construct further examples, using the $\Z_2$ symmetries studied in  \cite{Altavista:2026aaa}, as follows. The results in \cite{BoyleSmith:2023xkd} provide a classification of anomaly-free $\Z_2$ symmetries of bosonic CFTs, and the construction of fermionic CFTs with respect to each one of these symmetries. One can then explore the fate of the other $\Z_2$ symmetries in that fermionized theory. In favorable circumstances, this leads to the construction of (possibly new) $\Z_2$ symmetries of the fermionic theory, which we can exploit to build new $\Z_2$-based junctions (and in fact, to recover those in the previous section). 

For illustration, let us consider one particular example (see appendix \ref{app:fermionic-junctions-partition-functions} for details on the general construction, and other examples). Consider the bosonic CFT describing the left-moving sector of the $Spin(32)/\Z_2$ theory, and the four anomaly-free $\Z_2$ symmetries classified in \cite{BoyleSmith:2023xkd}. They were denoted by $\langle 0\rangle_1$, $\langle 4\rangle$, $\langle 0,16\rangle_0$, and $\langle 8\rangle$, and lead to the  $SO(32)$, $SO(24)\times SO(8)$, $U(16)$ and $SO(16)\times SO(16)$ theories, respectively. Let us focus on the fermionization by $\langle 0\rangle_1$, which leads to the $SO(32)$ theory, and consider lifting to it the $\Z_2$ associated to $\langle 4\rangle$. There are several such possible lifts, considered in \cite{Altavista:2026aaa}, so let us focus on that denoted by $-\hat{h}_1$ there. This acts by flipping 24 of the 32 left-moving fermions, so it is anomaly-free (since anomalies of chiral $\Z_2$ symmetries are $\Z_8$-valued), but the resulting theory does not contain a bosonic sector due to the backfiring bosonization in \cite{BoyleSmith:2024qgx} (in other words, the anomaly in the sum over spin structures is $\Z_{16}$-valued). Considering the theory $T$ to be the $SO(32)$ theory, and building the junction with this latter $\Z_2=\langle -\hat{h}_1\rangle$, the resulting quotient $T/\Z_2$ is the $SO(24)\times SO(8)$ heterotic, and the theory $(T\times q)/\Z_2$ (associated to a $\Z_2=\langle \hat{h}'_1 \rangle$ in \cite{Altavista:2026aaa}) is another $SO(24)\times SO(8)$ heterotic, with an extra Arf factor. Hence, we have constructed a new defect junction of a 10d $SO(32)$ branch theory ending on a 10d $SO(24)\times SO(8)$ host. 

Let us briefly mention the defect junctions with 10d tachyonic hosts which can be built this way (junctions from liftings of $\Z_2$ symmetries with $SO(16)\times SO(16)$ host are postponed to section \ref{sec:junction-one-nonsusy-two-so16}), using the notation in \cite{Altavista:2026aaa}. For convenience, in table~\ref{table:lifted-symmetries} we recall the bosonic $\Z_2$ symmetries of $Spin(32)/\Z_2$ and $E_8\times E_8$ to which the symmetries $h_i$ used in this paper correspond, in the notation of \cite{Altavista:2026aaa}. The same bosonic class may appear more than once for a given fermionic theory $F$, since different $h_i$ correspond to inequivalent embeddings with respect to the symmetry used to fermionize.

\begin{table}[h]
\centering
\renewcommand{\arraystretch}{1.15}
\begin{tabular}{|c|c|c|c|c|}
\hline
Bosonic theory & $F$ & Fermionizing $\Z_2$ & $h_i$ & Bosonic $\Z_2$ \\
\hline\hline
\multirow{8}{*}{$Spin(32)/\Z_2$} & $32\psi$ & $\langle 0\rangle_1$ & $h_1$ & $\langle 4\rangle$ \\
\cline{2-5}
 & $F^{D_{16}^+}$ & $\langle 8\rangle$ & $h_6$ & $\langle 8\rangle$ \\
\cline{2-5}
 & \multirow{3}{*}{$\overline{(D_{12})_1}\times8\psi$} & \multirow{3}{*}{$\langle 4\rangle$} & $h_2$ & $\langle 4\rangle$ \\
 & & & $h_5$ & $\langle 4\rangle$ \\
 & & & $h_7$ & $\langle 0,16\rangle_0$ \\
\cline{2-5}
 & \multirow{2}{*}{$\overline{(A_{15})_1}\times2\psi$} & \multirow{2}{*}{$\langle 0,16\rangle_0$} & $h_1$ & $\langle 4\rangle$ \\
 & & & $h_2$ & $\langle 8\rangle$ \\
\hline
\multirow{8}{*}{$E_8\times E_8$} & \multirow{3}{*}{$(E_8)_1\times16\psi$} & \multirow{3}{*}{$\langle a_1\rangle$} & $h_1$ & $\langle a_1\rangle$ \\
 & & & $h_2$ & $\langle b_1b_2\rangle$ \\
 & & & $h_3$ & $\langle a_1\rangle$ \\
\cline{2-5}
 & \multirow{3}{*}{$\overline{(E_7)_1^2}\times4\psi$} & \multirow{3}{*}{$\langle b_1b_2\rangle$} & $h_1$ & $\langle a_1\rangle$ \\
 & & & $h_6$ & $\langle a_1a_2\rangle$ \\
 & & & $h_7$ & $\langle \sigma\rangle$ \\
\cline{2-5}
 & \multirow{2}{*}{$\overline{(E_8)_2}\times\psi$} & \multirow{2}{*}{$\langle \sigma\rangle$} & $h_1$ & $\langle a_1a_2\rangle$ \\
 & & & $h_2$ & $\langle b_1b_2\rangle$ \\
\hline
\end{tabular}
\caption{Bosonic $\Z_2$ symmetries corresponding to the symmetries $h_i$ of \cite{Altavista:2026aaa} whose lifts are used to build the junctions in this paper. We only list the $h_i$ used here; the complete list can be found in \cite{Altavista:2026aaa}.}
\label{table:lifted-symmetries}
\end{table}

\begin{itemize}

\item Defect junction of a 10d $SO(32)$ branch theory ending on a 10d $SO(24)\times SO(8)$ host theory. Obtained from the lifts $\langle -\hat h_1\rangle$ and $\langle \hat h'_1\rangle$ of $h_1$ through the fermionization of the $Spin(32)/\Z_2$ theory with $\langle 0\rangle_1$.

\item Defect junction of a 10d $E_8\times SO(16)$ branch theory ending on a 10d $E_7\times SU(2)\times E_7\times SU(2)$ host theory. Obtained from the lifts $\langle -\hat h_2\rangle$ and $\langle \hat h'_2\rangle$ of $\langle h_2 \rangle$ through the fermionization of the $E_8\times E_8$ theory with $\langle b_1b_2\rangle$.

\item Defect junction of a 10d $SO(24)\times SO(8)$ branch theory ending on a 10d $U(16)$ host theory. Obtained from the lifts $\langle -\hat h_7\rangle$ and $\langle \hat h'_7\rangle$ of $\langle h_7 \rangle$ through the fermionization of the $Spin(32)/\Z_2$ theory with $\langle 0,16\rangle_0$.

\item Defect junction of a 10d $E_7\times SU(2)\times E_7\times SU(2)$ branch theory ending on a 10d $(E_8)_2$ host theory. Obtained from the lifts $\langle \hat h_7\rangle$ and $\langle -\hat h'_7\rangle$ of $h_7$ through the fermionization of the $E_8\times E_8$ theory with $\langle \sigma\rangle$.

\end{itemize}

These are indicated as the checkmarks in the lowest diagonal of the second block of rows in table \ref{table:junctions-10d}.

\subsection{Defect junctions with 10d $SO(16)\times SO(16)$ host}
\label{sec:junction-one-nonsusy-two-so16}

In this section we again consider $\Z_2$ symmetries of a fermionic theory $T$, such that both $T/\Z_2$ and $(T\times q)/Z_2$ are the fermionic $SO(16)\times SO(16)$ theory. We note that in all these junctions, the two $SO(16)\times SO(16)$ theories differ by an Arf, as befits the orientation flip required for their recombination into a host theory in full 10d spacetime. 
Skipping the details, the list of junctions and $\Z_2$ symmetries used (see Table \ref{table:lifted-symmetries}), is given by

\begin{itemize}

\item Junction of a 10d $E_8\times SO(16)$ ending on a 10d $SO(16)\times SO(16)$ host, obtained by the lifts by the lifts $\langle -\hat h_1\rangle$ and $\langle \hat h'_1\rangle$ of $\langle h_1\rangle$ through the fermionization of the $E_8\times E_8$ theory with $\langle a_1a_2\rangle$.

\item Junction of a 10d $SO(24)\times SO(8)$ ending on a 10d $SO(16)\times SO(16)$ host, obtained by a lift $\langle -\hat h_2\rangle$ and $\langle \hat h'_2\rangle$ of $\langle h_2\rangle $ through the fermionization of the $Spin(32)/\Z_2$ theory with $\langle 8\rangle$.

\item Junction of a 10d $[E_7\times SU(2)]^2$ ending on a 10d $SO(16)\times SO(16)$ host, obtained by a lift $\langle -\hat h_6\rangle$ and $\langle \hat h'_6\rangle$ of $\langle h_6\rangle$ through the fermionization of the $E_8\times E_8$ theory with $\langle a_1a_2\rangle$.

\item Junction of a 10d $U(16)$ ending on a 10d $SO(16)\times SO(16)$ host, obtained by a lift $\langle -\hat h_2\rangle$ and $\langle-\hat h'_2\rangle$ of $\langle h_2 \rangle $ through the fermionization of the $Spin(32)/\Z_2$ theory with $\langle 8\rangle$.

\item Junction of a 10d $(E_8)_2$ ending on a 10d $SO(16)\times SO(16)$ host, obtained by a lift $\langle -\hat h_1\rangle$ and $\langle \hat h'_1\rangle$ of $\langle h_1\rangle$ through the fermionization of the $E_8\times E_8$ theory with $\langle a_1a_2\rangle$.

\end{itemize}

We note that some of these junctions can also be obtained by introducing discrete torsion in the corresponding junctions with an $E_8\times E_8$ host. We also highlight that it is interesting that the 10d $SO(16)\times SO(16)$ host theory admits defect junctions with most of the 10d non-tachyonic heterotics, a fact which we will relate to more fundamental ideas in sections \ref{sec:junctions-subcritical} and \ref{sec:heterotic-branes}. Finally, we also note that interestingly there is no defect junction of a $SO(32)$ theory ending on a $SO(16)\times SO(16)$ host. In fact, it can be shown rigorously that there is no $\Z_2$ symmetry which can do the job \cite{Altavista:2026aaa}, although we have not found a fundamental reason for this amusing absence.

\subsection{Triple junctions of three identical 10d theories}
\label{sec:triple-junctions}

In this section we consider the construction of triple junctions, namely junctions of three 10d string theories of the same kind. We note that the junction of three 10d $E_8\times SO(16)$ theories was explicitly constructed in \cite{Altavista:2026edv} in terms of a $\Z_2\times \Z_2$ orbifold; in fact in appendix \ref{sec:junctions-z2z2} we use this $\Z_2\times\Z_2$-based construction to build triple junctions of any of the 10d tachyonic heterotics.

In this section we briefly describe triple junctions built using the $\Z_2$-based construction in previous sections, i.e. using a $\Z_2$ symmetry of a fermionic theory $T$ such that $T$, $T/\Z_2$ and $(T\times q)/Z_2$ are all the same fermionic theory. We sketch the main ideas, leaving some detailed computations in some illustrative examples for appendix \ref{app:fermionic-z2}.

\subsubsection{Triple junctions of three identical 10d tachyonic theories}
\label{sec:triple-junctions-tachyonic}

We start with the realization of triple junctions of 10d tachyonic theories using the $\Z_2$-based construction. It is easy to show, using the liftings of $\Z_2$ symmetries in \cite{Altavista:2026aaa}, that it is possible to construct triple junctions of any 10d tachyonic heterotic in this framework. As a particular example, the construction of the triple junction of 10d $SO(32)$ heterotics is provided in appendix \ref{app:fermionic-junctions-partition-functions}, and that for $SO(24)\times SO(8)$ theories is in appendix \ref{app:triple-junction-so24so8}. 

Using those techniques, a list of $\Z_2$-based triple junctions of 10d tachyonic heterotics are (using the notation in \cite{Altavista:2026aaa} for the $\Z_2$ generators, see Table \ref{table:lifted-symmetries}):

\begin{itemize}

\item{Junction of three  10d $SO(32)$ heterotics, obtained from a $\Z_2$ given by the lifts $\langle \hat h_1\rangle$ and $\langle -\hat h'_1\rangle$ of $\langle h_1\rangle$. }

\item{Junction of three 10d $E_8\times SO(16)$ theories, obtained from a $\Z_2$ given by the lifts $\langle -\hat h_3\rangle$ and $\langle \hat h'_3\rangle$ of $\langle h_3\rangle$. The same junction can be obtained by using $h_2$ and $-h_2'$.}
 
\item{Junction of three 10d $SO(24)\times SO(8)$ theories, obtained from a $\Z_2$ given by the lifts $\langle -\hat h_5\rangle$ and $\langle \hat h'_5\rangle$ of $\langle h_5\rangle $. The same junction can also be obtained by using $\hat h_7$ and $-\hat h_7'$.}

\item{Junction of three 10d $[E_7\times SU(2)]^2$ theories, obtained from a $\Z_2$ given by the lifts $\langle -\hat h_1\rangle$ and $\langle \hat h'_1\rangle$ of $\langle h_1\rangle$. It can also be constructed using $\hat h_7$ and $-\hat h_7'$.}

\item{Junction of three 10d $U(16)$ theories, obtained from a $\Z_2$ given by the lifts $\langle -\hat h_1\rangle$ and $\langle \hat h'_1\rangle$ of $\langle h_1\rangle $.}

\item{Junction of three 10d $(E_8)_2$ theories, obtained from a $\Z_2$ given by the lifts $\langle -\hat h_2\rangle$ and $\langle \hat h'_2\rangle$ of $\langle h_2 \rangle$.}

\end{itemize}

These correspond to the diagonal entries in the second block of rows in table \ref{table:junctions-10d}. Let us note for future convenience that in these construction, some of the tachyons of the theory $T$ are projected out by the $\Z_2$ in the $T/\Z_2$ and $(T\times q)/\Z_2$ branches, but arise back in the corresponding twisted sectors. This will have important consequences for the process of tachyon condensation in section \ref{sec:triple-junction-subcritical}.

\subsubsection{Triple junction of three 10d $SO(16)\times SO(16)$ theories}
\label{sec:triple-so16so16}

In this section we explain a construction of the triple junction of three 10d $SO(16)\times SO(16)$ theories, as follows. Consider the 10d $SO(16)\times SO(16)$ theory as arising from the fermionization of the $Spin(32)/\Z_2$ by the $\Z_2$ $\langle 8\rangle$ in \cite{BoyleSmith:2023xkd}, see section \ref{sec:10d-heterotics-fermionization}, $T=F(Spin(32)/\Z_2;\langle 8\rangle)$. This corresponds to flipping a set of 16 fermions, which splits the current algebra in two copies of $D_8$. In order to define the $\Z_2$ to build the junction, let us split each of the two $D_8$ blocks in the current algebra as two $D_4$ blocks, so that the full current algebra has a structure $(A,K;A',K')$. Let us now consider lifting to this theory a different action $k$ of $\langle 8\rangle$, which flips the 16 fermions associated to the blocks $A, A'$. In the notation of \cite{Altavista:2026aaa}, $k$ is the symmetry $h_6$ of $T$ (see table~\ref{table:lifted-symmetries}). All its four lifts $\pm\hat h_6$, $\pm\hat h'_6$ to $T$ give the $SO(16)\times SO(16)$ theory upon gauging; for concreteness we pick $\Z_2=\langle -\hat h_6\rangle$, for which $(T\times q)/\Z_2$ is associated to $\langle \hat h'_6\rangle$ (the choice $\langle \hat h_6\rangle$, $\langle -\hat h'_6\rangle$ works equally well). Then the orbifolds $T/\Z_2$ and $(T\times q)/\Z_2$ correspond both to the $SO(16)\times SO(16)$ theory, associated to the pairings of blocks $(A,A';K,K')$ and $(A,K';A',K)$, respectively. 

We note that in this case there is no relative Arf factor among the branches, so they all correspond to 10d $SO(16)\times SO(16)$ theories with the same chiralities for fermions with the same relative orientation with respect to the junction (i.e. all incoming). As explained in \cite{Tachikawa:2024ucm}, reviewed in appendix \ref{app:tmf-nontachyonic-10d}, and emphasized in the next section, this is precisely the required pattern for this junction to be allowed by the $\Z_3$ TMF class carried by this theory.

\subsection{TMF classes of 10d tachyonic heterotics}
\label{sec:tmf-10d}

We can now use the junctions in the previous sections to obtain information about the TMF classes of the different 10d heterotics. TMF classes and their role in characterizing non-trivial (worldsheet cobordism) charges of heterotic theories are reviewed in appendix \ref{app:tmf}. Morally, a non-trivial TMF class for a theory (or a combination of theories) represents an obstruction to admit a bordism to nothing (i.e. an ETW or boundary configuration) within the regime of string perturbation theory. Notice that this is a very general notion of cobordism, which includes any generalized (even non-geometric) bordism as long as it admits a reliable worldsheet description, so we refer to them as worldsheet cobordisms. In other words, we allow for stringy effects, i.e. strong coupling effects in the 2d theory, as long as they are perturbative in spacetime. 

On the other hand, strong coupling effects in spacetime are excluded. This implies that worldsheet cobordisms, such as junctions, are relatively mild with respect to processes involving crossing among branches. For instance, as explained in the introduction, there are no mechanisms to gap chiral non-anomalous sets of fields, so the configurations must have a consistent chiral flow among different branches \cite{Altavista:2026edv}.

A particularly simple set of TMF classes are those of theories with vanishing elliptic genus. As reviewed in appendix \ref{app:tmf}, these classes form a finite abelian group $A_\nu$, where $\nu=2(c_R-c_L)$ is twice the difference of the relevant left- and right-moving central charges of the internal CFTs. For instance, the TMF classes of 10d heterotic theories with zero elliptic genus are classified by the group $A_{-32}\equiv\Z_3$. The generator can be represented as the TMF class of the $SO(16)\times SO(16)$ theory, or the difference between the TMF classes of the 10d $E_8\times E_8$ and $Spin(32)/\Z_2$ theories \cite{Tachikawa:2024ucm}. The fact that they define the same TMF class is encoded in the relation (\ref{tmf-junction-10d-nontachyonic}), which is the TMF expression of the cobordism represented by the junction of the three theories \cite{Tachikawa:2026top} c.f. section \ref{sec:tachikawa-construction}.

We already see that the fact that the class of the $SO(16)\times SO(16)$ theory is a generator of $\Z_3$ implies the TMF relation
\beqa
3\, [SO(16)\times SO(16)]=0 
\eeqa
This is precisely the content of the existence of the triple junction of $SO(16)\times SO(16)$ theories, constructed in section \ref{sec:triple-so16so16}.

We can now reverse the logic and use the junctions constructed in the previous sections to study the TMF classes of the 10d tachyonic theories (which to our knowledge have not been discussed in the literature). In fact, it is easy to use our junctions to argue that they are all in the trivial class, i.e. the trivial element in $A_{-32}=\Z_3$. This follows already from the defect junctions of 10d tachyonic branch theories ending on a 10d supersymmetric heterotic host in section \ref{sec:junction-one-nonsusy-two-susy}. Let us consider them in their formulation of section \ref{sec:junction-one-nonsusy-two-susy-revisited}. This involves one 10d tachyonic heterotic theory $T$ ending on a 10d supersymmetric heterotic host theory, namely two 10d identical supersymmetric heterotic theories $T/\Z_2$ and $(T\times q)/\Z_2$. As already explained, there is a flip in the relative orientation of the two 10d supersymmetric heterotic branches. This implies that the TMF classes of the two branches are opposite, and cancel in the right-hand side of the junction relation of TMF classes (\ref{tmf-class-relation-junction}), hence the class of the 10d heterotic branch must be trivial. The same conclusion of course follows from the realization of these junctions in \ref{sec:junction-one-nonsusy-two-susy}, where now $T$ and $T/\Z_2$ are the two identical 10d supersymmetric theories, which are on the same class, and $(T\times q)/\Z_2$ is the 10d tachyonic theory.

We note that the trivial TMF class of the 10d tachyonic heterotics can similarly be obtained from their defect junctions with a 10d $SO(16)\times SO(16)$ heterotic host, in section \ref{sec:junction-one-nonsusy-two-so16}, and is also compatible with the defect junctions with other 10d tachyonic heterotic host theories, in sections \ref{sec:tntn1-defect-junctions}, \ref{sec:tntm-defect-junctions}.

It is interesting to provide a direct argument for the triviality of the TMF classes of the 10d tachyonic heterotics, as a doublecheck of the junction arguments used above. In the language of 2d $(0,1)$ SQFTs, triviality in TMF implies that the 2d theory admits a deformation that triggers spontaneous supersymmetry breaking \cite{Gaiotto:2019asa,Gaiotto:2019gef}. This is easily implemented in any heterotic theory with tachyons, since they are related to the existence of decoupled left-moving fermions, i.e. invariant under all the $\Z_2$ gauge symmetries, in the free fermion formulation. Returning momentarily to the superfield notation, consider one of these Fermi multiplets $\Lambda^a=\lambda^a +\theta F^a$, with $F^a$ the auxiliary fields. We can turn on a $(0,1)$ superpotential 
\beqa
\int d^2x d\theta \,\sum_a \,\Lambda^a m^a
\label{supo-trivial-tmf}
\eeqa
where $m^a$ are constants. The sum runs over the $\Lambda$'s invariant under all $\Z_2$ gauge symmetries, to ensure invariance of the superpotential. The equations of motion for the auxiliary field give $F^a\sim m^a$, and integrating it out we obtain a 2d scalar potential $V\sim \sum_a (m^a)^2>0$, so both quantities signal spontaneous supersymmetry breaking (with the Goldstino given by $\sum_a m^ a \lambda^a$), and hence the existence of a worldsheet bordism to the trivial theory. 

The above superpotential morally corresponds to a constant tachyon background, and it should correspond to a bordism to nothing in spacetime, an ETW configuration. This can be studied in more detail by dressing (\ref{supo-trivial-tmf}) with a lightlike exponential $e^{\beta X^+}$ to turn it into an on-shell deformation. The analysis of the resulting theory is essentially identical to the lightlike tachyon condensation in the bosonic theory \cite{Hellerman:2006nx} (see also \cite{Angius:2022mgh}). In short, the a 2d scalar potential $\sim e^{2\beta X^+}$ expels all excitations in the spacetime region $X^+\to \infty$, while they can propagate in $X^+\to -\infty$. The configuration corresponds to a bubble of nothing propagating at the speed of light.

Since the superpotential (\ref{supo-trivial-tmf}) requires at least one decoupled fermion, the argument does not apply to non-tachyonic theories, which are indeed in non-trivial TMF classes as explained above. The same argument will also hold for subcritical heterotic theories in the coming sections: any tachyonic theory (more precisely, any theory with left-moving decoupled fermions) is in a trivial TMF class, while non-tachyonic ones (more precisely, with no decoupled fermions) is non-trivial in TMF.

Let us make some comments at this point:

\begin{itemize}

\item The triviality of the TMF class implies the existence of new interesting configurations for the 10d tachyonic heterotics. This includes domain walls between any two such theories, or the ETW configurations discussed above, all admitting a reliable worldsheet description. This may seem puzzling, since some of these theories have chiral field content, so the ETW configurations would seem to require strong coupling to gap it, as argued in the introduction. The puzzle is solved by noticing that the version of TMF we are discussing is symmetry-blind. Namely, it describes equivalence classes of 2d $(0,1)$ SQFTs by deformations which need not preserve the global symmetries. Equivalently, the worldsheet bordisms can break the spacetime gauge symmetries, and hence can turn the charged chiral fermion content into non-chiral under the unbroken symmetry, thus removing the obstruction for the ETW configuration. This is manifest in the deformation (\ref{supo-trivial-tmf}), which breaks the $SO(n)$ symmetry (the gauge symmetry of the decoupled fermion sector), thus erasing any chirality of the corresponding 10d theories.

\item A related comment is then that a proper discussion of the interplay of TMF classes and chirality under an unbroken symmetry $G$ requires the framework of $G$-equivariant TMF, which is much less understood (see e.g. \cite{gepner2023equivarianttopologicalmodularforms,Lin:2025hxr} for some recent developments). In this sense, the existence of non-trivial chiral flows \cite{Altavista:2026edv} in some junction should be understood as a relation in the $G$-equivariant TMF classes, for $G$ the common unbroken subalgebra of the three branches (with e.g. $G=SO(16)^2$ in the chiral flow in the junction of the three non-tachyonic 10d heterotics \cite{Tachikawa:2026top}). We leave a more systematic exploration of the interplay of unbroken symmetries, chiral flows, and $G$-equivariant TMF classes of our junctions for future work.

\item Let us also note that, still in the context of junctions, the triviality of TMF classes of the 10d tachyonic heterotics also implies that any entry in table \ref{table:junctions-10d} can be populated by some junction admitting a worldsheet description. As already explained, the entries with checkmarks are those for which we have found a realization in terms of a $\Z_2$-based construction (and some also admit a $\Z_2\times \Z_2$ orbifold construction in appendix \ref{sec:junctions-z2z2}). It would be interesting to explore other constructions to realize the remaining entries. 

\item One final remark. One may worry that the  triviality of the TMF class implies that the branches of the junction may simply detach from it (e.g. by the nucleation of an ETW brane), so there could be a question of stability of the configurations. Although this argument is correct from the TMF framework, we will argue in later sections that a 10d tachyonic heterotic can secretly encode non-trivial TMF classes of lower-dimensional subcritical heterotic theories, which are revealed only upon tachyon condensation. Hence, even though junctions of 10d tachyonic heterotics may be regarded as tautological from the perspective of TMF of 10d theories, they are in fact a fundamental stepping stone to construct junctions of non-tachyonic subcritical heterotics, which are stable due to their non-trivial TMF classes as we explore in the next section, and provide novel viewpoints on the heterotic brane, as discussed in section \ref{sec:heterotic-branes}. We leave for future work the interesting direction to understand the proper mathematical formulation of these induced lower-dimensional TMF classes in higher-dimensional theories, revealed only in non-trivial tachyon backgrounds.

\end{itemize}

\section{Carving out junctions of stable subcritical heterotic theories}
\label{sec:junctions-subcritical}

In this section we consider junctions involving the subcritical non-tachyonic heterotic theories, reviewed in section \ref{sec:review-subcritical-heterotics}, in some of their branches. These are interesting by themselves, but arguably their most fruitful implications  arise when they are related to properties of branes in the diverse heterotic theories, as we explore in section \ref{sec:heterotic-branes}.

Let us emphasize that in this class of junctions, the dimension of the heterotic theory on the different branches may be different, so they describe cobordisms of theories with different spacetime dimensionality. For instance, one of the branches may correspond to a non-tachyonic subcritical heterotic while the other two are 10d heterotics. Alternatively, all three branches may correspond to non-tachyonic subcritical theories, but not necessarily of the same dimension. Finally we will also encounter junctions of non-tachyonic subcritical theories of the same dimension for some theories, while for others this turns out to be impossible. We will see that these variants admit interesting interpretations in terms of TMF classes, as we explore in section \ref{sec:tmf-subcritical}, and the associated configurations of charged heterotic branes, see section \ref{sec:heterotic-branes}.

Although the construction of (at least some of) these junctions may be carried out directly, we describe them from the perspective of tachyon condensation on one or several of the branches of junctions of 10d heterotics. Hence, the subcritical branches in the final junction are carved out of some or all of the 10d branches in the parent junction. This is very much in the spirit of the realization of the non-tachyonic subcritical theories as the endpoint of tachyon condensation in \cite{Kaidi:2020jla}, reviewed in section \ref{sec:tachyon-condensation}. It will also allow us to utilize the construction of the many junctions of 10d heterotics in the previous sections. Because of this, we will extend the terminology of defect and triple junctions to the context of subcritical strings.

Finally, let us emphasize once again that, in order to carry out the tachyon condensation process in detail, one needs a microscopic description of the junction of 10d theories. For this reason, we restrict the discussion to the $\Z_2$-based parent junctions constructed in the previous sections relating the theories $T$, $T/\Z_2$ and $(T\times q)/\Z_2$. This implies that some junctions, which are not possible in this framework but may admit some other construction, do not arise in our discussion. Hence, our models below should be regarded as providing a very rich class of configurations, but not a full classification.

\subsection{Subcritical defect junctions with 10d host theories}
\label{sec:tachyon-condensation-junction}

In this section we construct defect junctions of one non-tachyonic subcritical heterotic branch ending on a 10d heterotic host. We consider the cases of the 10d heterotic host to be a 10d supersymmetric theory, the 10d $SO(16)\times SO(16)$ theory, or a 10d tachyonic heterotic. As explained, the junctions are obtained by carving the subcritical branch out of the corresponding 10d branch theory in the defect junctions of 10d theories in section \ref{sec:junctions-10d}. The resulting configurations are shown in table \ref{table:junctions-subcritical-defect}, following the structure of table \ref{table:junctions-10d}. 

\begin{table}[h]
\renewcommand{\arraystretch}{1.25}
\centering
\begin{tabular}{c|cccccc}
10d Host$\backslash$  \begin{sideways}  Subcr. Branch  \end{sideways} &  \begin{sideways}$SO(24)'$ \end{sideways} & \begin{sideways} $E_8\times SO(8)$  \end{sideways} & \begin{sideways} $SO(24)$  \end{sideways} & \begin{sideways} $E_7\times E_7$  \end{sideways} & \begin{sideways} $SU(16)$  \end{sideways} &  \begin{sideways} $(E_8)_2$  \end{sideways}  \\
\hline\hline
$Spin(32)/\Z_2$   & \yes &  & \yes && \yes & \\
$E_8\times E_8$  &  &   \yes & & \yes & & \yes\\
\hline\hline
$SO(32)$ &\yes &  &  & &&\\
$E_8\times SO(16)$   &\yes  & \yes &  &  &   &   \\
$SO(24)\times SO(8)$ & \yes & \yes  & \yes &  &  &   \\
$[E_7\times SU(2)]^2$   &  & \yes  &  \yes & \yes &  &  \\
$U(16)$ &  &   & \yes  &  \yes & \yes &  \\
$(E_8)_2$   &  &   &   & \yes  &  \yes & \yes \\
\hline\hline
$SO(16)\times SO(16)$ &  & \yes  & \yes  & \yes  & \yes  & \yes   \\
\hline
\end{tabular}
\caption{\small The defect junctions of non-tachyonic subcritical branch theories ending on 10d heterotic theories. The three blocks of rows  to defect junctions with 10d supersymmetric heterotic hosts (section \ref{sec:defect-junction-subcritical-10dsusy}), with 10d tachyonic heterotic hosts (section \ref{sec:defect-junction-subcritical-10dtachyonic}), or with a 10d $SO(16)\times SO(16)$ host (section \ref{sec:defect-junction-subcritical-so16so16}).}
\label{table:junctions-subcritical-defect} 
\end{table}

\begin{figure}[htb]
\begin{center}
\includegraphics[scale=.35]{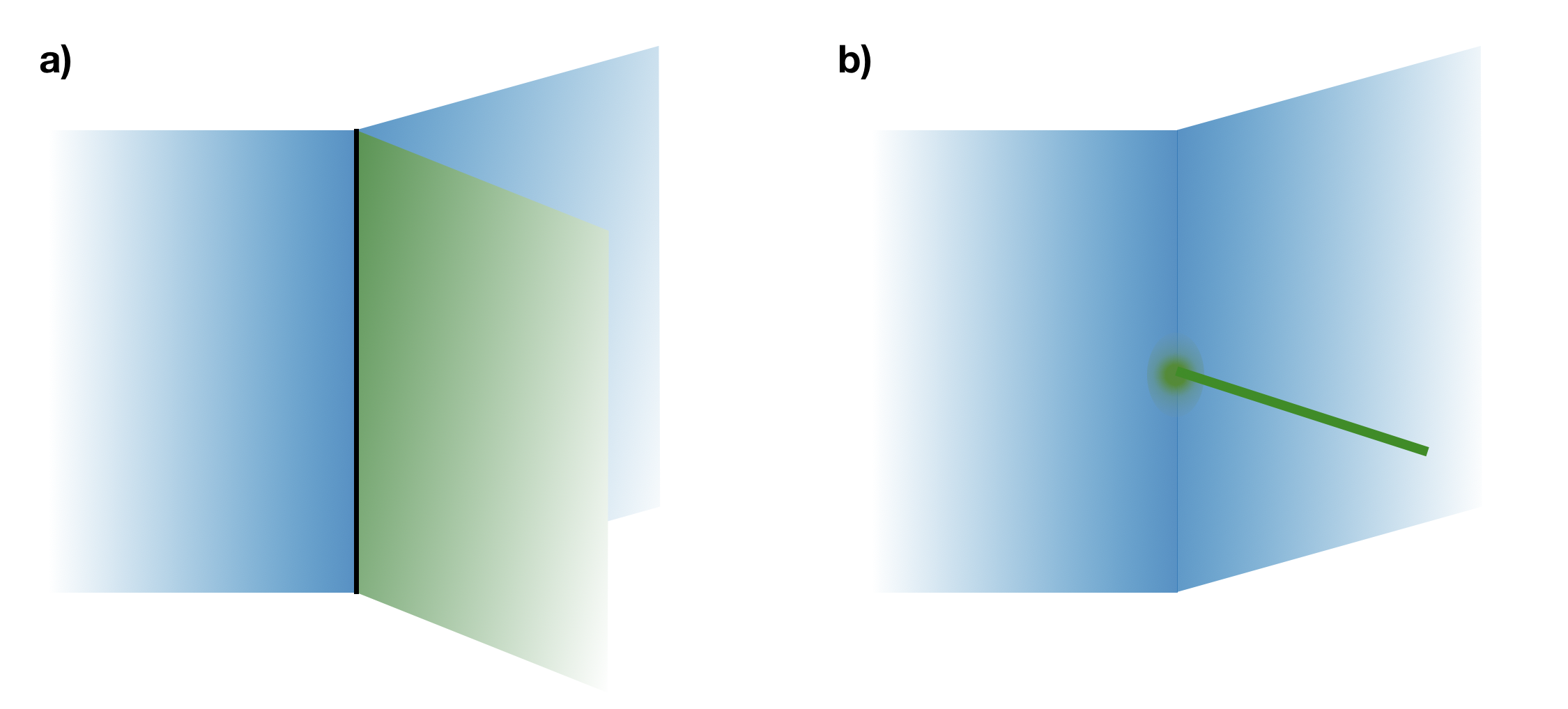}
\caption{\small a) Structure of a defect junction of a 10d tachyonic heterotic (in green) and a 10d heterotic host theory (in blue). b) After tachyon condensation in the green branch, the configuration is carved out into a $(p+2)$-dimensional non-tachyonic subcritical heterotic (in green) ending on a 10d heterotic host theory (in blue).}
\label{fig:ending}
\end{center}
\end{figure}

The interpretation of the resulting configurations is as follows. There is a $(p+2)$-dimensional non-tachyonic subcritical heterotic ending on a $(p+1)$-dimensional boundary, of codimension $(9-p)$ when regarded from the viewpoint of the 10d heterotic host theory, see Figure \ref{fig:ending}. Note that this codimension is in general higher than 1, so it is possible to move between the two 10d heterotic branches without encountering any strong coupling region. Hence, the two branches are actually combined in a single one in full 10d spacetime, into which the $(p+2)$-dimensional subcritical heterotic branch ends. 

We note that, although we focus on maximal carving, i.e. down to the non-tachyonic subcritical theories, it is straightforward to consider variants in which the final subcritical theory remains tachyonic but has higher dimension than its corresponding non-tachyonic cousin. We will not describe these possibilities unless explicitly stated, but they will arise (and for a good reason!) in section \ref{sec:triple-junction-subcritical}.

\subsubsection{Subcritical defect junctions with 10d supersymmetric heterotic hosts}
\label{sec:defect-junction-subcritical-10dsusy}

In order to describe a defect junction of one subcritical non-tachyonic heterotic branch ending on a 10d supersymmetric host, we must start with the defect junctions of a 10d tachyonic heterotic ending on a 10d supersymmetric host, constructed in section \ref{sec:junction-one-nonsusy-two-susy}. We consider the realization in section \ref{sec:junction-one-nonsusy-two-susy-revisited}, where the 10d tachyonic theory is taken to be the theory $T$ on the ${\tilde X}$-branch, and the host 10d susy heterotic arises as the theories $T/\Z_2$ and $(T\times q)/\Z_2$ on the two $X$-branches. We must then look for a deformation of the 2d superpotential describing a tachyon condensation similar to that in section \ref{sec:tachyon-condensation} in the 10d tachyonic branch, but which vanishes on the 10d susy branches.

The tachyon condensation process can be described in all the junctions in section \ref{sec:junction-one-nonsusy-two-susy} simultaneously. We start from the relation (\ref{fermionization-junction}), relating the bosonic CFT describing the internal sector of a 10d susy heterotic with group $G$ to the quotient of one of its fermionizations by the $\Z_2$ associated to the corresponding $(-1)^{F_L}$. This $\Z_2$ acts by flipping all the left-moving fermions $\lambda^a$ associated to the $SO(n)$, and we extend it as a ${\tilde\Z}_2$ which also acts on the tilded extra fields. The tachyon condensation corresponds to adding a $(0,1)$ superpotential
\beqa
\Delta W \sim \sum_a \lambda^a {\tilde X} X^a
\label{carving1}
\eeqa
where we sum over (possibly a subset of) these odd fermions $\lambda^a$, so that the interaction is invariant under the ${\tilde\Z}_2$. On the ${\tilde X}$-branch, we obtain a mass term which removes the fermions $\lambda^a$ and the right-moving multiplets $X^a$, so the theory there reduces to the subcritical heterotic, exactly as in section \ref{sec:tachyon-condensation}. On the other hand, in the $X$-branches, we have ${\tilde X}=0$ and those fields remain massless. Since each of the two $X$-branches experiences the $\Z_2$ orbifold action, we still obtain the worldsheet bosonic CFT corresponding to the 10d supersymmetric heterotic with group $G$. 

We note that the above process can proceed (either sequentially or simultaneously) on several dimensions with no obstruction, so that the original 10d tachyonic branch can be turned into the corresponding non-tachyonic subcritical theory. The different possibilities of this maximally carved out junctions are shown in the first two rows in table \ref{table:junctions-subcritical-defect}, explicitly:

\begin{itemize}

\item There are defect junctions with a 10d $Spin(32)/\Z_2$ heterotic host and the branch theory corresponding to either the 2d $SO(24)'$, the 2d $SO(24)$, or the 8d $SU(16)$ non-tachyonic subcritical heterotics.

\item There are defect junctions with a 10d $E_8\times E_8$ heterotic host and the branch theory corresponding to either the 2d $E_8\times SO(8)$, the 6d $E_7\times E_7$, or the 9d $(E_8)_2$ non-tachyonic subcritical heterotics.

\end{itemize}

One interesting aspect of these junctions is the chiral flow. The non-tachyonic subcritical heterotic theories in general have a chiral spectrum of fermions (with anomalies either zero or canceled  by a Green-Schwarz mechanism, see \cite{Kaidi:2020jla}), but there is no strong coupling mechanism to gap them at the junction. Instead, they must flow across the junction into some other branch. This may seem puzzling, because the two other branches are 10d, hence the chiral flow cannot work as in \cite{Altavista:2026edv}. The actual solution is that the lower-dimensional fermions of the subcritical heterotic outflow as zero modes of the 10d fermions in the 10d heterotic host theory; this is in fact very similar to the mechanism in the open heterotic strings in \cite{Polchinski:2005bg} (see \cite{Angius:2024pqk} for its analogue for open NS5-branes), an analogy which will become much more precise in the light of the brane description of these junctions in section \ref{sec:branes-10d}. In analogy with the junctions of 10d string theories in \cite{Altavista:2026edv}, the chiral flow protects the present junctions against decay (and hence, of the parent junctions of 10d theories, as anticipated at the end of section \ref{sec:tmf-10d}).

The set of defect junctions of the 10d susy heterotics is highly reminiscent of their spectra of non-supersymmetric branes. Namely, the $(p+2)$-dimensional subcritical non-tachyonic branches is precisely the heterotic theory describing the near horizon limit of a corresponding $p$-brane in the 10d susy theory. This is in fact no accident, as we will explain in section \ref{sec:branes-10d-susy}: the $(p+1)$-dimensional boundary of the subcritical non-tachyonic branch on its junction with the 10d susy heterotic host effectively works as the $(p+1)$-dimensional worldvolume of the corresponding $p$-brane in the latter.

\subsubsection{Subcritical defect junctions with 10d $SO(16)\times SO(16)$ heterotic host}
\label{sec:defect-junction-subcritical-so16so16}

One can now discuss similarly the construction of defect junctions of a non-tachyonic subcritical branch theory ending on a 10d $SO(16)\times SO(16)$ host, by carving it out of the defect junctions with 10d $SO(16)\times SO(16)$ host in section \ref{sec:junction-one-nonsusy-two-so16}. The tachyon condensation process occurs just like in the previous section, so we skip their detailed discussion. The result, shown in the last row in table \ref{table:junctions-subcritical-defect}, is that there exist defect junctions with a 10d $SO(16)\times SO(16)$ heterotic host and the branch theory given by any of the non-tachyonic subcritical heterotics. The interpretation of these junctions in terms of branes will be discussed in section \ref{sec:branes-10d-so16}.

\subsubsection{Sliding junctions across junctions, and TMF classes}
\label{sec:sliding-junctions}

\begin{figure}[htb]
\begin{center}
\includegraphics[scale=.45]{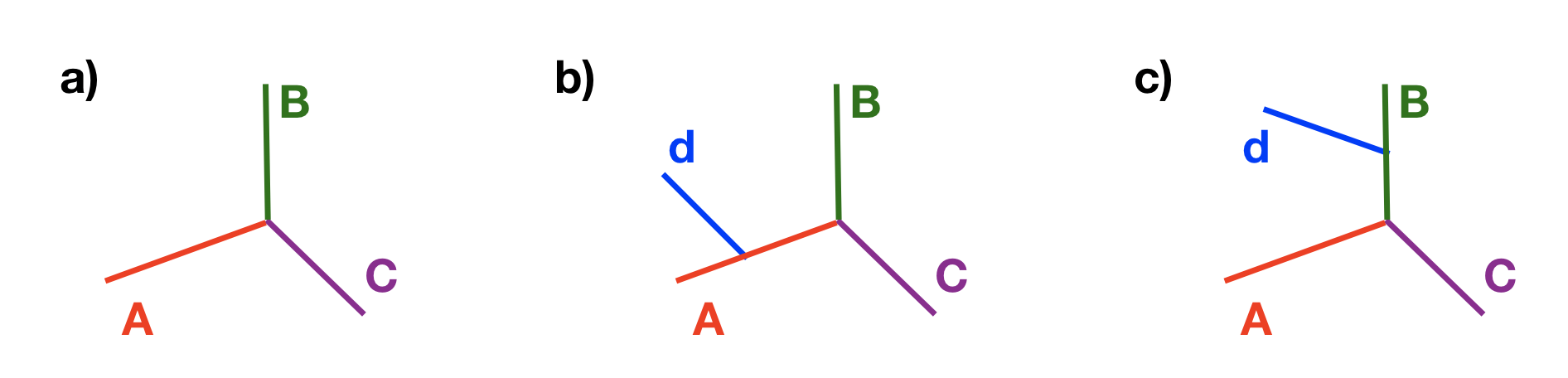}
\caption{\small a) Consider a junction of e.g. three 10d theories (which can be equal or different). b) Now consider a non-tachyonic subcritical theory (in blue) ending on one of the branches (in red). c) We slide it across the junction so that the non-tachyonic subcritical theory ends in one of the other two branches (e.g. the green one). 
}
\label{fig:sliding}
\end{center}
\end{figure}

There is an interesting alternative viewpoint on the junctions in the previous section, which we refer to as `sliding', illustrated in Figure \ref{fig:sliding}. Recall the junction of the three 10d non-tachyonic heterotics in \cite{Tachikawa:2026top}, c.f. section \ref{sec:tachikawa-construction}, labelled $A$, $B$, $C$ in Figure \ref{fig:sliding}. Now consider we include a subcritical non-tachyonic heterotic theory ending on e.g. the 10d $E_8\times E_8$ heterotic (labeled $d$ and $A$ in Figure \ref{fig:sliding}b), using the subcritical junction of section \ref{sec:defect-junction-subcritical-10dsusy}. As argued in section \ref{sec:tmf-10d}, the $ABC$ junction should behave fairly smoothly regarding crossings of the junction, so let us now consider sliding the subcritical branch $d$ across the junction. Note that it is not possible to slide it to the 10d $Spin(32)/\Z_2$ branch, because the subcritical heterotics which can end on one 10d supersymmetric heterotic cannot end on the other 10d supersymmetric one, recall table \ref{table:junctions-subcritical-defect}. Hence, it must cross to the 10d $SO(16)\times SO(16)$ branch. 
 
 Hence, we have seemingly derived that any of the subcritical non-tachyonic heterotics which can end on the 10d $E_8\times E_8$ heterotic must also be able to end on the 10d $SO(16)\times SO(16)$ heterotic. We can similarly run an analogous argument and conclude that any of the subcritical non-tachyonic heterotics which can end on the 10d $Spin(32)/\Z_2$ heterotic must also be able to end on the 10d $SO(16)\times SO(16)$ heterotic. In total, we obtain that there should exist defect junctions of any of the subcritical non-tachyonic heterotics ending on a 10d $SO(16)\times SO(16)$ heterotic host. 
 
 This agrees almost completely with the result in section \ref{sec:defect-junction-subcritical-so16so16}. The only missing bit is that there seems to be no junction of the 2d subcritical non-tachyonic $SO(24)'$ theory ending on the 10d $SO(16)\times SO(16)$ host. There are two relevant comments to make at this point. The first, and most immediate, is that our constructions are restricted to $\Z_2$-based junctions, and there is no guarantee that this property is preserved by the process of sliding. Hence it may be possible that the missing junction exists but is realized in some other construction. 
 
A second observation is that the sliding argument assumes some level of protection against decay or detaching of the mobile branch as it crosses the junction of the 10d theories. At the worldsheet level, this is indeed ensured for those theories with non-trivial TMF class. We refer the reader to appendix \ref{app:tmf} for details and simply recap the main results here. It was established in \cite{Kaidi:2024cbx} that the internal CFTs of the 6d $E_7\times E_7$, the 8d $SU(16)$ and the 9d $(E_8)_2$ theories have non-trivial TMF classes corresponding to the generator of the groups $A_{-28}$, $A_{-30}$, $A_{-31}$, which all correspond to $\Z_2$. This implies that such theories carry a non-trivial $\Z_2$ charge, which protects them from bordisms to nothing via processes describable using worldsheet techniques. This suffices to argue that the non-tachyonic subcritical heterotic theory cannot simply detach from the junction of 10d strings. Therefore, the sliding argument holds for the 6d $E_7\times E_7$, the 8d $SU(16)$ and the 9d $(E_8)_2$ theories (and there is a similar argument using a $\Z$-valued charge of the 2d $SO(24)$ theory). 

The above discussion does not cover the nature of the TMF classes of the 2d $SO(24)'$ and 2d $E_8\times SO(8)$ theories. In fact, we will show in section \ref{sec:tmf-subcritical} that they are trivial, they carry no associated charges. Hence, in principle, there is no guarantee that they survive the sliding process to yield defect junctions of these theories with a 10d $SO(16)\times SO(16)$ host. This provides another explanation why the defect junction of the 2d $SO(24)'$ theory need not survive sliding to the 10d $SO(16)\times SO(16)$ branch. The same could have been said about the junction of the 2d $E_8\times SO(8)$, but this somehow seems to survive the sliding process even without the protection of a non-trivial TMF class, and admits a $\Z_2$-based construction, so we include it in our list.

We finish with two remarks. First, in section \ref{sec:heterotic-branes} we will discuss the brane interpretation of the junctions of charged non-tachyonic subcritical theories. From this perspective, the existence of junctions of charged subcritical heterotic with a 10d $SO(16)\times SO(16)$ host implies the existence of charged 0-, 4-, 6- and 7-branes in this latter theory, as we will explain in section \ref{sec:branes-10d-so16}. Clearly, this spectrum of charged branes can be derived by extending the sliding argument for junctions to a sliding argument of branes, thus explaining why it is a combination of the brane spectrum of the two 10d supersymmetric heterotics, see section \ref{sec:nonsusy-branes}.

Our second remark is that the concept of sliding could have been discussed already for defect junctions of 10d branch theories ending on 10d hosts, section \ref{sec:junctions-10d}; the reasons for postponing the discussion until now are mostly pedagogical, but also because the trivial TMF classes of the 10d sliding theories make the process not necessarily robust. As we have seen, it works in a much cleaner way in the present context of subcritical non-tachyonic theories, which can carry non-trivial TMF charges.

\subsubsection{Subcritical defect junctions with 10d tachyonic heterotic hosts}
\label{sec:defect-junction-subcritical-10dtachyonic}

It is now straightforward to carry out a similar exercise of carving out defect junctions of a non-tachyonic subcritical heterotic ending on a 10d tachyonic host theory. This is obtained by turning on a tachyon deformation of the kind (\ref{carving1}) to the defect junctions of a 10d tachyonic branch ending on a 10d tachyonic host, see section \ref{sec:junction-one-nonsusy-two-tachyonic} (or on triple junctions in section \ref{sec:triple-junctions-tachyonic}). Note that this tachyon removes dimensions (and tachyons) only from the branch theory, but not the host theory. The possibility of removing dimensions and tachyons from all three branches will be discussed in section \ref{sec:subcritical-subcritical}.

The resulting configurations are shown as the middle block of rows in table \ref{table:junctions-subcritical-defect}, so we skip their detailed listing. We simply note that, since we have restricted to of $\Z_2$-based junctions, our list of junctions is not claimed to be complete. But remarkably it is almost closed under the process of sliding introduced in the previous section. For instance, we can consider the junction of a 6d $E_7\times E_7$ branch theory ending on a 10d $U(16)$ host, and slide the branch across the junction of the 10d $U(16)$ theory with a 10d $(E_8)_2$ host (see table \ref{table:junctions-subcritical-defect}), we obtain a defect junction of the 6d $E_7\times E_7$ ending on the 10d $(E_8)_2$ host, which is indeed in our table \ref{table:junctions-subcritical-defect}. However, there is one exception\footnote{There are other cases, but they correspond to uncharged branch theories, which are not guaranteed to survive during the sliding process.}: by similar sliding arguments one can show that there should exist a defect junction of the 2d $SO(24)$ theory ending on the 10d $(E_8)_2$ theory, which is not realized as a $\Z_2$-based junction and is not in table \ref{table:junctions-subcritical-defect}.

The interpretation of these junctions in terms of branes will be discussed in section \ref{sec:branes-10d-tachyonic}.

\subsection{Subcritical defect junctions with stable subcritical heterotic hosts}
\label{sec:subcritical-subcritical}

In the previous section we have started with junctions of three 10d heterotics, involving at least one tachyonic branch, on which we carry out tachyon condensation to carve it down to its non-tachyonic subcritical version, while maintaining the 10d nature of the two other branches.
It is natural to consider more general patterns of tachyon condensation when the initial junction involves three 10d tachyonic theories, as in sections \ref{sec:junction-one-nonsusy-two-tachyonic}, \ref{sec:triple-junctions-tachyonic}. In this section we show that carrying out maximal tachyon condensation in all the three branches of the junctions in section \ref{sec:junction-one-nonsusy-two-tachyonic} leads to junctions of three subcritical non-tachyonic heterotic strings. In particular, we obtain defect junctions of a non-tachyonic subcritical heterotic branch ending on a different non-tachyonic subcritical heterotic host. The discussion of triple junctions with three identical 10d tachyonic heterotics, and their possible maximal tachyon condensation (or not!) involves extra subtleties and is postponed until section \ref{sec:triple-junction-subcritical}. 

The strategy should be familiar by now. We start with a defect junction of three 10d tachyonic heterotics, with one branch theory with $r$ tachyons and a host theory (two branches) with $s$ tachyons, with $r>s$. Then we can consider tachyon condensation of $s$ common dimensions of all the three branches, such that the host theory is maximally carved out down to its non-tachyonic variant. This can be achieved with an ${\tilde X}$-independent tachyon profile, of the form (\ref{tachyon-term-simple}), for the $s$ common left-moving fermions of the three branches invariant under all the $\Z_2$'s (i.e. both ${\tilde\Z}_2$ and all the fermionic $\Z_2$'s). Next, we perform tachyon condensation in $r-s$ dimensions of the branch theory to carve it out down to its non-tachyonic variant. This can be achieved with an ${\tilde X}$-dependent tachyon profile, of the form (\ref{carving1}), for the $r-s$ left-moving fermions odd under ${\tilde\Z}_2$ (but even under all the fermionic $\Z_2$'s) in the branch theory.

As anticipated, we obtain defect junctions of a non-tachyonic subcritical heterotic branch ending on a different (higher-dimensional) non-tachyonic subcritical heterotic host. The different examples correspond to the off-diagonal checkmark entries in table \ref{table:junctions-subcritical-subcritical-defect}. We skip their detailed listing, and simply reiterate that the construction is restricted to $\Z_2$-based junctions, so there may exist other possible junctions in other setups. In fact, our list is almost closed under sliding moves (analogous to those in section \ref{sec:sliding-junctions}), but it misses the junction of a 2d $SO(24)$ theory ending on a 9d $(E_8)_2$ theory. This is just a reflection of the fact that the corresponding parent junction with 10d host was already outside of our list of $\Z_2$-based junctions in section \ref{sec:defect-junction-subcritical-10dsusy}.

\begin{table}[h]
\renewcommand{\arraystretch}{1.25}
\centering
\begin{tabular}{c|cccccc}
Subcr. Host $\backslash$  \begin{sideways}  Sub. Branch  \end{sideways} &   \begin{sideways}$SO(24)'$ \end{sideways} & \begin{sideways} $E_8\times SO(8)$  \end{sideways} & \begin{sideways} $SO(24)$  \end{sideways} & \begin{sideways} $E_7\times E_7$  \end{sideways} & \begin{sideways} $SU(16)$  \end{sideways} &  \begin{sideways} $(E_8)_2$  \end{sideways}   \\
\hline\hline
2d $SO(24)'$ & \yes &  &  & &&\\
2d $E_8\times SO(8)$    & \yes & \yes &  &  &   &   \\
2d $SO(24)$ &  \yes &  \yes & \no &  &  &   \\
6d $E_7\times E_7$  &  & \yes  &  \yes & \no &  &  \\
8d $SU(16)$ &  &   &  \yes  &  \yes & \no &  \\
9d $(E_8)_2$  &  &   &   &   \yes &  \yes & \no \\
\hline
\end{tabular}
\caption{\small The defect junctions of non-tachyonic subcritical heterotic branch theories ending on non-tachyonic subcritical heterotic host theories. The entries with crosses $\no$ are forbidden constructions as explained in section \ref{sec:triple-junction-subcritical}.}
\label{table:junctions-subcritical-subcritical-defect} 
\end{table}

\subsection{Triple junctions of non-tachyonic subcritical heterotics}
\label{sec:triple-junction-subcritical}

In this section we consider as starting point the triple junctions of three identical 10d tachyonic heterotics in section \ref{sec:triple-junctions-tachyonic}. It would seem natural to expect that, carrying maximal tachyon condensation in all three branches, we can carve out a triple junction of three subcritical non-tachyonic heterotics. We now explore this possibility, and find cases where this is possible and cases where it is not. The explanation for this pattern in terms of TMF classes is discussed in section \ref{sec:tmf-subcritical}.

Consider for instance the $\Z_2$-based construction of the triple junction of three 10d $SO(24)\times SO(8)$ theories in section \ref{sec:triple-junctions-tachyonic}. Namely, we start with the theory $T$ corresponding to the 10d $SO(24)\times SO(8)$ heterotic, and use a $\Z_2$ such that both $T/\Z_2$ and $(T\times q)/\Z_2$ are again the 10d $SO(24)\times SO(8)$ heterotic. In the latter two branches, some of the tachyons from the former are projected out from the untwisted sector, but they reappear in the twisted sector. This pattern implies that the whole set of tachyons is not mutually local in the 2d CFT, so it is not possible to turn on a background simultaneously for all tachyons. This implies that it is not possible to maximally carve out the junction of 10d theories down to a triple junction of non-tachyonic subcritical 2d  $SO(24)$ theories. 

The argument works similarly for other constructions of triple junctions of 10d heterotics in section \ref{sec:triple-junctions}, except for two cases. Indeed, it is possible to start with the triple junctions of three 10d $SO(32)$ or $E_8\times SO(16)$ theories, and carve their three identical branches down to the 2d non-tachyonic variant. The reason why this is possible is that these theories contain more tachyons than necessary for the maximal carving, so there are enough tachyons in the untwisted sectors forming a mutually local set, for which we can turn on the tachyon condenstation background. Hence, it is possible to use maximal carving to construct triple junctions of three 2d $SO(24)'$ or three $E_8\times SO(8)$ theories. The set of allowed and forbidden triple junctions are shown as the diagonal checkmarks or crosses in table \ref{table:junctions-subcritical-subcritical-defect}.

One may wonder if the junctions which could not be realized using the $\Z_2$-based construction can be obtained in other constructions. In this respect, it is interesting to mention that similar obstructions hold in other setups. For instance, a possible construction of triple junctions of three identical 10d tachyonic heterotics is in terms of the $\Z_2\times\Z_2$ orbifold in appendix \ref{sec:junctions-z2z2}, as already mentioned in section \ref{sec:triple-junctions-tachyonic}. In fact, there exist such junctions for any of the 10d tachyonic heterotic strings. Then, the question of tachyon condensation in these junctions is considered in appendix \ref{sec:junctions-z2z2-tachyon-condensation}. In particular, in appendix \ref{tachyons-z2z2-all} it is shown that it is possible to carry our maximal carving of the triple junction of three 10d $SO(32)$ theories or three 10d $E_8\times SO(16)$ theories, resulting in triple junctions of three 2d $SO(24)'$ or three 2d $E_8\times SO(16)$ theories. On the other hand, in appendix \ref{sec:junctions-z2z2-tachyon-condensation-all} it is argued that it is not possible to carry out maximal carving on the triple junctions of any of the other 10d tachyonic heterotics: some tachyon remains in at least one of the branches. Hence, the construction fails to yield triple junctions for the other non-tachyonic subcritical heterotics.

The conclusion is that we cannot obtain triple junction of the non-tachyonic subcritical heterotics (besides the 2d $SO(24)'$ or $E_8\times SO(8)$ cases). This is not an accident, or a peculiarity of the constructions used to build them, but rather has a deep explanation in terms of TMF classes, as we explain in the next section. These arguments show that such junctions will not be possible in any construction, hence they are indicated with crosses in the diagonal in table \ref{table:junctions-subcritical-subcritical-defect} (rather than leaving them empty).

As a last remark, we note that there is no obstruction to obtain junctions of subcritical but tachyonic variants of these theories (either triple junctions, or asymmetric junctions with different tachyonic variants of different dimensions). One simply starts from the triple junctions of the 10d tachyonic theories and carries out non-maximal tachyon condensation on at least one branch. Hence, the obstruction only arises when attempting to carve down a genuine junction of non-tachyonic subcritical heterotics.

\subsection{TMF classes of subcritical heterotics}
\label{sec:tmf-subcritical}

In this section we study the interplay of our junctions with the TMF classes of the subcritical non-tachyonic heterotics. As discussed in appendix \ref{app:tmf-nontachyonic-subcritical}, the 9d $(E_8)_2$, the 8d $SU(16)$, and the 6d $E_7\times E_7$ theories have $\Z_2$-valued TMF classes, while the 2d $SO(24)$ theory carries a similar $\Z$-valued charge. We will see that these assignments are compatible with the junctions we have constructed (and in fact, the only consistent non-trivial choices). On the other hand, to our knowledge the TMF classes of the 2d $SO(24)'$ and the 2d $E_8\times SO(8)$ theories have not been discussed in the literature; in this case, we instead utilize our junctions to extract the corresponding TMF classes, and in fact find them to be trivial. We will therefore refer to them as charged and uncharged theories, respectively.

A preliminary comment is that the TMF classes are defined for fixed degrees, i.e. in our language, for fixed dimensions of the corresponding heterotic theories. This implies that it is not easy to check the compatibility of junctions of heterotic theories of different dimensions with their TMF classes. Therefore, we focus on junctions of heterotic theories of the same dimension in all three branches.

Let us consider the case of the non-tachyonic theories in dimension higher than 2d. Since there is a unique theory for each dimension, the only junctions to be checked are triple junctions. Now these theories are in non-trivial $\Z_2$ TMF classes, which should prevent the existence of triple junctions. In fact, this is precisely what we have found in section \ref{sec:triple-junction-subcritical}: all our attempts at constructing such triple junctions of charged non-tachyonic subcritical strings failed, and now we understand that it is for a good reason! A similar conclusion holds for the 2d $SO(24)$ theory, whose triple junction is similarly forbidden by its non-trivial TMF class.

Notice also that, if we allow for the triple junctions to be non-maximally carved, i.e. to have additional tachyons and extra dimensions, then the triple junctions are allowed. This suggests that those subcritical but tachyonic versions of the theories have trivial TMF classes, just like their 10d parents. In fact, this can be directly shown as follows. The groups $A_{-25}, A_{-26}, A_{-27}, A_{-29}$, classifying the TMF classes of theories (of vanishing elliptic genus) in dimensions $d=3,4,5,7$, are identically trivial \cite{Tachikawa:2023lwf}, so the tachyonic subcritical heterotics in those dimensions are trivial in TMF. For dimensions $d=6,8,9$, the groups $A_{-28}, A_{-30}, A_{-31}$ are $\Z_2$ as mentioned above, so the tachyonic subcritical heterotics in those dimensions (arising from non-maximally carved 10d tachyonic heterotics) may not be trivial. However, it is easy to construct a defect junction of one such tachyonic subcritical heterotic ending on a non-tachyonic subcritical heterotic host theory of the corresponding dimension (i.e. the 6d $E_7\times E_7$, the 8d $SU(16)$ or the 9d $(E_8)_2$). Then, in analogy with section \ref{sec:tmf-10d}, the two (oppositely oriented) branches of the host theory cancel their TMF classes, so the TMF class of the branch theory must be trivial. Hence, we conclude that the TMF classes of all the tachyonic subcritical heterotics are trivial. Non-trivial TMF classes arise only after maximal carving down to the non-tachyonic variants.

Let us now consider the case of the 2d $SO(24)'$ and the 2d $E_8\times SO(8)$ theories. Recall from section \ref{sec:subcritical-subcritical} that there is a defect junction with a 2d $E_8\times SO(8)$ branch and a 2d $SO(24)$ host. Hence, applying again arguments similar to those in section \ref{sec:tmf-10d}, the TMF class of the two (oppositely oriented) $SO(24)$ branches cancel out, and we conclude that the TMF class of the 2d $E_8\times SO(8)$ theory is trivial. Similarly, the defect junction on a 2d  $SO(24)'$ branch ending on a 2d $E_8\times SO(8)$ host theory implies that the TMF class of the  2d  $SO(24)'$ theory is trivial. It is easy to check that these assignments are compatible with all other junctions we have encountered, and in fact explain that precisely these theories admit triple junctions, c.f. section \ref{sec:triple-junction-subcritical}.

The above results from junction considerations also match the direct check of the triviality of the TMF classes for any theory including decoupled left-moving fermions (i.e. invariant under all $\Z_2$ gauge symmetries), by using the $(0,1)$ superpotential deformation (\ref{supo-trivial-tmf}).

Combining this with our results for 10d tachyonic heterotics in section \ref{sec:tmf-10d}, we conclude that not only the 10d tachyonic heterotics have trivial TMF classes, but so do the lower-dimensional subcritical theories carved out of them by tachyon condensation, unless it removes all scalars (namely, tachyons in the $d>2$ theories, or massless scalars (tachyons in disguise) in the 2d case). 

We conclude by mentioning that the results in this section about the compatibility of non-trivial TMF classes and junctions will have a corresponding counterpart in the brane interpretation in section \ref{sec:heterotic-branes}. 

\subsection{A detour: other vantage points}
\label{sec:alternative}

In this section we consider some of the junctions in the previous sections from a different perspective.

\subsubsection{Interpretation of subcritical junctions as defects of 10d nonsusy heterotics}
\label{sec:single-10d-carving}

In the construction of junctions of subcritical heterotic theories in sections \ref{sec:subcritical-subcritical}, \ref{sec:triple-junction-subcritical}, we have taken the viewpoint of starting with junctions of 10d tachyonic heterotics and carving out the subcritical branches via tachyon condensation. In this section we take a small detour to describe an alternative viewpoint, in which the whole junction of subcritical strings is carved out of a single 10d tachyonic heterotic theory in flat 10d spacetime. 

The idea is very simple. Consider a 10d tachyonic heterotic with at least 2 tachyons, equivalently at least 2 left moving fermions invariant under all the fermionic $\Z_2$ gauge symmetries (namely, we exclude the  9d $(E_8)_2$ theory). We now carry out the familiar construction of the $\Z_2$-based junction, but now regard the coordinates $X$, ${\tilde X}$ as two of the 10d coordinates of our theory, and the left-moving fermions $\lambda$, ${\tilde\lambda}$ to be 2 of the above mentioned fermions (out of the total 32 of the 10d theory) invariant under all the fermionic $\Z_2$ gauge symmetries. Introducing the superpotential (\ref{tachikawa-supo}), we find that the RG flow in the 2d theory will carve  a junction of three 8d subcritical theories out of the single initial 10d heterotic. 

It is now straightforward to continue carrying out tachyon condensation. Let us denote $r$ and $s$ the number of tachyons in the branches (as in the previous sections, two of the branches share the same number of tachyons), with $r>s$. We now condense $s$ tachyons via an ${\tilde X}$-independent tachyon profile, of the form (\ref{tachyon-term-simple}), to remove $s$ dimensions in all branches, and subsequently condense $r-s$ tachyons in the left-over branch with an ${\tilde X}$-dependent tachyon profile, of the form (\ref{carving1}), to remove $r-s$ dimensions. The result is a junction of non-tachyonic subcritical theories of the kind described above, but carved out of a single 10d parent heterotic theory in flat 10d spacetime (or more precisely, a $\Z_2$-orbifold thereof). In fact it is easy to realize that we can recover all junctions in the previous sections, except for those involving the 9d $(E_8)_2$ theory, as already explained.

Notice that this description is equivalent to the $\Z_2$-based construction with $T$ corresponding to an 8d theory, with 30 left-moving fermions, and to regard the two extra coordinates $X,{\tilde X}$ as physical spacetime coordinates, as well as the two extra left-moving fermions $\lambda,{\tilde\lambda}$ as completing the total of 32 fermions. We expect this viewpoint can lead to an interesting framework to describe junctions of subcritical theories (and the related junctions of branes in section \ref{sec:brane-junctions}) in the language of cobordism defects, along the lines of \cite{Dierigl:2026psj}.

\subsubsection{Direct construction of junctions of 2d heterotics}
\label{sec:direct}

In this section we discuss a complementary perspective on junctions of subcritical heterotics in which all branches have the same dimension. Concretely, we provide a direct construction, without the need to invoke tachyon condensation. Since we would like to focus on non-tachyonic subcritical heterotics, the involved possible junctions are of the 2d $SO(24)'$, the 2d $E_8\times SO(8)$ and the 2d $SO(24)$ theories. 

The key idea is to use the $\Z_2$-based construction with the theory $T$ corresponding to a non-tachyonic subcritical heterotic, and to consider different $\Z_2$'s to produce defect junctions with other 2d subcritical heterotic host (or triple junctions, if possible). 
Actually, this just amounts to a direct construction of the endpoint configuration after the tachyon condensation of the parent junctions of 10d heterotic theories. Hence, it is clear that this construction leads to the defect junctions of a 2d $SO(24)'$ theory with a 2d $E_8\times SO(8)$ host or a 2d $SO(24)$ host, a defect junction of a 2d $E_8\times SO(8)$ with a 2d $SO(24)$ host, and triple junctions of the 2d $SO(24)'$, or of the 2d $E_8\times SO(8)$ theories.

\section{Heterotic branes galore}
\label{sec:heterotic-branes}

As reviewed in section \ref{sec:nonsusy-branes}, there is a close relationship between the (charged) non-tachyonic heterotic theories and non-supersymmetric branes in 10d supersymmetric heterotics \cite{Kaidi:2023tqo,Kaidi:2024cbx}, as the former describe the near-horizon limit of the latter. In this section we provide a complementary point of view of this relation in terms of junctions. Moreover, this perspective allows us to derive several new results regarding the properties and dynamics of branes in diverse theories, including non-supersymmetric and subcritical theories:

\begin{itemize}

\item We provide the spectrum of this kind of branes in the non-supersymmetric 10d heterotics, including the 10d $SO(16)\times SO(16)$ theory and the 10d tachyonic ones. 

\item We provide the spectrum of this kind of branes in the subcritical non-tachyonic heterotic theories.

\item We derive the existence of non-trivial junctions of branes ending on branes in a variety of host theories. 

\end{itemize}

This provides a novel viewpoint on these branes, and an interesting probe of their worldvolume theories, in particular of the topological defects on their worldvolume.

\subsection{Non-susy branes in 10d susy theories, and beyond}
\label{sec:branes-10d}

In this section we propose a novel perspective, using junctions, on the derivation of the existence of non-supersymmetric branes in the 10d supersymmetric heterotic theories, and extend it to obtain the spectrum of such branes in the 10d $SO(16)\times SO(16)$ theory, as well as in the 10d non-supersymmetric tachyonic heterotics. 

\subsubsection{Non-susy branes in 10d supersymmetric heterotic theories}
\label{sec:branes-10d-susy}

\begin{figure}[htb]
\begin{center}
\includegraphics[scale=.35]{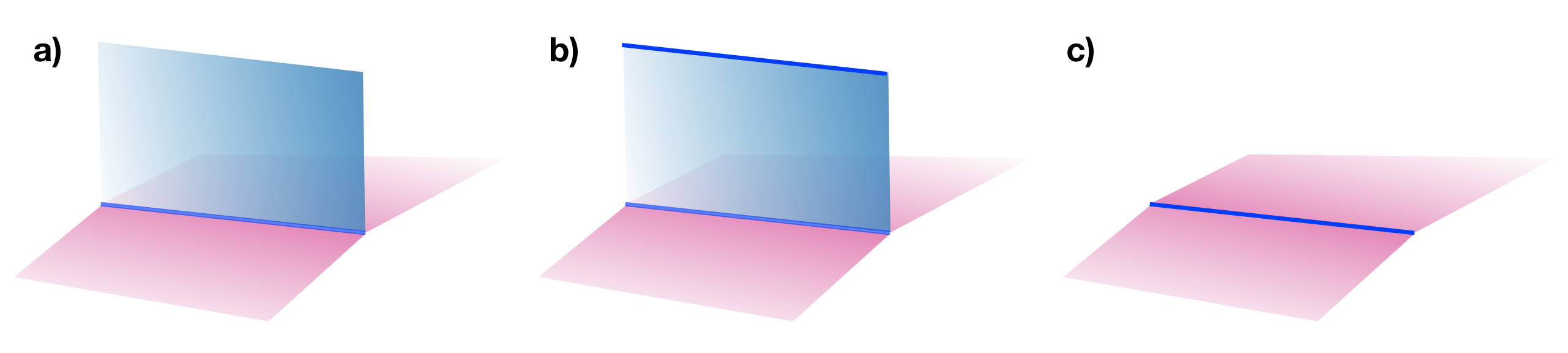}
\caption{\small a) Structure of a defect junction of a $(p+2)$-dimensional non-tachyonic subcritical heterotic branch theory (in blue) ending on a 10d host theory (in pink). b) We can introduce a $(p+1)$-dimensional ETW brane to end the non-tachyonic subcritical heterotic branch. The ETW brane must carry any non-trivial cobordism class of the  non-tachyonic subcritical heterotic theory. c) By stacking the ETW brane with the junction we obtain a $(p+1)$-dimensional defect on the 10d host theory. When the charge of the ETW brane is non-trivial, the defect must correspond to a non-trivial (non-supersymmetric) $p$-brane of the 10d host theory.}
\label{fig:junction-gives-brane}
\end{center}
\end{figure}

The starting point are the defect junctions of subcritical non-tachyonic heterotics ending on a 10d supersymmetric heterotic theory, listed in the first two rows in table \ref{table:junctions-subcritical-defect}. We already noticed in section \ref{sec:defect-junction-subcritical-10dsusy} that the subcritical non-tachyonic theories ending on a given 10d host are precisely those describing the near-horizon limit of the branes of that 10d host theory. A heuristic explanation for this fact was already mentioned in the introduction, see Figure \ref{fig:near-horizon}. The backreaction of the brane in the 10d host theory induces the appearance of a throat describing the near-horizon geometry, which can be reinterpreted as a junction of the subcritical non-tachyonic heterotic ending on the 10d heterotic host theory.

The above argument allows us to use a known spectrum of branes in a given host theory to derive the existence of defect junctions of subcritical non-tachyonic heterotics with that host theory. For future convenience, it is useful to provide a reverse argument, which allows us to use the existence of such junctions to derive the spectrum of branes in a given host theory. We will present this argument, and use it in this section to recover the spectrum of non-supersymmetric branes in the 10d supersymmetric heterotics. In later sections, we will use it to derive the spectrum of branes in other host theories, such as the 10d non-supersymmetric heterotics or the subcritical heterotics.

The argument is as follows. Consider a charged $(p+2)$-dimensional subcritical non-tachyonic heterotic theory. Its non-trivial TMF class implies that it is in a non-trivial class with respect to cobordisms admitting a $(0,1)$ worldsheet description. Now by the cobordism conjecture \cite{McNamara:2019rup} there must exist some $(p+1)$-dimensional cobordism defect carrying the required charge to kill that cobordism class, an ETW $p$-brane. We now consider the configuration depicted in Figure \ref{fig:junction-gives-brane}a, which represents a defect junction of the $(p+2)$-dimensional charged subcritical non-tachyonic heterotic theory ending on a 10d supersymmetric heterotic host theory. We then introduce the above mentioned ETW $p$-brane on the subcritical theory branch, see Figure \ref{fig:junction-gives-brane}b. Finally we deform the configuration to stack the ETW defect on top of the $(p+1)$-dimensional junction, see Figure \ref{fig:junction-gives-brane}c. This brings the ETW $p$-brane onto the 10d host theory, where it can be interpreted as a $p$-brane of the 10d supersymmetric heterotic host, carrying the charge of the original non-tachyonic subcritical heterotic theory. We thus recover the one-to-one relation between subcritical heterotic theories and branes of the 10d susy theories in \cite{Kaidi:2023tqo,Kaidi:2024cbx}. 

As explained, this allows us to use the junctions in the first two rows in table \ref{table:junctions-subcritical-defect} to recover the spectrum of non-supersymmetric branes in the 10d supersymmetric heterotics. In particular, from our list of junctions we recover that the 10d $Spin(32)/\Z_2$ heterotic contains charged 0- and 6-branes, while the $E_8\times E_8$ heterotic contains charged 4- and 7-branes, with charges corresponding to the TMF classes of the corresponding subcritical heterotic theories. These are listed in table \ref{table:branes-junctions}.

We also note that the first two rows in table \ref{table:junctions-subcritical-defect} involve non-tachyonic subcritical branch theories with trivial TMF class, namely the 2d $SO(24)'$ and the 2d $E_8\times SO(8)$ theories. The triviality of the TMF class means that the ETW defect does not carry any charges either, so that after stacking it with the junction we end up with a `brane' with trivial charges. This has no obstruction to just decay to the vacuum (equivalent to simply detaching the TMF-trivial 2d branch theory from the junction). Hence, these 2d heterotics do not correspond to any branes in the 10d supersymmetric heterotics, explaining the fact that they do not arise in \cite{Kaidi:2023tqo,Kaidi:2024cbx}, so they are not listed in table \ref{table:branes-junctions}.

\begin{table}[h]
\renewcommand{\arraystretch}{1.25}
\centering
\begin{tabular}{c|cccc}
10d Host$\backslash$Brane & 0-brane & 4-brane & 6-brane & 7-brane  \\
\hline\hline
$Spin(32)/\Z_2$    & \yes && \yes & \\
$E_8\times E_8$    & & \yes & & \yes\\
\hline\hline
$SO(32)$   &  & &&\\
$E_8\times SO(16)$    &  &  &   &   \\
$SO(24)\times SO(8)$   & \yes &  &  &   \\
$[E_7\times SU(2)]^2$     &  \yes & \yes &  &  \\
$U(16)$    & \yes  &  \yes & \yes &  \\
$(E_8)_2$      &   & \yes  &  \yes & \yes \\
\hline\hline
$SO(16)\times SO(16)$  & \yes  & \yes  & \yes  & \yes   \\
\hline
\end{tabular}
\caption{\small The branes in the different 10d heterotic theories, as obtained from their junctions with subcritical non-tachyonic heterotic theories. 
}
\label{table:branes-junctions}
\end{table}

The description of these branes in terms of gauge bundles of the 10d heterotics was sketched in section \ref{sec:nonsusy-branes-spacetime}. In our present context in terms of junction, the gauge background is closely related to the chiral flow of the $(p+2)$-dimensional fermions of the subcritical heterotic branch as radially outflowing fermion zero modes of the 10d gauginos of the 10d supersymmetric host. The argument is morally identical to the anomaly inflow in \cite{Kaidi:2024cbx}, and we will not repeat it here.

Finally, note that the above argument to derive the brane spectrum of a host theory from its set of subcritical defect junctions holds beyond 10d supersymmetric heterotic hosts. In the following sections we use it to derive the brane spectrum of other possible host theories.

\subsubsection{Branes in the 10d $SO(16)\times SO(16)$ theory}
\label{sec:branes-10d-so16}

In this section we apply the general argument on the previous section, and consider defect junctions of subcritical non-tachyonic heterotics ending on a 10d $SO(16)\times SO(16)$ theory to derive the brane spectrum of the latter.

Consider the different defect junctions of subcritical non-tachyonic heterotics ending on a 10d $SO(16)\times SO(16)$ host in section \ref{sec:junction-one-nonsusy-two-so16}, see the bottom row table \ref{table:junctions-subcritical-defect}. We now run the argument of the previous section for these junctions, restricting to the case of charged subcritical branches. We obtain that the 10d $SO(16)\times SO(16)$ heterotic contains all the non-trivial branes of the 10d susy heterotics, namely the 0-, 4-, 6- and 7-brane. This is a remarkable new result of our approach (see \cite{Altavista:2026aauw} for an alternative derivation). Note that this combines the spectrum of both 10d supersymmetric heterotic theories, a fact that will receive a simple interpretation later on.

Moreover, there must be a consistent chiral flow of the lower-dimensional chiral fermions into the 10d $SO(16)\times SO(16)$ heterotic as radially outflowing zero modes of the 10d fermions. This implies that the branes should admit an interpretation in terms of gauge bundles of the 10d $SO(16)\times SO(16)$ heterotic, similar to those of the 10d supersymmetric heterotics, recall section \ref{sec:nonsusy-branes-spacetime}. It is fairly straightforward to check this, by noticing that the global structure of the gauge group is \cite{Fraiman:2023cpa}
\beqa
\left[\frac{Spin(16)\times Spin(16)}{\Z_2}\right]\rtimes \Z_2
\label{global-structure-so16}
\eeqa
where the $\Z_2$ in the quotient removes the vector and one chiral spinor representation of the individual $Spin(16)$ factors, and the semidirect product by $\Z_2$ swaps the two identical factors. 

The construction of the branes as gauge bundles proceeds as follows:  

\begin{itemize}

\item The 0-brane is associated to a gauge bundle on the $\IS^8$ surrounding it with non-trivial ${\rm tr}\; F^4$ background for any of the $Spin(16)$ gauge factors (the choice of which one is just a gauge choice, due to the $\Z_2$ gauge symmetry exchanging the two factors). This is in complete analogy with the 0-brane of the 10d $Spin(32)/\Z_2$ theory. In fact, this 0-brane is the endpoint of an open heterotic string, because the Green-Schwarz couplings of the 10d $SO(16)\times SO(16)$ theory contain a $B_2\wedge\text{tr} F^4$ coupling, which creates a tadpole of the 2d theory after $\IS^8$ compactification (see \cite{Polchinski:2005bg,Kaidi:2023tqo,Kaidi:2024cbx} for the 10d $Spin(32)/\Z_2$ case).

\item The 4-brane is associated to a gauge bundle on the $\IS^4$ surrounding it, with instanton numbers $(+1,-1)$ for the two $Spin(16)$ gauge factors. The brane is identified with its anti-4-brane by the $\Z_2$ exchange gauge symmetry, so it is $\Z_2$-charged, in complete analogy with the 4-brane of the 10d $E_8\times E_8$ heterotic.

\item The 6-brane is the monopole of the $\Z_2$ in the quotient in (\ref{global-structure-so16}), so it is constructed as a gauge bundle over the $\IS^2$ surrounding the 6-brane, in complete analogy with the 6-brane of the 10d $Spin(32)/\Z_2$ theory.

\item The 7-brane is a codimension-2 defect with a non-trivial $\Z_2$-bundle on the $\IS^1$ surrounding it, introducing a monodromy exchanging the two identical gauge factors. This is in complete analogy with the 7-brane of the 10d $E_8\times E_8$ heterotic.

\end{itemize}

\begin{figure}[htb]
\begin{center}
\includegraphics[scale=.45]{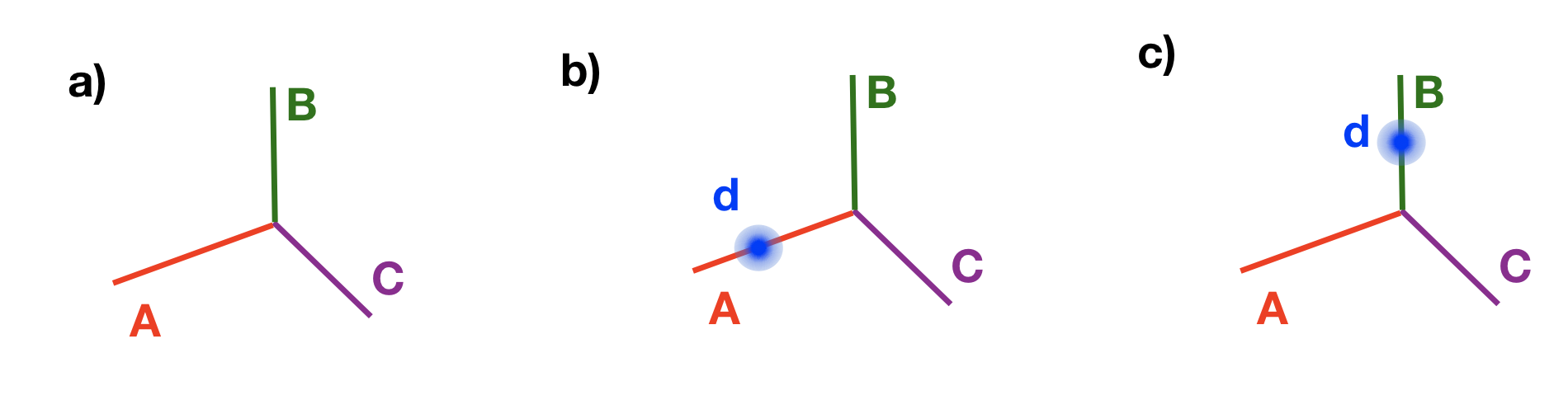}
\caption{\small The brane counterpart of the sliding of junctions in Figure \ref{fig:sliding}.  a) Consider a junction of e.g. three 10d theories (which can be equal or different). b) Now consider a brane (in blue) on one of the branches (in red). c) We slide it across the junction so that it turns into a brane in one of the other two branches (e.g. the green one). 
}
\label{fig:sliding-branes}
\end{center}
\end{figure}

Let us finally offer yet another argument showing that the 10d $SO(16)\times SO(16)$ theory contains the combination of all the non-supersymmetric branes of the two 10d supersymmetric heterotics. The argument is based on the idea of sliding, introduced in section \ref{sec:sliding-junctions} for junctions, but now applied to branes, see Figure \ref{fig:sliding-branes}. We start with the junction of the three 10d non-tachyonic heterotic theories \cite{Tachikawa:2026top} c.f. section \ref{sec:tachikawa-construction}, depicted as $A,B,C$ in Figure \ref{fig:sliding-branes}a. We introduce a non-supersymmetric brane in one of the 10d supersymmetric theories, depicted as a blue dot in the theory $A$ in Figure \ref{fig:sliding-branes}b. We now move it across the junction to one of the other two branches, as in Figure \ref{fig:sliding-branes}c. Now, since the non-supersymmetric branes of the 10d $E_8\times E_8$ theory do not exist in the 10d $Spin(32)/\Z_2$, and vice versa, any non-supersymmetric brane in a 10d supersymmetric branch must end up in the 10d $SO(16)\times SO(16)$ branch after crossing. Hence, the 10d $SO(16)\times SO(16)$ heterotic theory must contain all the branes of both 10d supersymmetric heterotics, namely the 0-, the 4-, the 6-, and the 7-brane, in agreement with our previous derivations. Note also that the branes are expected to be robust under sliding thanks to their non-trivial charge.

Let us note that the sliding argument for branes is identical to the sliding argument for junctions, by simply noticing that the boundary of the mobile junction effectively behaves as the brane, following our argument in Figures \ref{fig:near-horizon}, \ref{fig:junction-gives-brane}. Hence, Figure \ref{fig:sliding-branes} is the brane counterpart of Figure  \ref{fig:sliding}.

In the following section we will freely use these arguments to translate the set of defect junctions with other host theories into their charged brane spectrum, without detailed explanation.

\subsubsection{Branes in the 10d tachyonic heterotics}
\label{sec:branes-10d-tachyonic}

We can apply the above strategy to derive the spectrum of branes of the 10d tachyonic heterotics by using the defect junctions of subcritical non-tachyonic heterotics with 10d tachyonic heterotic host theories. Since the arguments should be familiar by now, our discussion is more sketchy.

From the junction in the middle block of rows in table \ref{table:junctions-subcritical-defect}, we obtain the following results (see table \ref{table:branes-junctions}):

\begin{itemize}

\item There are no charged branes of this kind in the 10d $SO(32)$ or the 10d $E_8\times SO(16)$ theories.

\item The 10d $SO(24)\times SO(8)$ theory contains a 0-brane.

\item The 10d $[E_7\times SU(2)]^2$ theory contains a 4-brane and a 0-brane. 

\item The 10d $U(16)$ theory contains a 6-brane, a 4-brane, and a 0-brane.

\item The 10d $(E_8)_2$ theory contains a 7-brane, a 6-brane, and a 4-brane. In addition, we should expect a 0-brane from the sliding argument.

\end{itemize}

Let us briefly comment on the possible gauge bundle interpretation of these branes, and some related subtleties. An important input for this is the global structure of the gauge groups for the 10d tachyonic heterotics \cite{Fraiman:2023cpa}:
\begin{align}
& Spin(32)\quad ;\quad E_8\times Spin(16)\quad ;\quad \frac{Spin(24)\times Spin(8)}{\Z_2} &  \nonumber \\
& \frac{(E_7\times SU(2))^2}{\Z_2}\rtimes \Z_2\quad ;\quad \frac{SU(16)}{\Z_2}\times U(1)\rtimes \Z_2 
\label{global-rest}
\end{align}
The above global structures clearly allow for a gauge theory interpretation for some of the branes. For instance, the 4-brane of the 10d $E_7\times SU(2)\times E_7\times SU(2)$ theory is associated to a gauge bundle with instanton numbers $(+1,-1)$ on the two $SU(2)$ gauge factors\footnote{This is so as to maintain the 10d $E_7\times E_7$ unbroken, and have it descend to the 6d $E_7\times E_7$ of the near horizon description, as befits the generalization of the arguments in \cite{Kaidi:2023tqo,Kaidi:2024cbx}.} on an $\IS^4$ surrounding the brane, in close analogy with its realization in the 10d $E_8\times E_8$ or $SO(16)\times SO(16)$ theories; also, the 6-brane of the 10d $U(16)$ theory can be described as a non-trivial $\Z_2$-monopole bundle on the $\IS^2$ surrounding it. 

On the other hand, there are some branes which seem to be missing. For instance, the existence of a $\Z_2$ exchanging the two copies of the gauge factors in the 10d $[E_7\times SU(2)]^2$ strongly suggests there should be a 7-brane in this theory. The absence of these branes in our construction seems merely due to the fact, although the $\Z_2$-based construction produces an interesting class of heterotic junctions, it is not a full classification. Hence, some of the junctions, and consequently some of the possible branes, may be missing. Conversely, one may in those cases use the proposed existence of those branes as a tool to predict the existence of new junction configurations. 

Note however that, in some cases, branes which seem to be possible from the gauge bundle viewpoint do not really correspond to charged branes. For instance, the 10d $SO(32)$ theory has a non-trivial quartic Casimir, so it can support a gauge bundle with non-trivial ${\rm tr}\, F^4$ on an $\IS^8$ surrounding the 0-brane. However, such 0-brane cannot be a charged one, carrying worldvolume anomalous content \cite{Kaidi:2024cbx}, since this should be canceled by an inflow from 10d fermions of the host theory, which is simply absent in the 10d $SO(32)$ heterotic. We expect that non-trivial gauge bundles to be really unstable in these cases, but we leave a more detailed description of such processes for future work.

Finally, there are also some branes in the above list which do not admit a clear gauge theory interpretation. For instance, the 10d $[E_7\times SU(2)]^2$ is claimed to admit a 0-brane, but the gauge group does not have a non-trivial quartic Casimir, and hence it cannot support a gauge bundle with non-trivial ${\rm tr}\, F^4$ on an $\IS^8$ surrounding the 0-brane (and similarly for the 0-brane of the 10d $(E_8)_2$ theory expected from sliding). We expect that the solution to this puzzle is that the brane is non-trivially charged, but does not admit a description in terms of $[E_7\times SU(2)]^2$ gauge bundles. It would however admit such a description upon {\em stabilization} (in the mathematical sense) of the gauge group to a larger rank, $E_7\times E_7\times SO(n)$, which then admits a quartic Casimir. This stabilization is physically realized in supercritical extensions of the 10d heterotic theory (see appendix C of \cite{Altavista:2026evd} for an overview of such constructions), or in a UV completion of the 2d CFT by the introduction of extra fermions even under all the $\Z_2$ symmetries\footnote{This assumes that the corresponding brane does not modify the sector of the extra degrees of freedom; in the supercritical context, it implies that the brane stretched along the dimensions ultimately removed by tachyon condensation; if not, the required Casimir would increase its degree with the dimension of the sphere, and would remain trivial.}. In fact, in a sense the fermion $\lambda$ in the construction of the $\Z_2$-based junction already extends the $SU(2)\times SU(2)\equiv SO(4)$ to $SO(5)$, which admits a quartic Casimir. A similar comment applies to the case of the $U(1)\equiv SO(2)$ of the 10d $U(16)$ theory, and to the $O(1)$ associated to the single left-moving fermion of the 10d $(E_8)_2$ theory, explaining why these theories should admit 0-branes\footnote{A further related puzzle regarding the 0-brane is that it is expected to be the endpoint of a fundamental string. This however requires that the corresponding 10d heterotic host theory contains a Green-Schwarz coupling $B_2\wedge{\rm tr}\,F^4$. This is again absent in these theories, but is expected to arise upon stabilization of their gauge groups.}. 

Although we leave a more complete classification of the zoo of branes and the discussion of their properties in the diverse theories for future work, in the next section we exploit our $\Z_2$-based junctions to device novel tools to study the above proposed branes and to derive some non-trivial properties.

\subsection{Brane worldvolume dynamics from junctions}
\label{sec:dynamics}

In this section we argue that one can use junctions of different subcritical non-tachyonic heterotics to learn about the worldvolume theories of branes, and about the existence of brane junctions.

\subsubsection{Branes in subcritical heterotic theories}
\label{sec:branes-subcritical}

In the previous section we have derived the existence of branes in the 10d heterotic theories from junctions of the charged subcritical non-tachyonic heterotics with those 10d heterotic hosts. In this section we apply the same logic, but considering defect junctions of charged subcritical non-tachyonic heterotics with other subcritical non-tachyonic heterotic hosts, to obtain the brane content of the latter theories. Namely, we apply the strategy of Figure \ref{fig:junction-gives-brane} with the pink theory corresponding to a subcritical non-tachyonic heterotic.

\begin{table}[h]
\renewcommand{\arraystretch}{1.25}
\centering
\begin{tabular}{c|cccc}
10d Host$\backslash$Brane  & 0-brane & 4-brane & 6-brane & 7-brane  \\
\hline\hline
2d $SO(24)'$   &  & &&\\
2d $E_8\times SO(8)$    &  &  &   &   \\
2d $SO(24)$   & \no &  &  &   \\
6d $E_7\times E_7$     &  \yes & \no &  &  \\
8d $SU(16)$    & \yes  &  \yes & \no &  \\
9d $(E_8)_2$      &   & \yes  &  \yes & \no \\
\hline
\end{tabular}
\caption{\small The branes in the different non-tachyonic subcritical heterotic theories, as obtained from their junctions with the charged non-tachyonic subcritical heterotics.
}
\label{table:branes-junctions-subcritical}
\end{table}

Since the arguments are familiar by now, we just sketch them. Considering the allowed junctions in table \ref{table:junctions-subcritical-subcritical-defect}, and focusing on charged subcritical non-tachyonic heterotic branch theories, but general subcritical non-tachyonic host theories, we obtain:

\begin{itemize}

\item There are no branes of this kind in the 2d $SO(24)'$ and the 2d $E_8\times SO(8)$ or $SO(24)$ theories.

\item The 6d $E_7\times E_7$ theory contains a 0-brane.

\item The 8d $SU(16)$ theory contains a 0-brane and a 4-brane.

\item The 9d $(E_8)_2$ theory contains a 4-brane and a 6-brane (and a 0-brane is expected from the sliding argument).

\end{itemize}

Several of the comments of section \ref{sec:branes-10d-tachyonic} apply. We again leave for the future the detailed discussion of these branes and their interplay with gauge configurations of the host theories.

\subsubsection{Brane junctions}
\label{sec:brane-junctions}

In the previous section we have used junctions of three non-tachyonic subcritical heterotics to learn about the spectrum of branes in non-tachyonic subcritical heterotic host theories. Actually, this is not the only lesson one can learn from such junctions. In this section we provide a different interpretation of such junctions, which will provide information about some interactions between the different branes of a given host theory. This information can also unveil highly non-trivial information about the worldvolume theory on such branes, namely their topological defects and hence their generalized symmetries.

\begin{figure}[htb]
\begin{center}
\includegraphics[scale=.35]{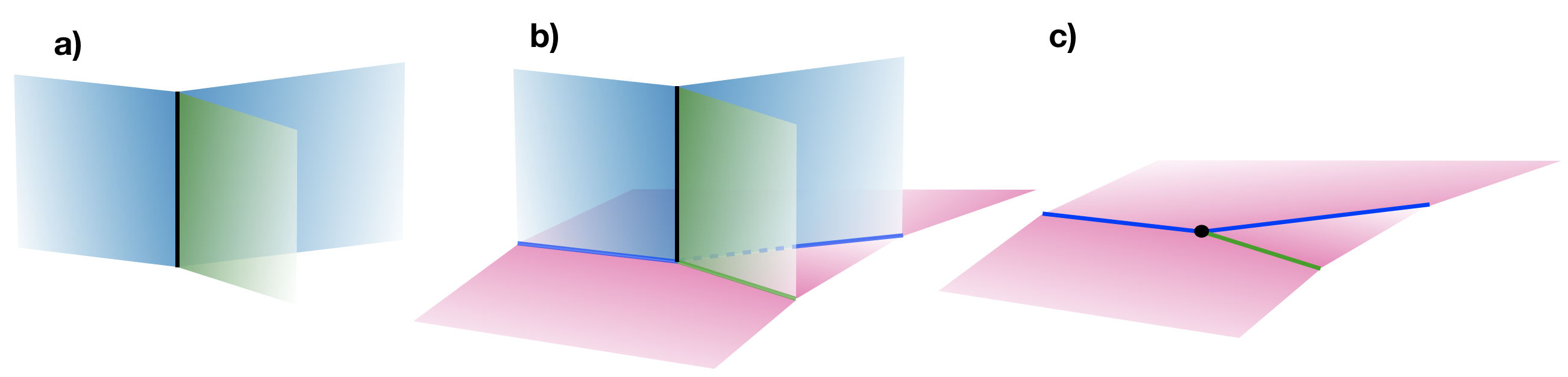}
\caption{\small a) Structure of a junction of non-tachyonic subcritical heterotic theories. b) We can consider all the branches of the junction to end on an overall host theory. c) By the argument in Figure \ref{fig:junction-gives-brane}, the configuration is associated to a junction of the corresponding branes in the overall host theory.}
\label{fig:brane-junction}
\end{center}
\end{figure}

Let us consider a junction of three charged non-tachyonic subcritical heterotics. From the discussion in section \ref{sec:junctions-subcritical}, this describes some defect junction of a non-tachyonic subcritical heterotic branch theory ending on a higher-dimensional non-tachyonic subcritical heterotic, see Figure \ref{fig:brane-junction}a. Now we can consider each of the branches of this junction to end on one heterotic overall host theory, common to all of them, see Figure \ref{fig:brane-junction}b. For concreteness we will consider the case of the 10d $SO(16)\times SO(16)$ theory, which admits defect junctions with any subcritical non-tachyonic heterotic; clearly, the argument works similarly for any other overall host theory (either 10d or also subcritical) admitting the relevant junctions. We can now apply the strategy of Figure \ref{fig:junction-gives-brane} to add ETW defects to the subcritical heterotic theories, and stack them on top of the junctions with the overall host theory. The result, shown in Figure \ref{fig:brane-junction}c, is a junction of branes in the overall host theory (which by construction admits all those branes participating in the junction).

Hence, the junctions of charged non-tachyonic subcritical heterotics can be directly translated into junctions of branes in any host theory admitting them. From the junctions of charged non-tachyonic subcritical heterotics in table \ref{table:junctions-subcritical-subcritical-defect}, the junctions of branes are:

\begin{itemize}

\item A 0-brane can end on a 4-brane, or a 6-brane (or, by sliding, on a 7-brane).   

\item A 4-brane  can end on a 6-brane, or a 7-brane.  

\item A 6-brane can end on a 7-brane. 

\end{itemize}

In short, there exist all the possible junctions in which a lower-dimensional brane ends on a higher-dimensional brane, within a host theory admitting both kinds of branes. Note that this is consistent with (the brane junction version of) sliding. 

For instance, all those junctions of branes exist in e.g. the 10d $SO(16)\times SO(16)$, and some of them can also be realized in the 10d supersymmetric heterotics. We leave it as an exercise for the reader to identify the possible brane junctions in the different (supersymmetric or not, tachyonic or not, 10d or subcritical) theories.

As is familiar from the case of BPS branes, the knowledge of which other branes can end on them provides valuable information about the worldvolume content of (continuous or discrete) gauge fields. For instance, the 6- and 7-brane
must contain worldvolume $\Z_2$ gauge fields coupling to the boundary of the lower-dimensional branes capable of ending on them. Also, the 4-, 6- and 7-branes should contain a worldvolume 0-form gauge field (a worldvolume axion scalar) coupling to the $\Z$-charged boundary of the 0-brane, which can end on them. More in general, we expect that the realization of the branes at the boundary of the corresponding non-tachyonic subcritical heterotic theory to provide a set of topological operators characterizing the generalize symmetries of the worldvolume theory. We leave a more systematic exploration of this interesting direction for future work.

\section{Conclusions}
\label{sec:conclu}

In this paper we have explored junctions of string theories of different spacetime dimensionality. This is motivated by the general validity of the cobordism conjecture, which, applied to uncompactified string theories, should be able to relate not only 10d critical theories, but also string theories in other dimensions rendered consistent thanks to a linear dilaton background. We have focused on the relations among 10d heterotics (supersymmetric or not, tachyonic or not) and subcritical heterotic theories (focusing on the non-tachyonic ones). We have constructed a fairly large class of explicit junctions of 10d heterotic theories, using techniques generalizing those in \cite{Altavista:2026edv, Tachikawa:2026top}.
Subsequently, junctions involving subcritical branches are explicitly carved out via tachyon condensation from junctions of 10d heterotics involving tachyonic branches. 

We have also exploited such junctions to provide a novel understanding of charged branes in heterotic string theories (both 10d and subcritical), and to recover the brane content of the 10d supersymmetric heterotics, and to propose the existence of similar branes in the 10d non-supersymmetric heterotics (including the $SO(16)\times SO(16)$ theory and the tachyonic ones) and in the subcritical non-tachyonic theories. Moreover, these techniques allow to derive new interesting properties about such branes, in particular we have argued for the existence of configurations of branes ending on higher-dimensional branes, and we have explored some of their implications. Finally, the set of junctions has allowed us to check the consistency with the known TMF classes of non-tachyonic heterotic theories, and to extract the TMF classes of the remaining theories (which are interestingly found to be all trivial).

Some interesting open questions are: 

\begin{itemize}

\item The triviality of the TMF class for the 10d tachyonic heterotics implies the existence of new interesting configurations for these theories, including ETW configurations, or domain walls among them, admitting a description purely in terms of worldsheet cobordisms. It would be interesting to explore the realization of these configurations, and their interplay with their gauge symmetries so as to be compatible with chirality.

\item We have emphasized the intriguing property that 10d heterotics in the trivial TMF class (the 10d tachyonic theories) can nevertheless acquire non-trivial lower-dimensional TMF classes upon tachyon condensation (i.e. those of the subcritical non-tachyonic heterotics). This is highly reminiscent of induced brane charges in the context of open strings. It would be interesting to understand the proper mathematical formulation of these induced lower-dimensional TMF classes in higher-dimensional theories. This would moreover allow the perspective to consider string theories in a given spacetime dimension as closed tachyon solitons of higher-dimensional theories (generalizing the relation between supercritical and 10d string theories in \cite{Hellerman:2006nx,Hellerman:2006hf,Hellerman:2006ff,Hellerman:2007fc,Hellerman:2007ym,Hellerman:2007zz,Hellerman:2008wp,Hellerman:2010dv,Berasaluce-Gonzalez:2013sna,Garcia-Etxebarria:2014txa,Garcia-Etxebarria:2015ota,Angius:2022mgh}).

\item Our $\Z_2$-based construction of junctions, and hence of branes, is not a full classification. It would be interesting to construct and/or classify other possible junctions and study their implications for heterotic branes. In particular, this would provide a more complete picture about the topological defects of their worldvolume theory and hence fully characterize their generalized symmetries, as a further step into the understanding of their worldvolume dynamics.

\item Our junctions provide a novel insight into heterotic branes, in particular a fairly explicit realization of the gluing of the subcritical heterotic in the near-horizon region with the asymptotically flat spacetime of the host theory. This description goes beyond the mere near-horizon one provide in \cite{Kaidi:2023tqo,Kaidi:2024cbx}. It would be interesting to exploit our construction for quantitative computations of brane properties, such as their tensions.

\item We have focused on junctions of subcritical heterotics, but the ideas can be generalized to the construction of junctions of type II and type 0 theories, including their subcritical 2d versions. It would be interesting to explore the implications of such junctions, along the lines pioneered in this paper.

\item Subcritical 2d theories have a celebrated description in terms of matrix models (see \cite{Klebanov:1991qa, Nakayama:2004vk} for reviews of this field at its different stages). It is a promising direction to explore the realization of junctions of such theories in this language.

\item Finally, there is a recent interest in compactifications in exotic geometries like $\IS^1\vee\IS^1$ \cite{Baykara:2026gem,Altavista:2026evd,Baykara:2026vdc,Altavista:2026brr} (see also \cite{Dasgupta:2026maq,Basile:2026trt,Cribiori:2026kpk} for further references). Junctions may be a template for a classical description of the joining point in such quantum compactifications  \cite{Basile:2026trt}, and may provide a systematic way to explore the possible realization of  other compactifications on graphs, built as networks of junctions (see \cite{Altavista:2026muc} for realizations in the heterotic context). 

\end{itemize}

We plan to come back to these and other interesting questions in the future.

\section*{Acknowledgments}

We are pleased to thank Ivano Basile, Bernardo Fraiman, Markus Dierigl, Miguel Montero, Salvatore Raucci, Ignacio Ruiz, and Hao Y. Zhang for useful discussions. This publication has been funded within the framework of the R\&D\&I Projects PID2024-156043NB-I00 and CEX2025-001574-S, funded by MICIU/AEI/10.13039/501100011033. The research presented in this publication falls within the research line Strings and Quantum Gravity.
The work by C. A. is supported by the fellowship LCF/BQ/DFI25/13000111 from ``La Caixa'' Foundation (ID 100010434). E. A. is supported by the fellowship LCF/BQ/DI24/12070005 from ``La Caixa'' Foundation (ID 100010434). R.A. acknowledges support from the ERC Starting Grant QGuide- 101042568- StG 2021, the Deutsche Forschungsgemeinschaft through the Collaborative Research Center 1624 “Higher Structures, Moduli Spaces and Integrability” and the Deutsche Forschungsgemeinschaft under Germany’s Excellence Strategy EXC 2121 Quantum Universe 390833306. C.W. is supported by program PIPF-2024/TEC-34293 from Comunidad de Madrid.

\section*{Note on AI use}

We have checked our findings regarding the scan over $\Z_2$-based junctions of 10d fermionic theories against independent computations by Claude, version Fable 5.2. Within this AI-assisted scan, the junctions with empty entries (no checkmarks) are claimed not to be achieved with a single $\Z_2$. We have partly explored the construction of these junctions with other orbifolds or alternative realizations, either directly or with AI assistance, but we leave their full exploration for future work.

\newpage

\appendix

\section{Fermionization and all that}
\label{app:fermionization}

\subsection{Fermionization}
\label{app:fermionization-pf}

In the modern language of quantum field theory, fermionization is a procedure that allows one to construct a fermionic theory on a spin manifold starting from a bosonic one. In this section, we will review the main aspects of this construction and discuss how its application to the two supersymmetric heterotic theories, $Spin(32)/\Z_2$ and $E_8 \times E_8$, allows to construct all the non-supersymmetric heterotic theories. \\

\subsubsection{Construction of torus partition functions}

Let us start by considering a two-dimensional bosonic CFT $A$ with a non-anomalous $\Z_2=\langle g\rangle$ symmetry. The Hilbert space of the theory and its $g$-twisted sector can be decomposed according to the eigenvalues of $g$ as follows:
\begin{equation}
    \mathcal{H}^A \, = \, S \, \oplus \, T \, , 
\end{equation}
\begin{equation}
    \mathcal{H}^A_{g} \, = \, U \, \oplus \, V \, . 
\end{equation}
Here, $S$ and $T$ denote the subspaces of the untwisted Hilbert space $\mathcal{H}^A$ consisting of states that are even and odd under the action of $g$, respectively. Similarly, the $g$-twisted Hilbert space $\mathcal{H}^A_g$ admits an analogous decomposition, where $U$ and $V$ consist of $g$-twisted states that are even and odd under the action of $g$, respectively.

Since the $\Z_2$ symmetry is non-anomalous, it can be gauged, giving rise to the orbifold theory
\begin{equation}
D \, = \, A \, / \, \Z_2 \, .
\end{equation}
The orbifold construction produces a new theory $D$ equipped with a non-anomalous quantum symmetry $\hat{\Z}_2 = \langle \hat{g} \rangle$. The spectrum of this theory is obtained by reorganizing the states of the parent theory into its untwisted and $\hat{g}$-twisted sectors as follows:
\begin{equation}
\begin{split}
& \mathcal{H}^D \, = \, S \, \oplus \, U \, , \\
& \mathcal{H}^D_{\hat{g}} \, = \, T \, \oplus \, V \, .\\
\end{split}
\label{e:D_Hilbert_spaces}
\end{equation}
The quantum symmetry acts with eigenvalue $+1$ on states originating from the untwisted sector of $A$, namely those in $S$ and $T$, and with eigenvalue $-1$ on states originating from the $g$-twisted sector, namely those in $U$ and $V$. Gauging $\hat{\Z}_2$ in $D$ therefore recovers the original theory, $A = D / \hat{\Z}_2$.

We now turn to the fermionization procedure, which can also be implemented using the non-anomalous $\Z_2$ symmetry of $A$. The construction proceeds by placing the bosonic theory $A$ on a spin manifold $(\Sigma,\rho)$, stacking it with the $\Z_2$-symmetric invertible spin phase $q$, and then gauging the diagonal $\Z_2$ symmetry generated by $gh$. Here, $g$ is the generator of the original $\Z_2$ symmetry of $A$, while $h$ denotes the generator of the $\Z_2$ global symmetry of $q$. We denote the resulting fermionic theory by
\begin{equation}
    F^A \, = \, \left( A \times q\right)\, / \, \Z^{diag}_2.
\end{equation}
This theory has a $\Z^F_2$ global symmetry generated by the fermion parity operator $(-1)^F$. Its Hilbert space decomposes into two sectors according to the choice of spin structure along the spatial circle $S^1$: the Neveu–Schwarz (NS) sector, corresponding to antiperiodic boundary conditions for fermions, and the Ramond (R) sector, corresponding to periodic boundary conditions. Each sector can be further decomposed according to the eigenvalues of $(-1)^F$, distinguishing states with even (bosonic) and odd (fermionic) fermion parity. The resulting decomposition is summarized in Table  \ref{t:Hilbert_spaces}. Notice that the assignment of fermion parity in the Ramond sector is a matter of convention. Here, we adopt the convention that will be used throughout this work. \\

\begin{table}[ht!]
\centering
\begin{tikzpicture}[>=stealth]

\node (A) at (0,3.5) {
\begin{tabular}{|c|c|c|}
\hline
\multicolumn{3}{|c|}{\textbf{Theory $A$}}\\
\hline
$g$ & Untwisted & $g$-twisted \\ \hline
$+1$ & {\color{green}{S}} & {\color{red}{U}} \\ \hline
$-1$ & {\color{blue}{T}} & V \\ \hline
\end{tabular}
};

\node (D) at (-3.7,0) {
\begin{tabular}{|c|c|c|}
\hline
\multicolumn{3}{|c|}{\textbf{Theory $D$}}\\
\hline
$\hat{g}$ & Untwisted & $\hat{g}$-twisted \\ \hline
$+1$ & {\color{green}{S}} & {\color{blue}{T}} \\ \hline
$-1$ & {\color{red}{U}} & V \\ \hline
\end{tabular}
};

\node (F) at (3.7,0) {
\begin{tabular}{|c|c|c|}
\hline
\multicolumn{3}{|c|}{\textbf{Theory $F^A$}}\\
\hline
$(-1)^F$ & NS & R \\ \hline
$+1$ & {\color{green}{S}} & {\color{blue}{T}} \\ \hline
$-1$ & V &  {\color{red}{U}} \\ \hline
\end{tabular}
};

\draw[->, thick]
([xshift=-0.7cm]A.south) --
node[pos=0.65,above=3pt, xshift=-1cm]
{$A/\Z_2$}
([xshift=0.5cm]D.north);

\draw[->, thick]
([xshift=0.7cm]A.south) --
node[pos=0.65, above=3pt, xshift=1cm]
{$(A \times \mathcal{T}_{\mathrm{Arf}})/\Z^{diag}_2$}
([xshift=-0.5cm]F.north);

\end{tikzpicture}
\caption{Organization of the Hilbert space sectors of the bosonic theory $A$, its $\Z_2$ orbifold $D$, and the fermionized theory $F^A$.}
\label{t:Hilbert_spaces}
\end{table}

\begin{figure}[h!]
    \centering
    \includegraphics[width=0.5\linewidth]{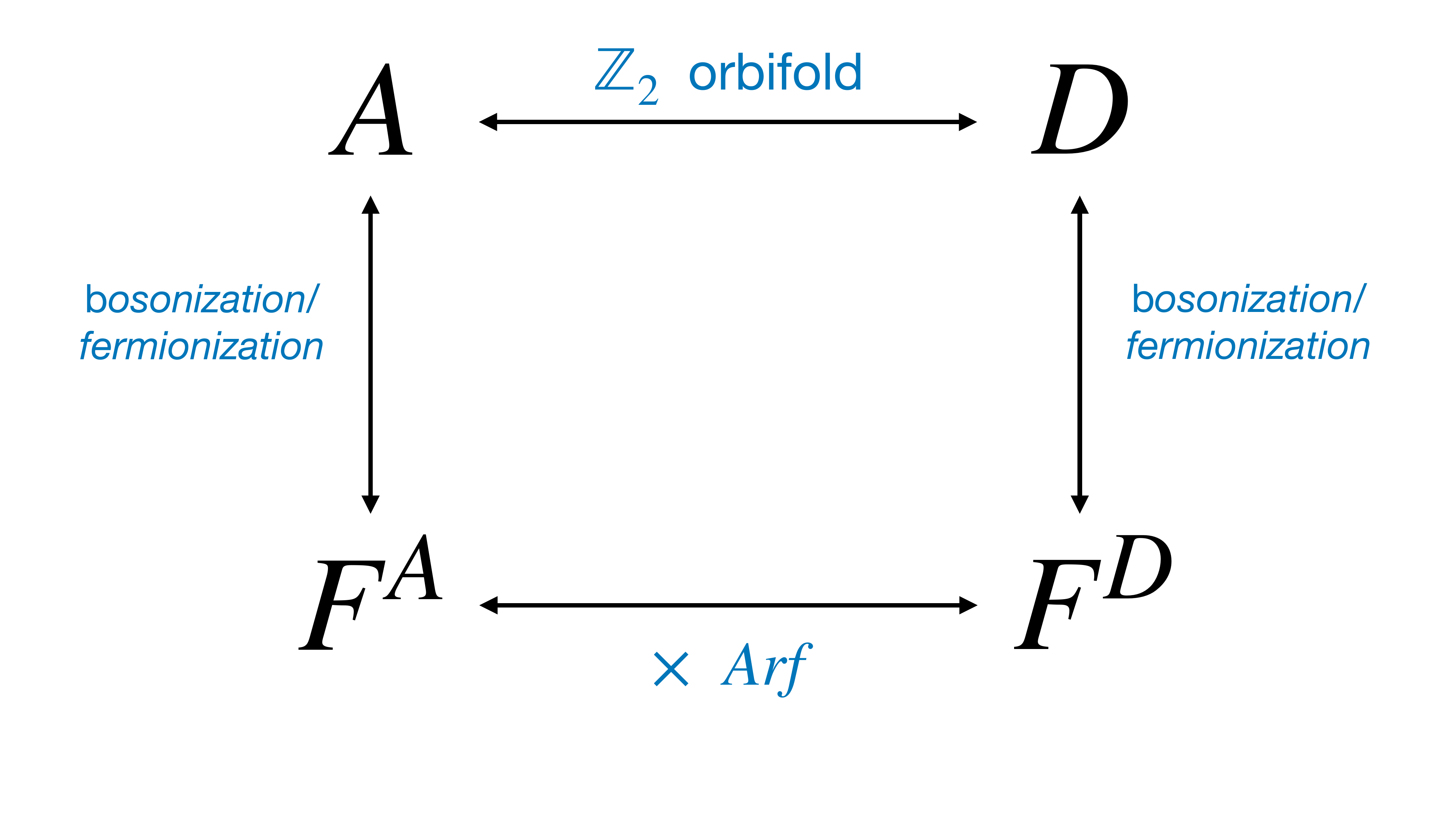}
    \caption{Web of dualities.}
    \label{f:square}
\end{figure}

The same fermionization procedure can also be applied to the theory $D$ using its quantum symmetry $\hat{\Z}_2$, giving rise to a second fermionic theory $F^D$. The two fermionic theories $F^A$ and $F^D$ differ only in the assignment of fermion parity in the Ramond sector, or equivalently, by stacking with the Arf theory. The complete set of relations among these theories is summarized in Figure  \ref{f:square}. 

Implementing the fermionization procedure on a torus $\Sigma=T^2$ equipped with a spin structure $\rho$, the partition function of the resulting fermionic theory can be expressed in terms of the twisted-twining partition functions of the parent bosonic theory as
\begin{equation}
    Z^{F^A} \left[ T^2, \rho \right] = \frac{1}{2} \sum_{s_i=0,1} Z^A \left[ T^2 \right]^{s_2}_{s_1} \, \, Z_{q} \left[ T^2, \rho ; s \right] \, .
    \label{e:partition_function_fermionization}
\end{equation}

Here, $s=(s_1,s_2)\in H^1(T^2,\Z_2)$ specifies a flat background gauge field for the $\Z_2=\langle g\rangle$ symmetry of $A$, with $s_1$ and $s_2$ denoting its holonomies along the spatial and temporal cycles of the torus, respectively. The functions $Z^A \left[ T^2 \right]_{s_1}^{s_2}$ are the $g^{s_1}$-twisted, $g^{s_2}$-twined partition functions of the parent bosonic theory $A$, defined by
\begin{equation}
    Z^A \left[ T^2 \right]_{s_1}^{s_2} = Tr_{\mathcal{H}^A_{g^{s_1}}} \left[ q^{L_0-c/24} g^{s_2} \right].
\end{equation}
The factor $Z_{q} \left[ T^2,\rho;s\right]$ denotes the partition function of the theory $q$ on the spin structure $\rho$ in the presence of the $\Z_2$ background gauge field $s$:
\begin{equation}
    Z_{q} \left[ T^2 , \rho; s \right] \, = \, e^{i \pi Arf \left[ \rho+ s \right]}  e^{i \pi Arf \left[ \rho\right]} = e^{i \pi (\rho_1+s_1)(\rho_2+s_2)} e^{i\pi \rho_1\rho_2}.
    \label{e:partition_function_q}
\end{equation}
In the last equality, we have parametrized the spin structures on $T^2$ by $\rho=(\rho_1,\rho_2)$, where the first and second components specify the fermionic boundary conditions along the spatial and temporal $S^1$ cycles, respectively. We adopt the convention $\rho_i=0$ for antiperiodic (NS) boundary conditions and $\rho_i=1$ for periodic (R) boundary conditions. All additions involving $\rho_i$ and $s_i$ are understood modulo $2$.

For all the possible choices of the spin structure the resulting partition functions are
\begin{equation}
    \begin{split}
        & Z^{F^A} \left[ T^2, NS-NS \right] = \frac{1}{2} \left[ Z^A \left[ T^2 \right] +Z^A \left[ T^2 \right]^1_0+Z^A \left[ T^2 \right]^0_1-Z^A \left[ T^2 \right]^1_1 \right] = Z_S + Z_V \\
        & Z^{F^A} \left[ T^2, NS-R \right] = \frac{1}{2} \left[ Z^A \left[ T^2 \right] +Z^A \left[ T^2 \right]^1_0-Z^A \left[ T^2 \right]^0_1+Z^A \left[ T^2 \right]^1_1 \right] = Z_S - Z_V \\
        & Z^{F^A} \left[ T^2, R-NS \right] = \frac{1}{2} \left[ Z^A \left[ T^2 \right] -Z^A \left[ T^2 \right]^1_0+Z^A \left[ T^2 \right]^0_1+Z^A \left[ T^2 \right]^1_1 \right] = Z_T + Z_U \\
        & Z^{F^A} \left[ T^2, R-R \right] = \frac{1}{2} \left[ Z^A \left[ T^2 \right] \textcolor{red}{-}Z^A \left[ T^2 \right]^1_0\textcolor{red}{-}Z^A \left[ T^2 \right]^0_1\textcolor{red}{-}Z^A \left[ T^2 \right]^1_1 \right] = Z_T - Z_U, \\
    \end{split}
    \label{e:Z_FA}
\end{equation}
where in the last equations we used the expressions
\begin{equation}
    \begin{split}
        & Z^A \left[ T^2 \right] = Tr_{\mathcal{H}^A} \left[ q^{L_0-c/24}\right] = Tr_{\mathcal{H}_S } \left[ q^{L_0-c/24}\right] +Tr_{\mathcal{H}_T} \left[ q^{L_0-c/24}\right] = Z_S+Z_T \\
        & Z^A \left[ T^2 \right]_0^1 = Tr_{\mathcal{H}^A} \left[ q^{L_0-c/24} \hat{g} \right] = Tr_{\mathcal{H}_S } \left[ q^{L_0-c/24}\right] -Tr_{\mathcal{H}_T} \left[ q^{L_0-c/24}\right] = Z_S-Z_T \\
        & Z^A \left[ T^2 \right]^0_1 = Tr_{\mathcal{H}^A_{g-twist}} \left[ q^{L_0-c/24}\right] = Tr_{\mathcal{H}_U } \left[ q^{L_0-c/24}\right] +Tr_{\mathcal{H}_V} \left[ q^{L_0-c/24}\right] = Z_U+Z_V \\
        & Z^A \left[ T^2 \right]^1_1 = Tr_{\mathcal{H}^A_{g-twist}} \left[ q^{L_0-c/24} \hat{g} \right] = Tr_{\mathcal{H}_U } \left[ q^{L_0-c/24}\right] -Tr_{\mathcal{H}_V} \left[ q^{L_0-c/24}\right] = Z_U-Z_V .\\
    \end{split}
\end{equation}
Notice that these partition functions exactly reproduce the organization of the spectrum between the NS and R sectors, as well as between states with positive (bosons) and negative (fermions) fermion number, as summarized in Table \ref{t:Hilbert_spaces}. 

The main outcome of this construction is that, starting from a bosonic theory $A$ equipped with a non-anomalous $\Z_2$ global symmetry, two potentially distinct theories can be obtained through different gauging procedures: the conventional orbifold $A/\Z_2$ and the fermionized theory $F^A$. This result underlies the mechanism used in \cite{Tachikawa:2026top} and reviewed in Section \ref{sec:tachikawa-construction} to construct the triple junctions involving the three theories $A- A/\Z_2 -(A \times q)/\Z_2$.

\subsubsection{An illustrative example: $SO(32)$ theory from the $Spin(32)/\Z_2$ theory}
\label{app:fermionization-so32-spin32z2}

Let us apply this mechanism by taking the theory $A$ to be the $10d$ supersymmetric heterotic $\mathrm{Spin}(32)/\Z_2$ theory and considering a non-anomalous $\Z_2$ symmetry acting only on its internal sector, as follows. The internal sector $V^{D^+_{16}}$ of this theory admits a description in terms of a lattice VOA based on the lattice
\begin{equation}
    D^+_{16} \, = \, D_{16} \cup \left( D_{16} + s \right)
    \label{e:D16+_lattice},
\end{equation}
where $D_{16}$ is the root lattice of $so(32)_1$ and $(D_{16} + s)$ denotes the spinorial module of the same algebra. The $\Z_2$ symmetry we are considering acts trivially on the Cartan currents of $so(32)_1$ and by multiplication a $U(1)$ phase of the form $e^{2 \pi i x \cdot k}$ on the vertex operators $\mathcal{V}_k$, with momenta $k$ taking values in the lattice \eqref{e:D16+_lattice}. The shift vector $x$ is given by
\begin{equation}
    x \, = \, \left( 1,0,0,0,0,0,0,0,0,0,0,0,0,0,0,0\right) , 
    \label{e:shift_Z_2^0}
\end{equation}
corresponding to an object in the vectorial module at the level of the $so(32)_1$ algebra. The action of this $\Z_2$ on the vacuum and the spinorial module \eqref{e:D16+_lattice} contributing to the spectrum is summarized in Table  \ref{t:Z_2^0_action_VD+16}.

\begin{table}[h!]
    \centering
    \begin{tabular}{|c|c|c|c|c|c|}
\hline
\rowcolor{blue!20}
\multicolumn{6}{|c|}{\textbf{Theory $V^{D^+_{16}}$} }\\
\hline
\multicolumn{3}{|c|}{\textbf{Untwisted}} &
\multicolumn{3}{c|}{\textbf{Twisted}}\\
\hline
$so(32)_1$ & Lattice & $\Z_2$ & $so(32)_1$ & Lattice &  $\Z_2$\\ \hline
$(0)$ & $D_{16}$ & $+1$ & $(c)$ & $D_{16}+c$ & $+1$ \\ \hline
$(s)$ & $D_{16} +s $ &  $-1$ & $(v)$& $D_{16}+v$ & $-1$ \\ \hline
\end{tabular}
    \caption{Action of the symmetry $\Z_2$ on the spectrum of the internal sector $V^{D^+_{16}}$ of the $SO(32)/\Z_2$ heterotic theory.}
    \label{t:Z_2^0_action_VD+16}
\end{table} 
 Notice that the symmetry we are using on this example corresponds to the $\Z_2^{\langle 0 \rangle}$ symmetry classified in \cite{BoyleSmith:2023xkd} and generated by the order-two element $\langle 0 \rangle_1$. This symmetry preserves the entire current algebra $so(32)_1$.
 
The first computation we wish to perform is the conventional gauging of this symmetry to obtain the theory $\left(Spin(32)/\Z_2 \right) / \Z_2$.  Since the symmetry acts exclusively on the internal sector, we can implement the procedure in two steps, first by computing the orbifold $V^{D^+_{16}}/\Z_2^{\langle 0 \rangle}$ and then by coupling the resulting theory to the worldsheet degrees of freedom describing the ten non-compact spacetime dimensions. Using the shift vector \eqref{e:shift_Z_2^0}, we can construct the twisted sector, which consists of vertex operators with momenta taking values in the shifted lattice $\left( D_{16}+v\right) \cup \left( D_{16}+c \right)$. The action of the symmetry on the twisted sector is summarized in Table \ref{t:Z_2^0_action_VD+16}. Notice that the action of $\Z_2$ on the twisted sector is determined by its action on the original theory, up to a sign $\pm$, which is the same for all the twisted states. This sign is fixed by requiring the appropriate modular covariance properties of the partition functions and the locality of the operator algebra of the resulting orbifold theory. 

The projection onto the $\Z_2$-invariant states in both the untwisted and twisted sectors reproduces the spectrum of $V^{D^+_{16}}$ up to the outer automorphism of $so(32)_1$ exchanging the two spinorial representations $s \leftrightarrow c$:
\begin{equation}
    V^{D^+_{16}}/ \Z_2^{\langle 0 \rangle} \, = \, (0) \oplus (c) \simeq V^{D^+_{16}} .
\end{equation}
Upon coupling the resulting internal theory to the common $10d$ sector, we recover the $10d$ supersymmetric $\mathrm{Spin}(32)/\Z_2$ heterotic theory, with the opposite choice of chirality for the internal spinorial representation. The resulting theory is therefore isomorphic to the original one. \\

Let us now implement the fermionization procedure using the same symmetry $\Z_2$. Once again, since the symmetry acts exclusively on the internal sector, we can first implement the fermionization of $V^{D^+_{16}}$ and subsequently couple the resulting theory to the common $10d$ sector. As explained above, the procedure consists of placing the theory on the spin manifold $\left(T^2,\rho\right)$, stacking it with the topological Arf theory $\mathcal{T}_{Arf}$, and then gauging the diagonal symmetry $\Z_2^{diag}$, which acts simultaneously as $\Z_2$ on $V^{D^+_{16}}$ and as the fermion-parity symmetry $(-1)^F$ on $\mathcal{T}_{Arf}$. Using the fermionization formula \eqref{e:Z_FA}, we obtain the following partition functions for the fermionized theory, corresponding to the four possible choices of spin structure:
\begin{equation}
    \begin{split}
    &    Z^{F^{\langle 0 \rangle_1}} \left[ T^2, NS-NS \right] = \chi_0^{so(32)} + \chi_v^{so(32)} \\ 
    &Z^{F^{\langle 0 \rangle_1}} \left[ T^2, NS-R \right] = \chi_0^{so(32)} - \chi_v^{so(32)} \\
    &Z^{F^{\langle 0 \rangle_1}} \left[ T^2, R-NS \right] = \chi_s^{so(32)} + \chi_c^{so(32)} \\
    &Z^{F^{\langle 0 \rangle_1}} \left[ T^2, R-R \right] = \chi_s^{so(32)} - \chi_c^{so(32)} \, . \\
    \end{split}
    \label{e:Z_F_0_1}
\end{equation}
The characters $\chi_{\mathcal{R}}^{so(32)}$, with $\mathcal{R}=0,v,s,c$, appearing in the expressions above are the characters of the four irreducible representations of the affine algebra $so(32)_1$. More generally, the unflavored characters of $so(2n)_1$ admit the following expressions in terms of the Jacobi theta functions and the Dedekind eta function:
\begin{equation}
\begin{split}
\chi^{so(2n)}_0(\tau)&={1\over 2\eta(\tau)^{n}}(\theta_3^{n} \,(\tau) + \theta_4^{n}(\tau)) \\
\chi^{so(2n)}_v(\tau)&={1\over 2\eta(\tau)^{n}} \, (\theta_3^{n}(\tau) - \theta_4^{n}(\tau)) \\ 
\chi^{so(2n)}_s(\tau)&= \chi^{so(2n)}_c(\tau) \, = \, {1\over 2\eta(\tau)^{n}}\theta_2^{n}(\tau) .
\end{split}
\end{equation}
The expressions in \eqref{e:Z_F_0_1} are precisely the partition functions of the theory $32\psi$ of $32$ free Majorana-Weyl fermions. Its spectrum, organized into the NS and R sectors and graded by fermion parity, is summarized in Table \ref{t:spectrum_32psi}.

\begin{table}[h!]
    \centering
    \begin{tabular}{|c|c|c|}
\hline
\rowcolor{pink!30}
\multicolumn{3}{|c|}{\textbf{Theory $32 \psi$} }\\
\hline
$(-1)^F$ & NS & R \\ \hline
+1 & $(0)$ & $ (s)$ \\ \hline
-1 & $(v)$ &  $(c)$  \\ \hline
\end{tabular}
    \caption{Spectrum of the fermionic theory $32 \psi$ organized between the NS and R sectors and graded by fermion parity.}
    \label{t:spectrum_32psi}
\end{table}

Coupling this internal fermionic theory to the left- and right-moving sectors describing the ten non-compact dimensions of the heterotic string, and implementing the GSO projection using the partition functions in  \eqref{e:Z_F_0_1} one obtains the full partition function of the non-supersymmetric $SO(32)$ heterotic theory. In light-cone gauge, this takes the form:
\begin{equation}
  Z_{SO(32)}= \frac{1}{\tau_2^4 \vert \eta(\tau) \vert^{16}} \left[ \overline{\chi_0}^{so(8)} \chi_0^{so(32)} + \overline{\chi_v}^{so(8)} \chi_v^{so(32)} -\overline{\chi_s}^{so(8)} \chi_s^{so(32)}- \overline{\chi_c}^{so(8)} \chi_c^{so(32)}  \right]  \, .
\end{equation}
The set of theories $Spin(32)/\Z_2 - Spin(32)/\Z_2 - SO(32) $ linked with the construction described above provides an example of defect junctions as described in Section \ref{sec:junctions-10d}.

\subsection{$\Z_2$ symmetries of fermionic theories}
\label{app:fermionic-z2}
In the main text of this work, we extend the mechanism underlying the $\Z_2$-based junctions construction to the case in which the theory $T$ is fermionic. The aim of this appendix is to describe the two gauging procedures leading to $T/\Z_2$ and $(T \times q)/\Z_2$ in this more general setting and to describe the symmetries of non-supersymmetric heterotic theories to which this construction can be applied. A systematic classification of the $\Z_2$ symmetries acting exclusively on the internal sectors of non-supersymmetric heterotic strings and arising as lifts of the bosonic $\Z_2$ symmetries of the internal CFTs of the two supersymmetric heterotic strings, classified in \cite{BoyleSmith:2023xkd}, is provided in \cite{Altavista:2026aaa}. We briefly review this classification here, as the symmetries identified therein provide the building blocks for the construction of all the $\Z_2$-based junctions involving exclusively non-supersymmetric heterotic theories presented in the main text.  

\subsubsection{The quotients $T/Z_2$ and $(T\times q)/\Z_2$ for fermionic $T$}
\label{app:fermionic-junctions-partition-functions}
Let us consider $T$ to be a fermionic theory defined on a spin manifold, as all the holomorphic CFT at central charge $c_L=16$ describing the internal sectors of the non-supersymmetric heterotic string theories, and let $\Z_2= \langle g \rangle$ be a non-anomalous symmetry of the theory. 

The standard gauging procedure allows to construct the orbifold theory $T'=T/\Z_2$ which may either be isomorphic to the parent theory, $T \simeq T'$, in the case of a self-orbifold, or correspond to a distinct fermionic theory with the same central charge. 

Let us now turn to the fermionization procedure. As in the bosonic case, the first step consists of stacking $T$ with the invertible spin topological field theory $q$, which carries an additional $\Z_2$ global symmetry independent of its intrinsic fermion parity. Looking at the partition function in \eqref{e:partition_function_q}, the theory $q$ can be understood as the product of two Arf theories, one charged and the other neutral under this $\Z_2$ symmetry. Denoting by $s$ the generator of this symmetry, the construction proceeds by gauging the diagonal $\Z_2^{diag}$ symmetry of the product theory $T \times q$, generated by $\widetilde{g}=gs$. Since the two Arf factors contribute with the same sign minus, to the fermion parity in the Ramond sector of $T$ upon stacking $q$, their combined contribution leaves the fermion-parity grading of the whole untwisted spectrum unchanged. However, only the charged Arf factor contributes to the action of the diagonal symmetry. Consequently, the action of $\widetilde{g}$ on the untwisted spectrum of $T \times q$ coincides with that of $g$ in the NS sector and differs from it by an overall minus sign in the R sector:
\begin{equation}
    \begin{split}
        &\left. \widetilde{g} \right|_{NS}
        \, = \, \left. g \right|_{NS} \, , \\
        &\left. \widetilde{g} \right|_{R}
        \, = \, - \left. g \right|_{R} \, .
    \end{split}
\end{equation}
In the $\widetilde{g}$-twisted sector the charged and the neutral Arf factors contribute with opposite sign to the total fermion parity, leading to an overall reversing of the fermion parity-grading both on the NS and the R sectors. Consequently, the action of $\widetilde{g}$ on the twisted spectrum is opposite with respect to the one in the untwisted sector, in particular:
\begin{equation}
    \begin{split}
        &\left. \widetilde{g} \right|_{NS,\mathrm{tw}}
        \, = \, - \left. g \right|_{NS,\mathrm{tw}} \, , \\
        &\left. \widetilde{g} \right|_{R,\mathrm{tw}}
        \, = \, \left. g \right|_{R,\mathrm{tw}} \, .
    \end{split}
\end{equation}
In table \ref{t:fermionic_gauging_q} we summarize the spectra of the untwisted and twisted sectors of the theories $T$ and $T \times q$ including the corresponding action of $g$ or $\tilde{g}$, respectively.
\begin{table}[h!]
    \centering
    \renewcommand{\arraystretch}{1.7}
    \setlength{\tabcolsep}{6pt}
    \small


    \begin{tabular}{|c|c|c|}
        \hline
        \multicolumn{3}{|c|}{\textbf{$T$}} \\
        \hline
        $(-1)^F$ & \textbf{NS} & \textbf{R} \\
        \hline
        $+$ & $\gbox{S_+}\oplus\ybox{S_-}$
            & $\gbox{T_+}\oplus\ybox{T_-}$ \\
        \hline
        $-$ & $\gbox{V_+}\oplus\ybox{V_-}$
            & $\gbox{U_+}\oplus\ybox{U_-}$ \\
        \hline
    \end{tabular}
    \hspace{0.6cm}
    \begin{tabular}{|c|c|c|}
        \hline
        \multicolumn{3}{|c|}{\textbf{$T\times q$}} \\
        \hline
        $(-1)^{\widetilde{F}}$ & \textbf{NS} & \textbf{R} \\
        \hline
        $+$ & $\gbox{\widetilde{S}_+}\oplus
               \ybox{\widetilde{S}_-}$
            & $\ybox{\widetilde{T}_+}\oplus
               \gbox{\widetilde{T}_-}$ \\
        \hline
        $-$ & $\gbox{\widetilde{V}_+}\oplus
               \ybox{\widetilde{V}_-}$
            & $\ybox{\widetilde{U}_+}\oplus
               \gbox{\widetilde{U}_-}$ \\
        \hline
    \end{tabular}

    \par\vspace{0.6cm}


    \begin{tabular}{|c|c|c|}
        \hline
        \multicolumn{3}{|c|}{\textbf{$g$-twisted}} \\
        \hline
        $(-1)^F$ & \textbf{NS} & \textbf{R} \\
        \hline
        $+$ & $\gbox{S_+^{g\text{-}tw}}\oplus
               \ybox{S_-^{g\text{-}tw}}$
            & $\gbox{T_+^{g\text{-}tw}}\oplus
               \ybox{T_-^{g\text{-}tw}}$ \\
        \hline
        $-$ & $\gbox{V_+^{g\text{-}tw}}\oplus
               \ybox{V_-^{g\text{-}tw}}$
            & $\gbox{U_+^{g\text{-}tw}}\oplus
               \ybox{U_-^{g\text{-}tw}}$ \\
        \hline
    \end{tabular}
    \hspace{0.6cm}
    \begin{tabular}{|c|c|c|}
        \hline
        \multicolumn{3}{|c|}{\textbf{$\widetilde{g}$-twisted}} \\
        \hline
        $(-1)^{\widetilde{F}}$ & \textbf{NS} & \textbf{R} \\
        \hline
        $+$ & $\ybox{\widetilde{V}_+^{g\text{-}tw}}\oplus
               \gbox{\widetilde{V}_-^{g\text{-}tw}}$
            & $\gbox{\widetilde{U}_+^{g\text{-}tw}}\oplus
               \ybox{\widetilde{U}_-^{g\text{-}tw}}$ \\
        \hline
        $-$ & $\ybox{\widetilde{S}_+^{g\text{-}tw}}\oplus
               \gbox{\widetilde{S}_-^{g\text{-}tw}}$
            & $\gbox{\widetilde{T}_+^{g\text{-}tw}}\oplus
               \ybox{\widetilde{T}_-^{g\text{-}tw}}$ \\
        \hline
    \end{tabular}

    \caption{Spectra of the untwisted and twisted sectors of the two theories $T$ and $T \times q$, organized into the NS and R sectors and graded by fermion parity. The fermion-parity operator of $T \times q$ is denoted by $(-1)^{\tilde{F}}$ to distinguish it from that of $T$, as it receives contributions from the fermion parities of both $T$ and $q$. The subscripts $\pm$ denote the eigenvalues of the symmetry $g$ in the untwisted and $g$-twisted sectors of $T$, and of the symmetry $\tilde{g}$ in the untwisted and $\tilde{g}$-twisted sectors of $T \times q$, respectively. The tilde notation, e.g. $\tilde{S}=S \times q$, is used to identify the states of $T \times q$ originating from the corresponding set of states of $T$. States labelled by the same letter and color originate from the same set of states of $T$. }
    \label{t:fermionic_gauging_q}
\end{table}

The two gauging procedures lead to two (in general) distinct fermionic theories $T/\Z_2$ and $(T \times q)/\Z_2^{diag}$. The partition functions of the latter, for all possible choices of spin structure, can be computed using the same formula \eqref{e:partition_function_fermionization} introduced above for the fermionization of bosonic theories, with the only difference that the partition functions of the parent theory $T$ now explicitly depend on the spin structure $\rho$.

Let us apply this mechanism taking $T$ to be one of the heterotic non-supersymmetric theories, which internal sector is a holomorphic fermionic theory at central charge $c_L=16$. In particular let us consider $T$ to be the $SO(32)$ non-supersymmetric theory which internal sector is the theory $32 \psi$ which can be described as a VOA based on the lattice $D_{16}^{+}$. Let $\Z_2= \langle \hat{4} \rangle$ to be the symmetry of $32 \psi$ acting trivially on the Cartan currents and by multiplication by a $U(1)$ phase of the form $e^{2 \pi i x \cdot k}$ on the vertex operators $\mathcal{V}_k$ with momenta $k$ taking values on the lattice $D^{+}_{16}$. The shift vector $x$ is given by:
\begin{equation}
    x \, = \, \frac{1}{2} \left( 1,1,1,1,0,0,0,0,0,0,0,0,0,0,0,0\right)\,.
\end{equation}
The preserved subalgebra is isomorphic to
\begin{equation}
    so(8)_1 \oplus so(24)_1 \subset so(32)_1 \, . 
\end{equation}
The symmetry $\widetilde{\Z}_2$ acting on the theory $32 \psi \times q$ is generated by the element $\tilde{g}=gs \equiv - \hat{4}'$\footnote{We are using the notation of \cite{Altavista:2026aaa} to indicate the $\Z_2$ symmetries of the fermionic theories.}, where $s$ is the symmetry acting trivially on the NS sector and by a sign minus on the R sector. The spectra of the untwisted and twisted sectors of the theories $32 \psi$ and $32 \psi \times q$, including the corresponding action of $\hat{4}$ and $- \hat{4}'$, respectively, are summarized in table \ref{t:32psi:_gauging_fermionization}.

\begin{table}[h!]
    \centering
    \renewcommand{\arraystretch}{1.4}
    \setlength{\tabcolsep}{4pt}
    \small


    \resizebox{\textwidth}{!}{%
    \begin{tabular}{|c|c|c|}
        \hline
        \multicolumn{3}{|c|}{\textbf{$32 \psi$}} \\
        \hline
        $(-1)^F$ & \textbf{NS} & \textbf{R} \\
        \hline
        $+$ & $\gbox{(0,0)_+}\oplus\ybox{(v,v)_-}$
            & $\gbox{(s,c)_+}\oplus\ybox{(c,s)_-}$ \\
        \hline
        $-$ & $\gbox{(0,v)_+}\oplus\ybox{(v,0)_-}$
            & $\gbox{(s,s)_+}\oplus\ybox{(c,c)_-}$ \\
        \hline
    \end{tabular}
    \hspace{0.3cm}
    \begin{tabular}{|c|c|c|}
        \hline
        \multicolumn{3}{|c|}{\textbf{$32 \psi \times q$}} \\
        \hline
        $(-1)^{\widetilde{F}}$ & \textbf{NS} & \textbf{R} \\
        \hline
        $+$ & $\gbox{(0,0)_+}\oplus
               \ybox{(v,v)_-}$
            & $\ybox{(c,s)_+}\oplus
               \gbox{(s,c)_-}$ \\
        \hline
        $-$ & $\gbox{(0,v)_+}\oplus
               \ybox{(v,0)_-}$
            & $\ybox{(c,c)_+}\oplus
               \gbox{(s,s)_-}$ \\
        \hline
    \end{tabular}%
    }

    \par\vspace{0.3cm}


    \resizebox{\textwidth}{!}{%
    \begin{tabular}{|c|c|c|}
        \hline
        \multicolumn{3}{|c|}{\textbf{$\hat{4}$-twisted}} \\
        \hline
        $(-1)^F$ & \textbf{NS} & \textbf{R} \\
        \hline
        $+$ & $\gbox{(c,v)_+}\oplus
               \ybox{(s,0)_-}$
            & $\gbox{(v,s)_+}\oplus
               \ybox{(0,c)_-}$ \\
        \hline
        $-$ & $\gbox{(c,0)_+}\oplus
               \ybox{(s,v)_-}$
            & $\gbox{(v,c)_+}\oplus
               \ybox{(0,s)_-}$ \\
        \hline
    \end{tabular}
    \hspace{0.3cm}
    \begin{tabular}{|c|c|c|}
        \hline
        \multicolumn{3}{|c|}{\textbf{$-\hat{4}'$-twisted}} \\
        \hline
        $(-1)^{\widetilde{F}}$ & \textbf{NS} & \textbf{R} \\
        \hline
        $+$ & $\ybox{(s,v)_+}\oplus
               \gbox{(c,0)_-}$
            & $\gbox{(v,c)_+}\oplus
               \ybox{(0,s)_-}$ \\
        \hline
        $-$ & $\ybox{(s,0)_+}\oplus
               \gbox{(c,v)_-}$
            & $\gbox{(v,s)_+}\oplus
               \ybox{(0,c)_-}$ \\
        \hline
    \end{tabular}%
    }

    \caption{Spectra of the untwisted and twisted sectors 
    of the two theories $32 \psi$ and $32 \psi \times q$, decomposed with respect to the preserved algebra $so(8)_1 \oplus so(24)_1$. The subscripts $\pm$ denote the eigenvalues of the symmetry $\hat{4}$, respectively $- \hat{4}'$, on the theories $32 \psi$ and $32\psi \times q$ and on their corresponding twisted sectors.}
    \label{t:32psi:_gauging_fermionization}
\end{table}

Projecting onto the invariant states, the spectra of the two resulting theories are summarized in table \ref{t:32psi/Z2}. Up to the triality automorphism exchanging the representations $c_{\mathbf{8}} \leftrightarrow v_{\mathbf{8}}$ on the first $so(8)_1$, the theory $32 \psi/ \Z_2$ is isomorphic to the theory $32 \psi$: 
\begin{equation}
    32 \psi/ \Z_2 \, \simeq \, 32 \psi \, .
\end{equation}
In a similar way, the theory $(32 \psi \times q )/ \Z_2^{diag}$ is still isomorphic to $32 \psi$ up to the triality automorphism exchanging the representations $s_{\mathbf{8}} \leftrightarrow v_{\mathbf{8}}$ on the first $so(8)_1$:
\begin{equation}
    (32 \psi \times q )/ \Z_2^{diag} \, \simeq \, 32 \psi \, .
\end{equation}
\begin{table}[h!]
    \centering
    \renewcommand{\arraystretch}{1.2}
    \setlength{\tabcolsep}{4pt}
    \small

    \resizebox{\textwidth}{!}{%
    \begin{tabular}{|c|c|c|}
        \hline
        \rowcolor{pink!30}
        \multicolumn{3}{|c|}{\textbf{$32 \psi / \Z_2$}}\\
        \hline
        $(-1)^F$ & NS & R \\ \hline
        +1 & $(0,0) \oplus (c,v)$ 
           & $(s,c) \oplus (v,s)$ \\ \hline
        -1 & $(c,0) \oplus (0,v)$ 
           & $(s,s) \oplus (v,c)$ \\ \hline
    \end{tabular}
    \hspace{0.5cm}
    \begin{tabular}{|c|c|c|}
        \hline
        \rowcolor{pink!30}
        \multicolumn{3}{|c|}{\textbf{$(32 \psi \times q)/ \Z_2^{diag}$}}\\
        \hline
        $(-1)^F$ & NS & R \\ \hline
        +1 & $(0,0) \oplus (s,v)$ 
           & $(c,s) \oplus (v,c)$ \\ \hline
        -1 & $(s,0) \oplus (0,v)$ 
           & $(c,c) \oplus (v,s)$ \\ \hline
    \end{tabular}%
    }

    \caption{Spectra of the fermionic theories $32 \psi / \Z_2$ and $(32 \psi \times q)/\Z_2^{diag}$ decomposed   with respect to the preserved subalgebra   $so(8)_1 \oplus so(24)_1$.}
    \label{t:32psi/Z2}
\end{table}

Coupling these internal fermionic theories to the left- and right-moving sectors describing the ten non-compact dimensions of the heterotic string, and implementing the GSO projection using the partition functions one obtains the full partition function of the non-supersymmetric $SO(32)$ heterotic theory. The set of theories $SO(32) - SO(32) - SO(32) $ linked with the construction described above provides an example of a triple junction as described in Section \ref{sec:junctions-10d}.

\subsubsection{Further example: The triple $SO(24)\times SO(8)$ junction and the obstruction to Tachyon condensation}
\label{app:triple-junction-so24so8}

Let us consider a further example of the general construction, in this case reproducing a triple junction of the 10d $SO(24) \times SO(8)$ theory. The construction is analogous to the triple junction of 10d $SO(32)$ theories in the previous section. Let us however emphasize that the same procedure is general and can be applied to the construction not only of this and other triple junctions, but also of defect junctions involving different branch and host theories. 

The internal sector of the non-supersymmetric $SO(24)\times SO(8)$ heterotic theory is obtained in \cite{BoyleSmith:2023xkd} by fermionizing the bosonic theory $V^{D^+_{16}}$ with respect to a $\Z_2$ symmetry in the conjugacy class $\left[ \langle 4 \rangle \right]$. The subalgebra of the original current algebra $so(32)_1$ preserved by this class of symmetries is isomorphic to $so(24)_1 \oplus so(8)_1$. Since no further currents arise from the twisted sectors, this is also the full current algebra of the daughter theory $\overline{(D_{12})}_1 \times 8 \psi$, which spectrum can be expressed in terms of irreducible modules of that algebra, as shown in Table \ref{t:spectrum_D12x8psi}. 
\begin{table}[h!]
    \centering
    \renewcommand{\arraystretch}{1.2}
    \setlength{\tabcolsep}{4pt}
    \begin{tabular}{|c|c|c|}
\hline
\multicolumn{3}{|c|}{\textbf{Theory $\overline{(D_{12})}_1 \times 8 \psi$} }\\
\hline
$(-1)^F$ & NS & R \\ \hline
+1 & $(0,0) \oplus (s,s)$ & $(v,v) \oplus (c,c)$   \\ \hline
-1 & $(s,0) \oplus (0,s)$ &  $(c,v) \oplus (v,c)$ \\ \hline
\end{tabular}
    \caption{Spectrum of the internal sector of the non-supersymmetric $SO(24) \times SO(8)$ heterotic theory decomposed in terms of irreducible modules of the affine algebra $so(24)_1 \oplus so(8)_1$.}
    \label{t:spectrum_D12x8psi}
\end{table}

We can now consider the $\Z_2$ symmetries of this fermionic theory arising from the lifts of the bosonic $\Z_2$ symmetry generated by the element denoted by $\langle 0_1 \rangle$ in \cite{BoyleSmith:2023xkd}. These lifts correspond to the elements $\pm \hat{h}_1$ and $\pm \hat{h}'_1$ in the notation of \cite{Altavista:2026aaa}. In particular, following the construction described in the previous subsection, we can use the two lifts $\hat{h}_1$ and $-\hat{h}'_1$ to construct the theories $\left( \overline{(D_{12})}_1 \times 8 \psi \right) / \Z_2$ and $\left( \overline{(D_{12})}_1 \times 8 \psi \times q \right)/ \Z_2^{diag}$, respectively. These lifts act trivially on the Cartan currents and by multiplication by a $U(1)$ phase $e^{2 \pi i x \cdot k}$ on the vertex operators of momentum $k$. In particular, the symmetries generated by $\hat{h}_1$ and $-\hat{h}'_1$ preserve the entire current algebra $so(24)_1 \oplus so(8)_1$ and are associated with shift vectors $x$ belonging to the conjugacy classes $(0,v)$ and $(0,c)$ of the corresponding weight lattice, respectively. Using these vectors, we can determine the spectra of the untwisted and twisted sectors of $\overline{(D_{12})}_1 \times 8 \psi$ and $\left(\overline{(D_{12})}_1 \times 8 \psi\right) \times q$, together with the corresponding actions of $\hat{h}_1$ and $-\hat{h}'_1$, respectively. The results are summarized in Table \ref{t:D12x8psi:_gauging_fermionization}. 
\begin{table}[h!]
    \centering
    \renewcommand{\arraystretch}{1.4}
    \setlength{\tabcolsep}{4pt}
    \small


    \resizebox{\textwidth}{!}{%
    \begin{tabular}{|c|c|c|}
        \hline
        \multicolumn{3}{|c|}{\textbf{$\overline{(D_{12})}_1 \times 8 \psi $}} \\
        \hline
        $(-1)^F$ & \textbf{NS} & \textbf{R} \\
        \hline
        $+$ & $\gbox{(0,0)_+}\oplus\ybox{(s,s)_-}$
            & $\gbox{(v,v)_+}\oplus\ybox{(c,c)_-}$ \\
        \hline
        $-$ & $\gbox{(s,0)_+}\oplus\ybox{(0,s)_-}$
            & $\gbox{(c,v)_+}\oplus\ybox{(v,c)_-}$ \\
        \hline
    \end{tabular}
    \hspace{0.3cm}
    \begin{tabular}{|c|c|c|}
        \hline
        \multicolumn{3}{|c|}{\textbf{$\overline{(D_{12})}_1 \times 8 \psi  \times q$}} \\
        \hline
        $(-1)^{\widetilde{F}}$ & \textbf{NS} & \textbf{R} \\
        \hline
        $+$ & $\gbox{(0,0)_+}\oplus
               \ybox{(s,s)_-}$
            & $\ybox{(c,c)_+}\oplus
               \gbox{(v,v)_-}$ \\
        \hline
        $-$ & $\gbox{(s,0)_+}\oplus
               \ybox{(0,s)_-}$
            & $\ybox{(v,c)_+}\oplus
               \gbox{(c,v)_-}$ \\
        \hline
    \end{tabular}%
    }

    \par\vspace{0.3cm}


    \resizebox{\textwidth}{!}{%
    \begin{tabular}{|c|c|c|}
        \hline
        \multicolumn{3}{|c|}{\textbf{$\hat{h}_1$-twisted}} \\
        \hline
        $(-1)^F$ & \textbf{NS} & \textbf{R} \\
        \hline
        $+$ & $\gbox{(0,v)_-}\oplus
               \ybox{(s,c)_+}$
            & $\gbox{(v,0)_-}\oplus
               \ybox{(c,s)_+}$ \\
        \hline
        $-$ & $\gbox{(s,v)_-}\oplus
               \ybox{(0,c)_+}$
            & $\gbox{(c,0)_-}\oplus
               \ybox{(v,s)_+}$ \\
        \hline
    \end{tabular}
    \hspace{0.3cm}
    \begin{tabular}{|c|c|c|}
        \hline
        \multicolumn{3}{|c|}{\textbf{$-\hat{h}'_1$-twisted}} \\
        \hline
        $(-1)^{\widetilde{F}}$ & \textbf{NS} & \textbf{R} \\
        \hline
        $+$ & $\ybox{(0,c)_-}\oplus
               \gbox{(s,v)_+}$
            & $\gbox{(c,0)_-}\oplus
               \ybox{(v,s)_+}$ \\
        \hline
        $-$ & $\ybox{(s,c)_-}\oplus
               \gbox{(0,v)_+}$
            & $\gbox{(v,0)_-}\oplus
               \ybox{(c,s)_+}$ \\
        \hline
    \end{tabular}%
    }

    \caption{Spectra of the untwisted and twisted sectors 
    of the two theories $\overline{(D_{12})}_1 \times 8 \psi $ and $\overline{(D_{12})}_1 \times 8 \psi  \times q$, decomposed with respect to the preserved algebra $so(24)_1 \oplus so(8)_1$. The subscripts $\pm$ denote the eigenvalues of the symmetry $\hat{h}_1$, respectively $- \hat{h}'$, on the theories $\overline{(D_{12})}_1 \times 8 \psi $ and $\overline{(D_{12})}_1 \times 8 \psi  \times q$ and on their corresponding twisted sectors.}
    \label{t:D12x8psi:_gauging_fermionization}
\end{table}

Upon implementing the orbifold projection in both theories, the surviving modules are reorganized into the NS and R sectors, as summarized in Table \ref{t:D12x8psi/Z2}.
\begin{table}[h!]
    \centering
    \renewcommand{\arraystretch}{1.2}
    \setlength{\tabcolsep}{4pt}
    \small

    \resizebox{\textwidth}{!}{%
    \begin{tabular}{|c|c|c|}
        \hline
        \rowcolor{pink!30}
        \multicolumn{3}{|c|}{\textbf{$\left( \overline{(D_{12})}_1 \times 8 \psi\right) / \Z_2$}}\\
        \hline
        $(-1)^F$ & NS & R \\ \hline
        +1 & $(0,0) \oplus (s,c)$ 
           & $(v,v) \oplus (c,s)$ \\ \hline
        -1 & $(s,0) \oplus (0,c)$ 
           & $(c,v) \oplus (v,s)$ \\ \hline
    \end{tabular}
    \hspace{0.5cm}
    \begin{tabular}{|c|c|c|}
        \hline
        \rowcolor{pink!30}
        \multicolumn{3}{|c|}{\textbf{$\left( \overline{(D_{12})}_1 \times 8 \psi \times q \right)/ \Z_2^{diag}$}}\\
        \hline
        $(-1)^F$ & NS & R \\ \hline
        +1 & $(0,0) \oplus (s,v)$ 
           & $(c,c) \oplus (v,s)$ \\ \hline
        -1 & $(s,0) \oplus (0,v)$ 
           & $(v,c) \oplus (c,s)$ \\ \hline
    \end{tabular}%
    }

    \caption{Spectra of the fermionic theories $32 \psi / \Z_2$ and $(32 \psi \times q)/\Z_2^{diag}$ decomposed   with respect to the preserved subalgebra   $so(24)_1 \oplus so(8)_1$.}
    \label{t:D12x8psi/Z2}
\end{table}

Up to the outer automorphism of $so(8)$ exchanging the two spinorial representations $s_{\mathbf{8}} \leftrightarrow c_{\mathbf{8}}$, the orbifold construction realizes a self-duality:
\begin{equation}
    \left( \overline{(D_{12})}_1 \times 8 \psi\right) / \Z_2 \, \simeq \overline{(D_{12})}_1 \times 8 \psi \, .
\end{equation}
Similarly, the theory $\left( \overline{(D_{12})}_1 \times 8 \psi \times q \right) / \Z_2^{diag}$ reproduces the spectrum of $\left( \overline{(D_{12})}_1 \times 8 \psi\right)$ up to the triality automorphism of $so(8)$ exchanging the representations $v_{\mathbf{8}} \leftrightarrow s_{\mathbf{8}}$:
\begin{equation}
    \left( \overline{(D_{12})}_1 \times 8 \psi \times q \right) / \Z_2^{diag} \, \simeq \overline{(D_{12})}_1 \times 8 \psi \, .
\end{equation}
As in the previous example, by coupling these internal fermionic theories to the left- and right-moving sectors associated with the ten non-compact spacetime dimensions of the heterotic string and implementing the GSO projection, one obtains the full partition function of the non-supersymmetric $SO(24) \times SO(8)$ heterotic theory. The resulting configuration of three copies of the $SO(24) \times SO(8)$ heterotic theory, connected through the orbifolding and fermionization constructions, provides a second example of a triple junction of the type described in Section \ref{sec:junctions-10d}.

\begin{figure}[h!]
    \centering
    \includegraphics[width=0.7\linewidth]{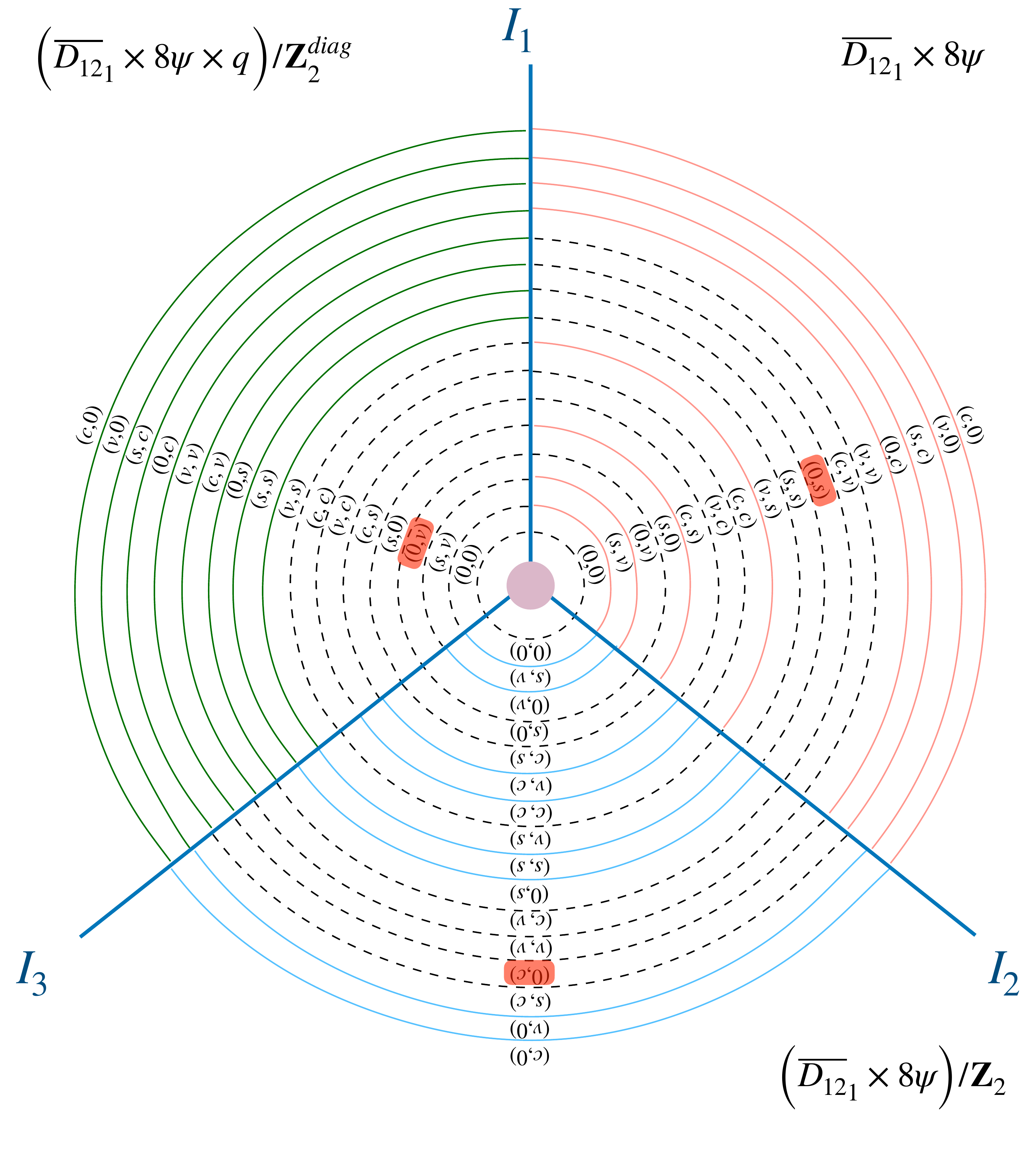}
    \caption{Operator content of the three internal fermionic theories involved in the triple $SO(24)\times SO(8)$ junction. The blue radial lines represent three topological  gauging/fermionization interfaces meeting at the topological junction. The dashed black and solid colored arcs distinguish the untwisted and twisted modules, respectively. Here, the representations are ordered with respect to the current algebra $so(24)_1\oplus so(8)_1$. The modules containing the eight tachyonic states in each branch are highlighted in red. Notice that each tachyonic module belongs to the untwisted sector of only one of the three theories and to twisted sectors in the remaining two.}
    \label{fig:triple-junction-so24so8-tachyons}
\end{figure}

An interesting feature of the triple $SO(24)\times SO(8)$ junction constructed above concerns the possibility of triggering closed tachyon condensation simultaneously in the three branches. Although the three internal fermionic
theories are isomorphic up to triality automorphisms of $so(8)$, the corresponding tachyonic states transform in different irreducible representations of the common current algebra $so(24)_1\oplus so(8)_1$. In particular, as can be seen from Tables \ref{t:spectrum_D12x8psi} and \ref{t:D12x8psi/Z2}, the eight tachyonic states in the three branches are associated with the ground states of the modules $(0,s)$, $(0,c)$ and $(0,v)$, all of conformal weight $h=1/2$, in the theories $\overline{(D_{12})}_1 \times 8 \psi$, $\left( \overline{(D_{12})}_1 \times 8 \psi \right)/ \Z_2$ and $\left( \overline{(D_{12})}_1 \times 8 \psi \times q \right)/ \Z_2^{diag}$, respectively. This means that the operators associated with tachyonic states in one branch belong to twisted sectors in the description of the other two theories. \\
From the perspective of the topological interfaces underlying the construction of the junction, a local tachyonic operator in one branch is mapped to a twisted operator attached to a non-trivial $\Z_2$ TDL in the other two branches. In other words, this means that the tachyonic operators of the three theories cannot be identified one to the other as ordinary local operators across the interfaces. In particular, the common untwisted NS spectrum of the three theories, expressed in terms of irreducible modules of the preserved current algebra, consists of $(0,0) \oplus (s,0)$. In Figure \ref{fig:triple-junction-so24so8-tachyons} we represent the untwisted and twisted modules of the three internal fermionic theories around thetopological junction $j$. None of these modules contains states of conformal weight $1/2$. Therefore, there is no common local internal operator that can implement a non-trivial tachyonic deformation of the worldsheet superpotential compatible with the three topological interfaces. \\
Equivalently, the tachyonic operators in the original theory are charged under the $\Z_2$ symmetries involved in the construction of the daughter theories, whereas the tachyonic operators of the daughter theories arise from the corresponding twisted sectors and are charged under the dual quantum symmetries. Hence, assuming that the remaining worldsheet fields transform trivially under these symmetries, it is not possible to construct a common non-trivial tachyonic deformation preserving the symmetries underlying the construction of the junction.
This provides an obstruction to simultaneous closed tachyon condensation in the three branches while preserving the topological structure of the junction. Notice that, although each of the three heterotic theories individually admits tachyonic deformations, the compatibility conditions imposed by the topological interfaces obstruct a common tachyon condensation process.

\section{The $\Z_2\times\Z_2$ orbifold construction}
\label{app:z2z2}

In this Appendix we include for completeness the construction of junctions of 10d heterotic theories using the original $\Z_2\times\Z_2$ orbifold in \cite{Altavista:2026edv}. The examples include the junction of three 10d $E_8\times SO(16)$ heterotics, already discussed in \cite{Altavista:2026edv}, as well as other examples. They hence provide an alternative realization of some of the junctions in Section \ref{sec:junctions-10d}.

We note that, in contrast with \cite{Altavista:2026edv}, in the constructions below we do not consider the extra coordinates as describing actual supercritical extra dimensions. Instead, we align the discussion to the main text and regard the extra fields simply as an extra sector whose parameters we can tune to move up and down the 2d RG flow to produce the junction branching. Therefore we will not include any lightlike prefactor in our superpotential terms.

\subsection{The junction sector}
\label{sec:junction-sector}

Let us now describe a 2d sector responsible for the appearance of the junctions, following \cite{Altavista:2026edv}. We consider a 2d $(0,1)$ theory with 3 real scalars $X$, $Y$ and $Z$, their right-moving fermions superpartners $\psi_X$, $\psi_Y$, $\psi_Z$, and 3 left-moving fermions $\lambda_X$, $\lambda_Y$ and $\lambda_Z$. For the construction of junctions of 10d heterotics, this sector is complemented with the worldsheet fields for the spacetime coordinates along the 9d directions of the junction, their right-moving fermion partners, and 31 left-moving fermions $\lambda_a$.

We consider a $(0,1)$ superpotential of the form
\beqa
W=\lambda_X YZ+\lambda_Y ZX+\lambda_Z XY
\label{xyz-supo}
\eeqa
This leads to the scalar potential 
\beqa
V=(YZ)^2+(ZX)^2+(XY)^2
\eeqa
whose vacua are the $X$-branch ($X\neq 0$, $Y=Z=0$), the $Y$-branch ($Y\neq 0$, $Z=X=0$) and the $Z$-branch ($Z\neq 0$, $X=Y=0$). The fermions terms are
\beqa
{\cal L}_{ferm}=\lambda_X (Y\psi_Z+Z\psi_Y)+\lambda_Y (Z\psi_X+X\psi_Z)+\lambda_Z (X \psi_Y+Y \psi_X)
\label{fermion-lagrangian-z2z2}
\eeqa
Finally, we are going to gauge a $\Z_2\times \Z_2$ symmetry, with elements $\Theta_X=g_XR_YR_Z$, $\Theta_Y=g_YR_ZR_X $, $\Theta_Z=g_ZR_XR_Y $, where $R_X$ flips the sign of $X$, $\psi_X$ and $\lambda_X$ (and similary for $R_Y$ and $R_Z$), and $g_X$, $g_Y$, $g_Z$ are anomaly free $\Z_2$ actions on the extra left-moving fermions $\lambda_a$, with $g_Z=g_Xg_Y$. We mostly focus on fermionic actions on 16-plets of the $\lambda_a$'s. Note that the superpotential (\ref{xyz-supo}) is invariant under the $\Z_2\times \Z_2$ symmetry.

The dynamics in $X$, $Y$, $Z$ reduces to a junction of three branches (which we can take to be those with positive $X$, $Y$ and $Z$ axes respectively, because the orbifold relates them to the negative axes), such that the theory on the $X$-branch experiences only the $\Z_2$ under which it is invariant, i.e. $\Theta_X$ (and similarly for $Y$ and $Z$). Since the fields $Y,Z,\lambda_Y,\lambda_Z$ are massive in the $X$-branch, the resulting theory is the 10d  heterotic obtained by the $\Z_2$ gauging generated by $g_X$ on the corresponding subset of the 31 fermions $\lambda_a$. Since $\lambda_X$ is untouched by the $\Z_2$, the theory on this branch is necessarily a tachyonic heterotic. A similar picture holds for the theories on the $Y$ and $Z$ branches, which experience the projection by the $\Z_2$'s generated by $g_Y$ and $g_Z$, respectively. This setup allows for the construction of several junctions, which we consider next.

\subsection{Junctions of 10d theories from the $\Z_2\times \Z_2$ orbifold}
\label{sec:junctions-z2z2}

The above construction allows to build several possible junctions, by simply using different anomaly free $\Z_2\times\Z_2$ actions (with elements $g_X, g_Y,g_Z$) on the 31 fermions $\lambda_a$. We now present some possibilities, based on the $\Z_2$ introduced in section \ref{sec:nonsusy-10d-heterotics}:

\begin{itemize}

\item (a) Choosing $g_X=g_Y=g_Z=1$, i.e. acting trivially on the 31 left-moving fermions $\lambda_a$, we obtain a junction of three 10d non-supersymmetric $SO(32)$ theories. This is one of the junctions built in section \ref{sec:triple-junctions-tachyonic}

\item (b) Choosing e.g. $g_X=1$, and $g_Y=g_Z$ acting as a sign flip on the first 16 fermions $\lambda_1,\ldots, \lambda_{16}$, we obtain a junction of one 10d non-supersymmetric $SO(32)$ and two 10d $E_8\times SO(16)$ theories. This is one of the junctions built in section \ref{sec:tntn1-defect-junctions} (see table \ref{table:junctions-10d}) using the alternative $\Z_2$-based realization.

\item (c) We can also choose $g_X$ to act on 16 fermions $\lambda_1,\ldots,\lambda_{16}$ and $g_Y$ act on a different set of 16 fermions $\lambda_1,\ldots,\lambda_8$ and $\lambda_{17},\ldots,\lambda_{24}$, so that their product $g_Z=g_Xg_Y$ also acts on 16 fermions, namely $\lambda_9,\ldots \lambda_{24}$. These actions are essentially the restriction to the first 31 entries of $\omega_1$, $\omega_2$ and $\omega_1\omega_2$ in table \ref{table:signs}. This results in the junction of three $E_8\times SO(16)$ heterotics built in \cite{Altavista:2026edv}, also in section \ref{sec:triple-junctions-tachyonic} in the alternative $\Z_2$-based realization.

\end{itemize}

These possibilities can be used to generate further junctions, by gauging additional $\Z_2$ symmetries acting in an anomaly-free way on the 31 fermions. In short, descendants of the above cases (a), (c)  correspond to junctions of three 10d tachyonic theories of the same kind, whereas the possibility (b) produces junctions of one 10d tachyonic heterotic ${\cal T}_r$ and two 10d tachyonic heterotics ${\cal T}_{r+1}$. Let us spell this out in more detail.

Consider starting with the junction of the kind (a), namely of three $SO(32)$ theories. Recall that the current algebra fermions in each branch are given by the 31 common left-moving fermions, plus the fermions $\lambda_X$, $\lambda_Y$ or $\lambda_Z$ in the corresponding branches. Since the latter enter non-trivially in the interactions (\ref{fermion-lagrangian-z2z2}), we can only gauge fermionic $\Z_2$'s which leave them invariant. For instance, we can gauge the $(\Z_2)^r$ generated by $\omega_1,\ldots,\omega_r$ in table \ref{table:signs} (with the understanding that we only look at the first 31 entries in that table), for $r=0,\ldots, 5$. Hence, we get triple junctions of three 10d ${\cal T}_r$ tachyonic heterotics of the same kind, namely of three $SO(32)$ theories, or three $E_8\times SO(16)$ heterotics, or three $SO(24)\times SO(8)$ theories, or three $[E_7\times SU(2)]^2$ heterotics, or three $U(16)$ theories, or three $(E_8)_2$ heterotics. These correspond to those constructed in section \ref{sec:triple-junctions-tachyonic}, see the diagonal checkmarks in the middle block of table \ref{table:junctions-10d}, in a different realization.

Consider instead starting with the junction of the kind (b), namely one $SO(32)$ theory and two $E_8\times SO(16)$ theories. Following the same logic as above, we can add extra fermionic $(\Z_2)^r$ gaugings generated by (the restriction to the first 31 entries of) $\omega_2,\ldots,\omega_r$ in table \ref{table:signs} (because the role of $\omega_1$ is played by one of the $\Z_2$'s used to build the junction), with $r=0,\ldots, 5$. We get junctions of one ${\cal{T}}_r$ theory and two ${\cal{T}}_{r+1}$ theories. Namely, a junction of one $SO(32)$ and two $E_8\times SO(16)$ theories; one $E_8\times SO(16)$ and two $SO(24)\times SO(8)$ theories; one $SO(24)\times SO(8)$ and two $[E_7\times SU(2)]^2$ theories; one $[E_7\times SU(2)]^2$ and two $U(16)$ theories; and one $U(16)$ and two $(E_8)_2$ theories. These are the defect junctions constructed in section \ref{sec:tntn1-defect-junctions}, see the entries below the diagonal in the middle block of table \ref{table:junctions-10d}.

We finally note that the junction of the kind (c) is essentially identical to starting with the junction of the kind (a) and gauging a fermionic $(\Z_2)^2$ generated by (the restriction to the first 31 entries of) $\omega_1$, $\omega_2$ in table \ref{table:signs}. Hence, even though this class is in principle different from class (a), it does not lead to new junctions. 

Clearly one could get even a larger set of junctions by using other $\Z_2$ symmetries, such as those in section \ref{sec:tntm-defect-junctions}. We leave this for the interested reader, and instead now turn to the discussion of tachyon condensation in the above two classes of junctions, and their interplay with junctions of subcritical heterotics, in the next section.

\subsection{Tachyon condensation}
\label{sec:junctions-z2z2-tachyon-condensation}

In this section we describe tachyon condensation in one or several branches of the previous junctions of 10d tachyonic heterotics. As in section \ref{sec:tachyon-condensation-junction} for the $\Z_2$-based construction, the motivation is again to reproduce the tachyon condensation in \cite{Kaidi:2020jla} (see the review section \ref{sec:tachyon-condensation}) to carve out junctions involving subcritical non-tachyonic heterotic branches. 

\subsubsection{Condensing tachyons in all branches}
\label{tachyons-z2z2-all}

Let us start by considering the condensation of tachyons in the same way in all the three branches of the 10d junction. This is easily done by the extra term in the superpotential 
\beqa
\Delta W\sim \sum_a \lambda_a X^a
\eeqa
where $a$ runs over a subset of the 31 left-moving fermions and $X^a$ are right-moving multiplets, not involved in the junction sector (i.e. neither $\lambda_X$, $\lambda_Y$, $\lambda_Z$, nor $X$, $Y$, $Z$, respectively), so as to ensure invariance under the interactions (\ref{fermion-lagrangian-z2z2}). We must also restrict the subset to those left-moving fermions invariant under the possible fermionic $\Z_2$'s, so that the above superpotential is also invariant under those. Note that this is equivalent to the fact that they are associated to tachyons of the three 10d heterotic theories in the three branches.

The above modification does not change the structure of the junction sector, and simply removes some of the coordinates in the three branches simultaneously, leading to a junction of subcritical heterotic theories. However, let us note the important point that the resulting subcritical theories are necessarily still tachyonic in all three branches. This is because on e.g. the $X$-branch, the subcritical theory contains a left-moving fermion $\lambda_X$ which is invariant under all the $\Z_2$ gauge symmetries, hence it leads to a tachyon (and similarly for the $Y$- and $Z$-branches, due to the fermions $\lambda_Y$ and $\lambda_Z$, respectively). This motivates us to explore other modifications of the superpotential which may be able to lift e.g. the fermion $\lambda_X$ on the $X$-branch, as we discuss in the next section.

\subsubsection{Tachyon condensation in one branch}

Let us consider a junction of three 10d tachyonic heterotic theories, and consider modifying the superpotential (\ref{xyz-supo}) by a term
\beqa
\Delta W=\lambda_X X U
\eeqa
for some direction $U$ in the initial 9d Poincaré invariant directions. This term is invariant under the elements $R_X,R_Y,R_Z$ in the $\Z_2\times\Z_2$ in the junction sector. It is also invariant under the possible additional fermionic $\Z_2$'s, because $\lambda_X$ is even under them, as emphasized in the previous section.

Since the new interaction involves fields in the junction sector, it is convenient to check the structure of the junction. The vacuum equations are
\beqa
YZ+XU=0\quad,\quad ZX=0\quad, \quad XY=0
\eeqa
From $ZX=0$, we must have either $Z=0$, $X\neq 0$ or $X=0$, $Z\neq 0$, or $X=Z=0$. If $Z=0$, $X\neq 0$, then, because of $XY=0$, we must have $Y=0$; and then, because $YZ+XU=0$, we must have $U=0$. This produces an $X$-branch with $X\neq 0$, with $Y=Z=U=0$. Namely the direction $U$ has disappeared on this branch, becoming massive with $\lambda_X$, as desired. On the other hand, if  $X=0$, $Z\neq 0$, then, because of $YZ+XU=0$, we must have $Y=0$, and this is compatible with $U\neq 0$. Hence, we obtain a $Z$-branch with $Z\neq 0$, with $X=Y=0$ but $U\neq 0$, namely the direction $U$ remains unlifted in the $Z$-branch. Finally, considering now $X=Z=0$, then we can have $Y\neq 0$ and $U\neq 0$. Hence we obtain a $Y$-branch with $Y\neq 0$ with $X=Z=0$, but $U\neq 0$, namely the direction $U$ remains unlifted in the $Z$-branch.

In short, we obtain a junction of two 10d heterotic theories in the $Y$- and $Z$-branches and one 9d heterotic on the $X$-branch, corresponding to the condensation of one tachyon on the former 10d theory on this branch. 

Let us now condense additional tachyons again only on the $X$-branch, while keeping the other branches 10d. This can be achieved by considering the $(0,1)$ superpotential
\beqa
W=\lambda_X(YZ+XU)+\lambda_Y ZX+\lambda_Z XY+\sum_a \lambda_a (X^2) X^a
\label{extra-tachyons-branches}
\eeqa
where $X^2$ denotes the square of $X$, $a$ runs over indices such that $\lambda_a$ are invariant under all $\Z_2$ fermionic actions, and $X^a$ denote some coordinates different from $X,Y,Z$, so they are not flipped by the orbifolds, and different from $U$ as well. Then the above superpotential is invariant under all the $\Z_2$ actions, in particular the additional two terms are invariant under the $\Z_2\times\Z_2$ of the junction sector, thanks to their linear and quadratic dependence on $X$, respectively. In the $X$-branch the fermion $\lambda_X$ is paired with $U$, and the $\lambda_a$ are paired with the $X^a$, so that they all get massive.  Let us check the vacuum equations:
\beqa
YZ+XU=0\quad ,\quad ZX=0\quad ,\quad XY=0\quad ,\quad (X^2) X^a=0
\eeqa
These are like in the previous example, with one last extra constraint removing the $X^a$ on the $X$-branch, but leaving them in the $Y$- and $Z$-branches. Therefore we get the $Y$- and $Z$-branches, in which $U$ and $X^a$ are arbitrary, and on the other hand the $X$-branch, in which $U=X^a=0$.
This means that we can get a junction of e.g. two 10d theories and one $(10-r)$-dimensional theory, where $r$ is only bounded by the number of tachyons of the theory initially on the $X$-branch. Alternatively, the $(10-r)$-dimensional theory on the $X$-branch is ending on a lower-dimensional defect of the 10d theories on the $Y$- and $Z$-branches.

It is clearly possible to combine the mechanism in this section with that in section \ref{tachyons-z2z2-all} to remove additional dimensions in the same way in the three branches, to obtain a junction of two $d$-dimensional theories and one $(d-r)$-dimensional theory. In fact, it is possible to condense a maximal number of dimensions on the $X$-branch, so that it ends up in one of the non-tachyonic subcritical heterotics. The theories on the $Y$- and $Z$-branches however still contain tachyons, because they still have the fermions $\lambda_Y$ and $\lambda_Z$, respectively, which are invariant under all the $\Z_2$'s. These defect junctions of one non-tachyonic subcritical heterotic ending on a $d$-dimensional tachyonic host are similar to those in section \ref{sec:defect-junction-subcritical-10dtachyonic}. Note however that they do not reproduce the junctions with 10d non-tachyonic hosts of sections \ref{sec:defect-junction-subcritical-10dsusy}, \ref{sec:defect-junction-subcritical-so16so16}.

We will now explore the possible removal of all the tachyons in multiple branches.

\subsubsection{Removing all tachyons on two branches}

Let us try to remove all tachyons in two of the branches, say the $X$- and $Z$-branches. The first step is to use the same strategy as in the previous section, to remove $\lambda_X$, $\lambda_Z$. For this, we consider the superpotential 
\beqa
W=\lambda_X(YZ+XU)+\lambda_Y ZX + \lambda_Z(XY+ZU)
\eeqa
This leads to the removal of the fermions $\lambda_X$ and $\lambda_Z$ along the $X$- and $Z$-branches, respectively, allowing for the removal of all tachyons and for the reduction to non-tachyonic subcritical heterotics on those two branches. Let us check the geometry of the resulting junction.  The vacuum equations are
\beqa
YZ+XU=0 \quad ,\quad ZX=0\quad ,\quad XY+ZU=0
\eeqa
From $ZX=0$, we have either $Z=0$, $X\neq 0$ or $X=0$, $Z\neq 0$, or $X=Z=0$. Consider first $Z=0$, $X\neq 0$; then, because of $XY+ZU=0$, we must have $Y=0$; then, because $YZ+XU=0$, we must have $U=0$. Hence we have an $X$-branch with $X\neq 0$, with $Y=Z=U=0$. Considering now $X=0$, $Z\neq 0$, we have that, because of $XY+ZU=0$, we must have $U=0$; then, because $YZ+XU=0$, we must have $Y=0$. Hence we have a $Z$-branch with $Z\neq 0$, with $X=Y=U=0$. Finally, if both $X=Z=0$, we can have $Y\neq 0$ and $U\neq 0$. Hence we obtain an $Y$-branch with $Y\neq 0$ with $X=Z=0$, but $U\neq 0$.

The resulting geometry is a 10d tachyonic heterotic on the $Y$-branch and two 9d subcritical heterotics on the $X$- and $Z$- branches. It is straightforward to condense further tachyons in the latter two branches, as in (\ref{extra-tachyons-branches}) to obtain a junction of one 10d tachyonic heterotic on the $Y$-branch and two $(10-r)$-dimensional subcritical heterotics on the $X$- and $Z$- branches. These subcritical heterotics can be non-tachyonic, since the problematic $\Z_2$-invariant fermions $\lambda_X$ and $\lambda_Z$ have been removed from the corresponding branches. Alternatively, we may combine this with homogeneous tachyon condensation in all three branches as in section \ref{tachyons-z2z2-all}, and reach a junction of two non-tachyonic heterotics on the $X$- and $Y$-branches and one $d$-dimensional tachyonic heterotic on the $Y$-branch.

The interpretation of this configuration is that the two non-tachyonic heterotics combine into a single theory in full spacetime, split by a codimension-1 domain wall given by the intersection of the higher-dimensional tachyonic heterotic with it. The latter theory, away from such intersection, simply terminates on an ETW configuration given by the tachyon condensation. Note that the configuration is compatible with the TMF classes of these theories, as the tacyhonic heterotic branch is trivial, while the (oppositely oriented) non-tachyonic branches cancel their possibly non-trivial TMF classes.

\subsubsection{Removing all tachyons? }
\label{sec:junctions-z2z2-tachyon-condensation-all}

We can now try to remove all the three fermions $\lambda_X$, $\lambda_Y$ and $\lambda_Z$ from their respective three branches, using the same strategy as in the previous sections. Let us consider the superpotential
\beqa
W=\lambda_X(YZ+XU)+\lambda_Y (ZX+YU) + \lambda_Z(XY+ZU)
\eeqa
Again the idea is that for non-zero $X$, $Y$ or $Z$, the couplings with $U$ make the fermions $\lambda_X$, $\lambda_Y$ or $\lambda_Z$ massive on the corresponding branch. 

However, there is a problem when we look carefully at the geometry of the junction. The vacuum equations are
\beqa
YZ+XU=0\quad ,\quad ZX+YU=0\quad ,\quad XY+ZU=0\,.
\eeqa
For $U=0$, we have the familiar $XY=YZ=ZX=0$ which lead to the familiar three $X$-, $Y$-, and $Z$-branches, in which all the 10d spacetime directions are dynamical except $U$. Therefore we recover a junction of 9d heterotics in which the problematic fermions are removed, so that these branches can be turned into non-tachyonic subcritical heterotics upon further tachyon condensation (either homogeneously, or independently for the different branches). 

However, the above equations also allow for non-trivial solutions with $U\neq 0$. In particular, of the form
\beqa
(X,Y,Z,U)= (-\lambda,\lambda,\lambda,\lambda), (\lambda,-\lambda,\lambda,\lambda), (\lambda,\lambda,-\lambda,\lambda), \;{\rm or}\;(-\lambda,-\lambda,-\lambda,\lambda)\quad ,\; \lambda\in\R\quad\quad
\eeqa
The four different choices are related by the $\Z_2\times\Z_2$ symmetries. Hence in the quotient we obtain just two new semi-infinite branches for $\lambda\geq 0$ or $\lambda\leq 0$, which end on the junction at $X=Y=Z=U=0$. Morally, even though the interactions remove the $U$ direction in all three branches, it survives as a pair of new branches ejected from the junction point.

One may expect that this is an accidental result of the specific interactions used, and hence hope that the problem can be solved by suitable modifications thereof. But it is easy to check that such modifications also fail to produce junctions of just three $X$-, $Y$- and $Z$-branches in which the corresponding fermions are massive. Actually, as explained in section \ref{sec:tmf-subcritical}, this difficulty is not an accident, but rather ultimately stems from the non-trivial TMF classes of the charged non-tachyonic subcritical heterotics.

Given the above, the only junctions of three non-tachyonic subcritical heterotics are those involving at least one of the uncharged ones. These are the 2d $SO(24)'$ or 2d $E_8\times SO(8)$ heterotics, i.e. those containing massless scalars, i.e. left-over tachyons which are massless in 2d. In this case, we can construct several junctions using the above techniques, including:

\begin{itemize}

\item Triple junction of 2d $SO(24)'$ theories (by overall tachyon condensation removing 8 dimensions in all three branches of the triple junction of 10d $SO(32)$ heterotics).

\item  Triple junction of 2d $E_8\times SO(8)$ theories (by overall tachyon condensation of the triple junction of 10d $E_8\times SO(16)$ heterotics).

\item Defect junction of a 2d $SO(24)'$ with a 2d $E_8\times SO(8)$ host (by overall tachyon condensation of the defect junction of a 10d $SO(32)$ ending on a $E_8\times SO(16)$ host).

\item Defect junction of a 2d $E_8\times SO(8)$ with a 2d $SO(24)$ host (by overall tachyon condensation of the defect junction of a 10d $E_8\times SO(16)$ ending on a $SO(24)\times SO(8)$ host).

\end{itemize}

These junctions have appeared in sections \ref{sec:subcritical-subcritical}, \ref{sec:triple-junction-subcritical} using the $\Z_2$-based construction.

\section{Topological modular forms and uncompactified heterotic theories}
\label{app:tmf}

We here quickly review some relevant information about TMFs, focusing on their relation with equivalence classes of uncompactified heterotic string theories. For details we refer to e.g. \cite{Gaiotto:2018ypj,Gaiotto:2019asa,Gaiotto:2019gef,Tachikawa:2021mvw,Tachikawa:2021mby,Tachikawa:2023nne,Tachikawa:2023lwf,Tachikawa:2024ucm,Saxena:2024eil,Kaidi:2024cbx,Tachikawa:2026top}, see \cite{tachikawa-lectures} for a review.

\subsection{General context}
\label{app:tmf-general}

A useful way of characterizing certain charges in heterotic string theories is through the topology of 2d (0,1) supersymmetric quantum field theories (SQFTs). These can be regarded as UV descriptions of the IR 2d worldsheet CFT, and their deformations by moving up and down the RG flow (in the sense of \cite{Gaiotto:2019asa}) provide a worldsheet definition of cobordism.

The mathematical counterpart of these groups is the spectrum of topological modular forms (TMF). Roughly speaking, TMF is a generalized cohomology theory whose classes encode topological information associated with elliptic curves and modular forms. The connection to 2d SQFTs arises because the partition functions and elliptic genera of the latter naturally have modular properties. The Segal-Stolz-Teichner conjecture \cite{Segal89,Segal07,Stolz:2004,Stolz:2011zj} proposes an identification
\beqa
\mathrm{SQFT}{\nu}\ \simeq\mathrm{TMF}{\nu}.
\label{st}
\eeqa
where in physics terms the degree measures the gravitational anomaly of the 2d SQF, $\nu=2(c_R-c_L)$, where $c_L,c_R$ are the left- and right-moving central charges of the IR 2d CFT. The left-hand side in \eqref{st} denotes deformation classes of (0,1) SQFTs, and the right-hand side is the corresponding homotopy group of the TMF spectrum. This identification is a conjectural framework rather than a general theorem, although substantial evidence has accumulated through explicit calculations and comparisons of invariants \cite{Gaiotto:2018ypj,Gaiotto:2019asa,Gaiotto:2019gef,Tachikawa:2021mvw,Tachikawa:2021mby,Tachikawa:2023nne,Tachikawa:2023lwf,Tachikawa:2024ucm,Saxena:2024eil,Kaidi:2024cbx,Tachikawa:2026top} (see \cite{tachikawa-lectures} for a review). Hence, we will use the physics definition and borrow the mathematical term. 

TMF classes provide a refinement of the usual classification of charges, by capturing obstructions associated with the full worldsheet theory, including information that is invisible to ordinary K-theory or to the elliptic genus. It therefore provides the natural framework for understanding the relations between different string theories explored in this work.

\subsection{TMF classes for non-tachyonic heterotic theories}
\label{app:tmf-nontachyonic}

Let us review the application of these tools to characterize the TMF classes of several heterotic strings. In the literature, they have been discussed for the non-tachyonic (both 10d and subcritical) heterotic theories \cite{Kaidi:2023tqo,Tachikawa:2024ucm,Saxena:2024eil,Tachikawa:2024ucm,Kaidi:2024cbx,Tachikawa:2026top}, as follows. Consider $\nu$ to be even, for simplicity. Then to each TMF class one can associate a weight $\nu/2$ modular form by a map
\beqa
\Phi: {\rm TMF}_\nu\rightarrow {\rm MF}_{\nu/2}
\eeqa
Under the Segal-Stolz-Teichner proposal, this map extracts the elliptic genus $Z^T_{ell}(q)$ of the 2d theory $T$ via
\beqa
\Phi([T])=\eta(q)^\nu Z^T_{ell}(q)
\eeqa
The TMF classes of heterotic theories (or linear combinations thereof) whose elliptic genera are zero can still be non-trivial and they are classified by the group
\beqa
A_n={\rm Ker} (\Phi: {\rm TMF}_\nu\rightarrow {\rm MF}_{\nu/2})
\eeqa
which is a finite Abelian group. The relevant $A_n$ groups can be found in Table 3 and 4 of \cite{Tachikawa:2023lwf}. We will specify those groups of our interest when needed.

\subsubsection{The 10d non-tachyonic heterotics}
\label{app:tmf-nontachyonic-10d}

For the particular case of the 10d heterotic theories, the internal left-moving sector is described by a chiral $(c_L,c_R)=(16,0)$ CFT, so each defines a class in TMF${}_{-32}$. For classes of zero elliptic genus, the corresponding group has been computed to be
\beqa
A_{-32}=\Z_3
\eeqa
The 10d $E_8\times E_8$ and $Spin(32)/\Z_2$ worldsheet theories have non-zero, but equal, elliptic genus. This implies they are not individually in the kernel of the above map (so that one needs more information to define their individual TMF classes). It was shown in \cite{Tachikawa:2024ucm} that the difference class $[E_8\times E_8]-[Spin(32)/\Z_2]$ is non-trivial, and hence is a generator of $A_{-32}=\Z_3$.
The 10d $SO(16)\times SO(16)$ heterotic worldsheet theory has zero elliptic genus, so it lives in the kernel, and, as shown also in \cite{Tachikawa:2024ucm}, its class $[SO(16)\times SO(16)]$ is the same generator of $A_{-32}=\Z_3$.

Therefore, at the level of TMF$_{-32}$ class we can write the relation
\beqa
[E_8\times E_8]=[Spin(32)/\Z_2]+[SO(16)\times SO(16)]
\label{tmf-junction-10d-nontachyonic}
\eeqa
This is precisely the relation realized in the construction of the junction of the three 10d non-tachyonic heterotics in \cite{Tachikawa:2026top}, reviewed in section \ref{sec:tachikawa-construction}. The $\Z_2$-based junction is actually a constructive proof of the above equivalence of TMF classes, via the explicit interpolation by deformations of the 2d SQFTs by going up and down the RG flow. As explained in \cite{Tachikawa:2026top}, the construction is general and in fact implies the equivalence of TMF$_\nu$ classes (for general degree $\nu$) of the theories $T$, $T/\Z_2$ and $(T\times q)/\Z_2$, namely
\beqa
[T]=[T/\Z_2]+[(T\times q)/\Z_2]
\label{tmf-class-relation-junction}
\eeqa
Therefore, junctions are a powerful test of the relations among the TMF classes of different heterotic theories. In section \ref{sec:tmf-10d} in the main text we exploit the explicit junctions among diverse theories to extract the TMF classes of the 10d tachyonic heterotic theories, which to our knowledge had not been computed in the literature.

\subsubsection{The non-tachyonic subcritical heterotics}
\label{app:tmf-nontachyonic-subcritical}

There is a similar analysis for the subcritical non-tachyonic heterotics. Focusing on the cases of the 9d $(E_8)_2$, the 8d $SU(16)$, and the 6d $E_7\times E_7$ theories, they were shown in \cite{Kaidi:2024cbx} to correspond to the non-trivial generators of $A_{-31}$, $A_{-30}$, $A_{-28}$, which are all equal to $\Z_2$. The argument involved realizing these non-tachyonic subcritical heterotics as the IR of the 2d SQFT describing the internal sector of a corresponding 10d supersymmetric heterotic (with gauge group $G=(E_8\times E_8)\rtimes \Z_2$ or $Spin(32)/\Z_2$) compactified on an $\IS^1$, $\IS^2$, $\IS^4$, with non-trivial $O(1)\simeq \Z_2$, $SO(2)\simeq U(1)$ or $SO(4)$ gauge bundles, respectively. This is the construction underlying the realization of non-supersymmetric branes in the 10d supersymmetric heterotics, hence the $\Z_2$-valued TMF classes of the non-tachyonic subcritical heterotics were associated to the $\Z_2$-valued charges of the corresponding branes. Similar arguments were used to extract that the 2d $SO(24)$ theory carries a non-trivial $\Z$ charge, associated to that of the 0-brane, defined in terms of an $SO(8)$ bundle over the $\IS^8$ around it.

In Section \ref{sec:heterotic-branes} in the main text we use these ideas to argue for the existence of analogous branes in the 10d non-supersymmetric heterotics, and in their subcritical versions (including the non-tachyonic ones). We also describe the matching of TMF classes of the non-tachyonic subcritical heterotic in terms of their explicit junctions, and translate that to the matching of brane charges in brane junctions.

\bibliographystyle{utphys}
\bibliography{refs.bib}

@article{Tachikawa:2021mvw,
    author = "Tachikawa, Yuji",
    title = "{Topological modular forms and the absence of a heterotic global anomaly}",
    eprint = "2103.12211",
    archivePrefix = "arXiv",
    primaryClass = "hep-th",
    doi = "10.1093/ptep/ptab060",
    journal = "PTEP",
    volume = "2022",
    number = "4",
    pages = "04A107",
    year = "2022"
}

@article{Delgado:2023uqk,
    author = "Delgado, Matilda",
    title = "{The bubble of nothing under T-duality}",
    eprint = "2312.09291",
    archivePrefix = "arXiv",
    primaryClass = "hep-th",
    reportNumber = "IFT-UAM/CSIC-23-146",
    doi = "10.1007/JHEP05(2024)333",
    journal = "JHEP",
    volume = "05",
    pages = "333",
    year = "2024"
}

@article{Tachikawa:2021mby,
    author = "Tachikawa, Yuji and Yamashita, Mayuko",
    title = "{Topological Modular Forms and the Absence of All Heterotic Global Anomalies}",
    eprint = "2108.13542",
    archivePrefix = "arXiv",
    primaryClass = "hep-th",
    doi = "10.1007/s00220-023-04761-2",
    journal = "Commun. Math. Phys.",
    volume = "402",
    number = "2",
    pages = "1585--1620",
    year = "2023",
    note = "[Erratum: Commun.Math.Phys. 402, 2131 (2023)]"
}

@article{Kaidi:2023tqo,
    author = "Kaidi, Justin and Ohmori, Kantaro and Tachikawa, Yuji and Yonekura, Kazuya",
    title = "{Nonsupersymmetric Heterotic Branes}",
    eprint = "2303.17623",
    archivePrefix = "arXiv",
    primaryClass = "hep-th",
    doi = "10.1103/PhysRevLett.131.121601",
    journal = "Phys. Rev. Lett.",
    volume = "131",
    number = "12",
    pages = "121601",
    year = "2023"
}

@article{Tachikawa:2023nne,
    author = "Tachikawa, Yuji and Yamashita, Mayuko and Yonekura, Kazuya",
    title = "{Remarks on Mod-2 Elliptic Genus}",
    eprint = "2302.07548",
    archivePrefix = "arXiv",
    primaryClass = "hep-th",
    doi = "10.1007/s00220-024-05202-4",
    journal = "Commun. Math. Phys.",
    volume = "406",
    number = "1",
    pages = "16",
    year = "2025"
}

@article{Horava:1995qa,
    author = "Horava, Petr and Witten, Edward",
    title = "{Heterotic and type I string dynamics from eleven-dimensions}",
    eprint = "hep-th/9510209",
    archivePrefix = "arXiv",
    reportNumber = "IASSNS-HEP-95-86, PUPT-1571A",
    doi = "10.1016/0550-3213(95)00621-4",
    journal = "Nucl. Phys. B",
    volume = "460",
    pages = "506--524",
    year = "1996"
}

@article{Horava:1996ma,
    author = "Horava, Petr and Witten, Edward",
    title = "{Eleven-dimensional supergravity on a manifold with boundary}",
    eprint = "hep-th/9603142",
    archivePrefix = "arXiv",
    reportNumber = "IASSNS-HEP-96-17, PUPT-1597",
    doi = "10.1016/0550-3213(96)00308-2",
    journal = "Nucl. Phys. B",
    volume = "475",
    pages = "94--114",
    year = "1996"
}

@article{Heckman:2025wqd,
    author = "Heckman, Jonathan J. and McNamara, Jacob and Parra-Martinez, Julio and Torres, Ethan",
    title = "{GSO Defects: IIA/IIB Walls and the Surprisingly Stable $\mathrm{R}7$-Brane}",
    eprint = "2507.21210",
    archivePrefix = "arXiv",
    primaryClass = "hep-th",
    reportNumber = "CERN-TH-2025-136",
    month = "7",
    year = "2025"
}

@article{Angius:2024pqk,
    author = "Angius, Roberta and Uranga, Angel Maria and Wang, Chuying",
    title = "{End of the world boundaries for chiral quantum gravity theories}",
    eprint = "2410.07322",
    archivePrefix = "arXiv",
    primaryClass = "hep-th",
    doi = "10.1007/JHEP03(2025)064",
    journal = "JHEP",
    volume = "03",
    pages = "064",
    year = "2025"
}

@article{Karch:2019lnn,
    author = "Karch, Andreas and Tong, David and Turner, Carl",
    title = "{A Web of 2d Dualities: ${\bf Z}_2$ Gauge Fields and Arf Invariants}",
    eprint = "1902.05550",
    archivePrefix = "arXiv",
    primaryClass = "hep-th",
    doi = "10.21468/SciPostPhys.7.1.007",
    journal = "SciPost Phys.",
    volume = "7",
    pages = "007",
    year = "2019"
}

@article{Hellerman:2006nx,
    author = "Hellerman, Simeon and Swanson, Ian",
    title = "{Cosmological solutions of supercritical string theory}",
    eprint = "hep-th/0611317",
    archivePrefix = "arXiv",
    doi = "10.1103/PhysRevD.77.126011",
    journal = "Phys. Rev. D",
    volume = "77",
    pages = "126011",
    year = "2008"
}

@article{Hellerman:2006hf,
    author = "Hellerman, Simeon and Swanson, Ian",
    title = "{Cosmological unification of string theories}",
    eprint = "hep-th/0612116",
    archivePrefix = "arXiv",
    doi = "10.1088/1126-6708/2008/07/022",
    journal = "JHEP",
    volume = "07",
    pages = "022",
    year = "2008"
}

@article{Hellerman:2006ff,
    author = "Hellerman, Simeon and Swanson, Ian",
    title = "{Dimension-changing exact solutions of string theory}",
    eprint = "hep-th/0612051",
    archivePrefix = "arXiv",
    doi = "10.1088/1126-6708/2007/09/096",
    journal = "JHEP",
    volume = "09",
    pages = "096",
    year = "2007"
}

@article{Hellerman:2007fc,
    author = "Hellerman, Simeon and Swanson, Ian",
    title = "{Charting the landscape of supercritical string theory}",
    eprint = "0705.0980",
    archivePrefix = "arXiv",
    primaryClass = "hep-th",
    doi = "10.1103/PhysRevLett.99.171601",
    journal = "Phys. Rev. Lett.",
    volume = "99",
    pages = "171601",
    year = "2007"
}

@article{Hellerman:2007ym,
    author = "Hellerman, Simeon and Swanson, Ian",
    title = "{Supercritical N = 2 string theory}",
    eprint = "0709.2166",
    archivePrefix = "arXiv",
    primaryClass = "hep-th",
    month = "9",
    year = "2007"
}

@article{Hellerman:2007zz,
    author = "Hellerman, Simeon and Swanson, Ian",
    title = "{A Stable vacuum of the tachyonic E(8) string}",
    eprint = "0710.1628",
    archivePrefix = "arXiv",
    primaryClass = "hep-th",
    month = "10",
    year = "2007"
}

@article{Hellerman:2008wp,
    author = "Hellerman, Simeon and Schnabl, Martin",
    title = "{Light-like tachyon condensation in Open String Field Theory}",
    eprint = "0803.1184",
    archivePrefix = "arXiv",
    primaryClass = "hep-th",
    doi = "10.1007/JHEP04(2013)005",
    journal = "JHEP",
    volume = "04",
    pages = "005",
    year = "2013"
}

@article{Hellerman:2010dv,
    author = "Hellerman, Simeon and Kleban, Matthew",
    title = "{Dynamical Cobordisms in General Relativity and String Theory}",
    eprint = "1009.3277",
    archivePrefix = "arXiv",
    primaryClass = "hep-th",
    reportNumber = "IPMU-10-0156",
    doi = "10.1007/JHEP02(2011)022",
    journal = "JHEP",
    volume = "02",
    pages = "022",
    year = "2011"
}

@article{BoyleSmith:2024qgx,
    author = "Boyle Smith, Philip and Zheng, Yunqin",
    title = "{Backfiring Bosonisation}",
    eprint = "2403.03953",
    archivePrefix = "arXiv",
    primaryClass = "hep-th",
    month = "3",
    year = "2024"
}

@article{BoyleSmith:2023xkd,
    author = "Boyle Smith, Philip and Lin, Ying-Hsuan and Tachikawa, Yuji and Zheng, Yunqin",
    title = "{Classification of chiral fermionic CFTs of central charge $\le$ 16}",
    eprint = "2303.16917",
    archivePrefix = "arXiv",
    primaryClass = "hep-th",
    doi = "10.21468/SciPostPhys.16.2.058",
    journal = "SciPost Phys.",
    volume = "16",
    number = "2",
    pages = "058",
    year = "2024"
}

@article{Garcia-Etxebarria:2015ota,
    author = "Garc{\'\i}a-Etxebarria, I{\~n}aki and Montero, Miguel and Uranga, Angel M.",
    title = "{Closed tachyon solitons in type II string theory}",
    eprint = "1505.05510",
    archivePrefix = "arXiv",
    primaryClass = "hep-th",
    reportNumber = "MPP-2015-105, IFT-UAM-CSIC-15-053, FTUAM-15-14",
    doi = "10.1002/prop.201500029",
    journal = "Fortsch. Phys.",
    volume = "63",
    pages = "571--595",
    year = "2015"
}

@article{McNamara:2019rup,
    author = "McNamara, Jacob and Vafa, Cumrun",
    title = "{Cobordism Classes and the Swampland}",
    eprint = "1909.10355",
    archivePrefix = "arXiv",
    primaryClass = "hep-th",
    month = "9",
    year = "2019"
}

@article{Kaidi:2024cbx,
    author = "Kaidi, Justin and Tachikawa, Yuji and Yonekura, Kazuya",
    title = "{On non-supersymmetric heterotic branes}",
    eprint = "2411.04344",
    archivePrefix = "arXiv",
    primaryClass = "hep-th",
    reportNumber = "TU-1248, KYUSHU-HET-294",
    doi = "10.1007/JHEP03(2025)211",
    journal = "JHEP",
    volume = "03",
    pages = "211",
    year = "2025"
}

@article{Berasaluce-Gonzalez:2013sna,
      author         = "Berasaluce-Gonz'alez, Mikel and Montero, Miguel and Retolaza, Ander and Uranga, Angel M.",
      title          = "{Discrete gauge symmetries from (closed string) tachyon
                        condensation}",
      journal        = "JHEP",
      volume         = "11",
      year           = "2013",
      pages          = "144",
      doi            = "10.1007/JHEP11(2013)144",
      eprint         = "1305.6788",
      archivePrefix  = "arXiv",
      primaryClass   = "hep-th",
      reportNumber   = "IFT-UAM-CSIC-13-063",
      SLACcitation   = "%%CITATION = ARXIV:1305.6788;%%"
}

@article{Garcia-Etxebarria:2014txa,
    author = "Garc\'\i{}a-Etxebarria, I\~naki and Montero, Miguel and Uranga, Angel",
    title = "{Heterotic NS5-branes from closed string tachyon condensation}",
    eprint = "1405.0009",
    archivePrefix = "arXiv",
    primaryClass = "hep-th",
    reportNumber = "MPP-2014-171, IFT-UAM-CSIC-14-035, FTUAM-14-15",
    doi = "10.1103/PhysRevD.90.126002",
    journal = "Phys. Rev. D",
    volume = "90",
    number = "12",
    pages = "126002",
    year = "2014"
}

@article{Angius:2022mgh,
    author = "Angius, Roberta and Delgado, Matilda and Uranga, Angel M.",
    title = "{Dynamical Cobordism and the beginning of time: supercritical strings and tachyon condensation}",
    eprint = "2207.13108",
    archivePrefix = "arXiv",
    primaryClass = "hep-th",
    doi = "10.1007/JHEP08(2022)285",
    journal = "JHEP",
    volume = "08",
    pages = "285",
    year = "2022"
}

@article{Angius:2023uqk,
    author = "Angius, Roberta and Makridou, Andriana and Uranga, Angel M.",
    title = "{Intersecting end of the world branes}",
    eprint = "2312.16286",
    archivePrefix = "arXiv",
    primaryClass = "hep-th",
    doi = "10.1007/JHEP03(2024)110",
    journal = "JHEP",
    volume = "03",
    pages = "110",
    year = "2024"
}

@article{Angius:2024zjv,
    author = "Angius, Roberta",
    title = "{End of The World brane networks for infinite distance limits in CY moduli space}",
    eprint = "2404.14486",
    archivePrefix = "arXiv",
    primaryClass = "hep-th",
    reportNumber = "IFT-UAM/CSIC-24-62",
    month = "4",
    year = "2024"
}

@article{Angius:2023xtu,
    author = "Angius, Roberta and Huertas, Jesus and Uranga, Angel M.",
    title = "{Small black hole explosions}",
    eprint = "2303.15903",
    archivePrefix = "arXiv",
    primaryClass = "hep-th",
    reportNumber = "IFT-UAM/CSIC-23-31",
    doi = "10.1007/JHEP06(2023)070",
    journal = "JHEP",
    volume = "06",
    pages = "070",
    year = "2023"
}

@article{Angius:2022aeq,
    author = "Angius, Roberta and Calder{\'o}n-Infante, Jos{\'e} and Delgado, Matilda and Huertas, Jes{\'u}s and Uranga, Angel M.",
    title = "{At the end of the world: Local Dynamical Cobordism}",
    eprint = "2203.11240",
    archivePrefix = "arXiv",
    primaryClass = "hep-th",
    reportNumber = "IFT-UAM/CSIC-22-31",
    doi = "10.1007/JHEP06(2022)142",
    journal = "JHEP",
    volume = "06",
    pages = "142",
    year = "2022"
}

@article{Buratti:2021fiv,
    author = "Buratti, Ginevra and Calder{\'o}n-Infante, Jos{\'e} and Delgado, Matilda and Uranga, Angel M.",
    title = "{Dynamical Cobordism and Swampland Distance Conjectures}",
    eprint = "2107.09098",
    archivePrefix = "arXiv",
    primaryClass = "hep-th",
    doi = "10.1007/JHEP10(2021)037",
    journal = "JHEP",
    volume = "10",
    pages = "037",
    year = "2021"
}

@article{Buratti:2021yia,
    author = "Buratti, Ginevra and Delgado, Matilda and Uranga, Angel M.",
    title = "{Dynamical tadpoles, stringy cobordism, and the SM from spontaneous compactification}",
    eprint = "2104.02091",
    archivePrefix = "arXiv",
    primaryClass = "hep-th",
    doi = "10.1007/JHEP06(2021)170",
    journal = "JHEP",
    volume = "06",
    pages = "170",
    year = "2021"
}

@article{Blumenhagen:2022mqw,
    author = "Blumenhagen, Ralph and Cribiori, Niccol\`o and Kneissl, Christian and Makridou, Andriana",
    title = "{Dynamical Cobordism of a Domain Wall and its Companion Defect 7-brane}",
    eprint = "2205.09782",
    archivePrefix = "arXiv",
    primaryClass = "hep-th",
    reportNumber = "MPP-2022-57",
    month = "5",
    year = "2022"
}

@article{Blumenhagen:2023abk,
    author = "Blumenhagen, Ralph and Kneissl, Christian and Wang, Chuying",
    title = "{Dynamical Cobordism Conjecture: Solutions for End-of-the-World Branes}",
    eprint = "2303.03423",
    archivePrefix = "arXiv",
    primaryClass = "hep-th",
    reportNumber = "MPP-2023-33",
    month = "3",
    year = "2023"
}

@article{Bergshoeff:2006bs,
    author = "Bergshoeff, Eric A. and Gibbons, Gary W. and Townsend, Paul K.",
    title = "{Open M5-branes}",
    eprint = "hep-th/0607193",
    archivePrefix = "arXiv",
    reportNumber = "DAMTP-2006-42, UG-06-06",
    doi = "10.1103/PhysRevLett.97.231601",
    journal = "Phys. Rev. Lett.",
    volume = "97",
    pages = "231601",
    year = "2006"
}

@book{Polchinski:1998rr,
    author = "Polchinski, J.",
    title = "{String theory. Vol. 2: Superstring theory and beyond}",
    doi = "10.1017/CBO9780511618123",
    isbn = "978-0-511-25228-0, 978-0-521-63304-8, 978-0-521-67228-3",
    publisher = "Cambridge University Press",
    series = "Cambridge Monographs on Mathematical Physics",
    month = "12",
    year = "2007"
}

@article{Anastasi:2026cus,
    author = "Anastasi, Edoardo and Montero, Miguel and Uranga, Angel M. and Wang, Chuying",
    title = "{What IIB looks IIA string: String Cobordisms via Non-Compact CFTs}",
    eprint = "2603.00225",
    archivePrefix = "arXiv",
    primaryClass = "hep-th",
    reportNumber = "IFT-26-016",
    month = "2",
    year = "2026"
}

@article{Torres:2026vxx,
    author = "Torres, Ethan",
    title = "{A Matrix Theory Construction of the IIA/IIB Wall}",
    eprint = "2603.02199",
    archivePrefix = "arXiv",
    primaryClass = "hep-th",
    reportNumber = "CERN-TH-2026-030",
    month = "3",
    year = "2026"
}

@article{Polchinski:1995df,
    author = "Polchinski, Joseph and Witten, Edward",
    title = "{Evidence for heterotic - type I string duality}",
    eprint = "hep-th/9510169",
    archivePrefix = "arXiv",
    reportNumber = "IASSNS-HEP-95-81, NSF-ITP-95-135",
    doi = "10.1016/0550-3213(95)00614-1",
    journal = "Nucl. Phys. B",
    volume = "460",
    pages = "525--540",
    year = "1996"
}

@article{Tachikawa:2024ucm,
    author = "Tachikawa, Yuji and Zhang, Hao Y.",
    title = "{On a $\mathbb{Z}_3$-valued discrete topological term in 10d heterotic string theories}",
    eprint = "2403.08861",
    archivePrefix = "arXiv",
    primaryClass = "hep-th",
    doi = "10.21468/SciPostPhys.17.3.077",
    journal = "SciPost Phys.",
    volume = "17",
    number = "3",
    pages = "077",
    year = "2024"
}

@article{Altavista:2026edv,
    author = "Altavista, Chiara and Anastasi, Edoardo and Angius, Roberta and Uranga, Angel M.",
    title = "{The Art of Branching: Cobordism Junctions of 10d String Theories}",
    eprint = "2603.24667",
    archivePrefix = "arXiv",
    primaryClass = "hep-th",
    month = "3",
    year = "2026"
}

@article{Tachikawa:2026top,
      title={On the trivalent junction of three non-tachyonic heterotic string theories}, 
      author={Yuji Tachikawa},
      year={2026},
      eprint={2603.28133},
      archivePrefix={arXiv},
      primaryClass={hep-th},
      url={https://arxiv.org/abs/2603.28133}, 
}

@article{Baykara:2026gem,
    author = "Baykara, Zihni Kaan and Dudas, Emilian and Vafa, Cumrun",
    title = "{M-theory on $S^1\vee S^1$ as Type 0A}",
    eprint = "2603.13468",
    archivePrefix = "arXiv",
    primaryClass = "hep-th",
    month = "3",
    year = "2026"
}

@article{Altavista:2026evd,
    author = "Altavista, Chiara and Anastasi, Edoardo and Raucci, Salvatore and Uranga, Angel M. and Wang, Chuying",
    title = "{Ho{\v{r}}ava-Witten theory on ${\mathbf{S}}^1\vee{\mathbf{S}}^1$ as type 0 orientifold}",
    eprint = "2603.25786",
    archivePrefix = "arXiv",
    primaryClass = "hep-th",
    reportNumber = "IFT-UAM/CSIC-26-39",
    month = "3",
    year = "2026"
}

@article{Baykara:2026vdc,
    author = "Baykara, Zihni Kaan and Delgado, Matilda and Dudas, Emilian and De Freitas, Hector Parra and Vafa, Cumrun",
    title = "{A Duality Web for Non-Supersymmetric Strings}",
    eprint = "2604.07433",
    archivePrefix = "arXiv",
    primaryClass = "hep-th",
    month = "4",
    year = "2026"
}

@article{Altavista:2026brr,
    author = "Altavista, Chiara and Raucci, Salvatore and Uranga, Angel M. and Wang, Chuying",
    title = "{Heterotic Ouroboros}",
    eprint = "2604.22915",
    archivePrefix = "arXiv",
    primaryClass = "hep-th",
    reportNumber = "IFT-UAM/CSIC-26-53",
    month = "4",
    year = "2026"
}

@article{Basile:2026trt,
    author = {Basile, Ivano and L{\"u}st, Dieter},
    title = "{String dualities and wedge singularities}",
    eprint = "2606.05287",
    archivePrefix = "arXiv",
    primaryClass = "hep-th",
    reportNumber = "MPP-2026-102",
    month = "6",
    year = "2026"
}

@article{Cribiori:2026kpk,
    author = "Cribiori, Niccol{\`o} and Makridou, Andriana and Raucci, Salvatore",
    title = "{Massive type 0A string theory and M-theory}",
    eprint = "2609.20919",
    archivePrefix = "arXiv",
    primaryClass = "hep-th",
    reportNumber = "IFT-UAM/CSIC-26-127",
    doi = "10.1007/JHEP11(2026)203",
    journal = "JHEP",
    volume = "11",
    pages = "203",
    year = "2026"
}

@article{Dasgupta:2026maq,
    author = "Dasgupta, Keshav and Tatar, Radu",
    title = "{Towards wedge construction of four-dimensional non-supersymmetric theories and torsion classes}",
    eprint = "2605.05333",
    archivePrefix = "arXiv",
    primaryClass = "hep-th",
    doi = "10.1007/JHEP09(2026)225",
    journal = "JHEP",
    volume = "09",
    pages = "225",
    year = "2026"
}

@article{Calderon-Infante:2026ymy,
    author = "Calder{\'o}n-Infante, Jos{\'e} and Cheng, Gongrui and Herr{\'a}ez, Alvaro and Van Riet, Thomas",
    title = "{End-of-the-World Singularities: The Good, the Bad, and the Heated-up}",
    eprint = "2603.18133",
    archivePrefix = "arXiv",
    primaryClass = "hep-th",
    month = "3",
    year = "2026"
}

@article{Makridou:2026jzy,
    author = "Makridou, Andriana and G{\'o}mez, Alejandro Javier Puga",
    title = "{Sharpened Dynamical Cobordism}",
    eprint = "2605.06793",
    archivePrefix = "arXiv",
    primaryClass = "hep-th",
    reportNumber = "IFT-UAM/CSIC-26-45",
    doi = "10.1007/JHEP12(2026)052",
    journal = "JHEP",
    volume = "12",
    pages = "052",
    year = "2026"
}

@article{Altavista:2026muc,
    author = "Altavista, Chiara and Anastasi, Edoardo and Angius, Roberta and Uranga, Angel M. and Wang, Chuying",
    title = "{The art of networking: networks of trivalent 10d heterotic junctions}",
    eprint = "2607.01321",
    archivePrefix = "arXiv",
    primaryClass = "hep-th",
    doi = "10.1007/JHEP11(2026)235",
    journal = "JHEP",
    volume = "11",
    pages = "235",
    year = "2026"
}

@article{Kaidi:2020jla,
    author = "Kaidi, Justin",
    title = "{Stable Vacua for Tachyonic Strings}",
    eprint = "2010.10521",
    archivePrefix = "arXiv",
    primaryClass = "hep-th",
    doi = "10.1103/PhysRevD.103.106026",
    journal = "Phys. Rev. D",
    volume = "103",
    number = "10",
    pages = "106026",
    year = "2021"
}

@article{McGuigan:1991qp,
    author = "McGuigan, Michael D. and Nappi, Chiara R. and Yost, Scott A.",
    title = "{Charged black holes in two-dimensional string theory}",
    eprint = "hep-th/9111038",
    archivePrefix = "arXiv",
    reportNumber = "IASSNS-HEP-91-57",
    doi = "10.1016/0550-3213(92)90039-E",
    journal = "Nucl. Phys. B",
    volume = "375",
    pages = "421--450",
    year = "1992"
}

@article{Giveon:2004zz,
    author = "Giveon, Amit and Sever, Amit",
    title = "{Strings in a 2-d extremal black hole}",
    eprint = "hep-th/0412294",
    archivePrefix = "arXiv",
    doi = "10.1088/1126-6708/2005/02/065",
    journal = "JHEP",
    volume = "02",
    pages = "065",
    year = "2005"
}

@article{Davis:2005qe,
    author = "Davis, Joshua L. and Larsen, Finn and Seiberg, Nathan",
    title = "{Heterotic strings in two dimensions and new stringy phase transitions}",
    eprint = "hep-th/0505081",
    archivePrefix = "arXiv",
    doi = "10.1088/1126-6708/2005/08/035",
    journal = "JHEP",
    volume = "08",
    pages = "035",
    year = "2005"
}

@article{Seiberg:2005nk,
    author = "Seiberg, Nathan",
    title = "{Long strings, anomaly cancellation, phase transitions, T-duality and locality in the 2-D heterotic string}",
    eprint = "hep-th/0511220",
    archivePrefix = "arXiv",
    doi = "10.1088/1126-6708/2006/01/057",
    journal = "JHEP",
    volume = "01",
    pages = "057",
    year = "2006"
}

@article{Altavista:2026aaa,
    author = "Altavista, Chiara and Anastasi, Edoardo and Angius, Roberta",
    title = "The Art of Lifting Bosonic ${\mathbb Z}_2$ symmetries into Fermionic CFTs",
    journal = "to appear",}

@article{Altavista:2026aauw,
    author = "Altavista, Chiara and Angius, Roberta and Uranga, Angel M. and Wang, Chuying",
    title = "{The Art of the Interface: Walls between 10d Heterotic Theories from Worldsheet Cobordisms}",
    journal = "to appear",
}

@article{Polchinski:2005bg,
    author = "Polchinski, Joseph",
    title = "{Open heterotic strings}",
    eprint = "hep-th/0510033",
    archivePrefix = "arXiv",
    doi = "10.1088/1126-6708/2006/09/082",
    journal = "JHEP",
    volume = "09",
    pages = "082",
    year = "2006"
}

@article{Dierigl:2026psj,
    author = "Dierigl, Markus and Ruiz, Ignacio",
    title = "{Brane networks and the cobordism conjecture}",
    eprint = "2605.18952",
    archivePrefix = "arXiv",
    primaryClass = "hep-th",
    reportNumber = "CERN-TH-2026-108",
    doi = "10.1103/dk2b-rgkf",
    journal = "Phys. Rev. D",
    volume = "114",
    number = "6",
    pages = "066012",
    year = "2026"
}

@article{Fraiman:2023cpa,
    author = "Fraiman, Bernardo and Gra{\~n}a, Mariana and Parra De Freitas, H{\'e}ctor and Sethi, Savdeep",
    title = "{Non-supersymmetric heterotic strings on a circle}",
    eprint = "2307.13745",
    archivePrefix = "arXiv",
    primaryClass = "hep-th",
    doi = "10.1007/JHEP12(2024)082",
    journal = "JHEP",
    volume = "12",
    pages = "082",
    year = "2024"
}

@article{Delgado:2026oec,
    author = "Delgado, Matilda and Englert, Corinne and Mera {\'A}lvarez, Guillermo and Velasco-Aja, Eduardo",
    title = "{Gauge It or Break It: Lectures on Global Symmetries and the Cobordism Conjecture}",
    eprint = "2610.31749",
    archivePrefix = "arXiv",
    primaryClass = "hep-th",
    reportNumber = "MPP-2026-196, IFT-UAM/CSIC-26-138",
    month = "10",
    year = "2026"
}

@article{Callan:1997kz,
    author = "Callan, Curtis G. and Maldacena, Juan Martin",
    title = "{Brane death and dynamics from the Born-Infeld action}",
    eprint = "hep-th/9708147",
    archivePrefix = "arXiv",
    reportNumber = "PUPT-1718, RU-97-68, PUPT-1718-RU-97-68",
    doi = "10.1016/S0550-3213(97)00700-1",
    journal = "Nucl. Phys. B",
    volume = "513",
    pages = "198--212",
    year = "1998"
}

@inproceedings{Klebanov:1991qa,
    author = "Klebanov, Igor R.",
    title = "{String theory in two-dimensions}",
    booktitle = "{Spring School on String Theory and Quantum Gravity}",
    eprint = "hep-th/9108019",
    archivePrefix = "arXiv",
    reportNumber = "PUPT-1271",
    month = "7",
    year = "1991"
}

@article{Nakayama:2004vk,
    author = "Nakayama, Yu",
    title = "{Liouville field theory: A Decade after the revolution}",
    eprint = "hep-th/0402009",
    archivePrefix = "arXiv",
    reportNumber = "UT-04-02",
    doi = "10.1142/S0217751X04019500",
    journal = "Int. J. Mod. Phys. A",
    volume = "19",
    pages = "2771--2930",
    year = "2004"
}

@article{Stolz:2004,
    author = "Stolz, Stephan and Teichner, Peter",
    editor = "Cambridge Univ. Press",
    title = "{What is an elliptic object?}",
   journal = "Topology, geometry and quantum field theory, London Math. Soc. Lecture Note Ser.",
    volume = "308",
    pages = "247–343",
    year = "2004"
}

@article{Stolz:2011zj,
    author = "Stolz, Stephan and Teichner, Peter",
    editor = "Sati, Hisham and Schreiber, Urs",
    title = "{Supersymmetric field theories and generalized cohomology}",
    eprint = "1108.0189",
    archivePrefix = "arXiv",
    primaryClass = "math.AT",
    pages = "279--340",
    month = "8",
    year = "2011"
}

@article{Gaiotto:2018ypj,
    author = "Gaiotto, Davide and Johnson-Freyd, Theo",
    title = "{Holomorphic SCFTs with small index}",
    eprint = "1811.00589",
    archivePrefix = "arXiv",
    primaryClass = "hep-th",
    doi = "10.4153/S0008414X2100002X",
    journal = "Can. J. Math.",
    volume = "74",
    number = "2",
    pages = "573--601",
    year = "2022"
}

@inbook{Gaiotto:2019asa,
    author = "Gaiotto, Davide and Johnson-Freyd, Theo and Witten, Edward",
    title = "{A note on some minimally supersymmetric models in two dimensions.}",
    eprint = "1902.10249",
    archivePrefix = "arXiv",
    primaryClass = "hep-th",
    year = "2021"
}

@article{Gaiotto:2019gef,
    author = "Gaiotto, Davide and Johnson-Freyd, Theo",
    title = "{Mock modularity and a secondary elliptic genus}",
    eprint = "1904.05788",
    archivePrefix = "arXiv",
    primaryClass = "hep-th",
    doi = "10.1007/JHEP08(2023)094",
    journal = "JHEP",
    volume = "08",
    pages = "094",
    year = "2023"
}

@article{Tachikawa:2023lwf,
    author = "Tachikawa, Yuji and Yamashita, Mayuko",
    title = "{Anderson duality of topological modular forms and its differential-geometric manifestations}",
    eprint = "2305.06196",
    archivePrefix = "arXiv",
    primaryClass = "math.AT",
    month = "5",
    year = "2023"
}

@article{Saxena:2024eil,
    author = "Saxena, Vivek",
    title = "{A T-duality of non-supersymmetric heterotic strings and an implication for Topological Modular Forms}",
    eprint = "2405.19409",
    archivePrefix = "arXiv",
    primaryClass = "hep-th",
    doi = "10.1007/JHEP09(2024)056",
    journal = "JHEP",
    volume = "09",
    pages = "056",
    year = "2024"
}

@misc{tachikawa-lectures,
    author = "Tachikawa, Yuji",
    title = "{TMF, SQFT and all that}",
    howpublished = "\url{https://member.ipmu.jp/yuji.tachikawa/lectures/2026-tmf/}",
     }

@article{gepner2023equivarianttopologicalmodularforms,
      title={On equivariant topological modular forms}, 
      author={Gepner, David  and  Meier, Lennart},
      year={2023},
      eprint={2004.10254},
      archivePrefix={arXiv},
      primaryClass={math.AT},
      url={https://arxiv.org/abs/2004.10254}, 
}

@article{Lin:2025hxr,
    author = "Lin, Ying-Hsuan and Tominaga, Akira and Yamashita, Mayuko",
    title = "{Genuine $C_n$-equivariant $\mathrm{TMF}$}",
    eprint = "2510.23602",
    archivePrefix = "arXiv",
    primaryClass = "math.AT",
    month = "10",
    year = "2025"
}

@incollection{Segal89,
     author = {Segal, Graeme},
     title = {Elliptic cohomology},
     booktitle = {S\'eminaire Bourbaki : volume 1987/88, expos\'es 686-699},
     series = {Ast\'erisque},
     note = {talk:695},
     pages = {187--201},
     year = {1988},
     publisher = {Soci\'et\'e math\'ematique de France},
     number = {161-162},
     mrnumber = {992209},
     zbl = {0686.55003},
     language = {en},
     url = {https://www.numdam.org/item/SB_1987-1988__30__187_0/}
}

@inbook{Segal07,
author = {Segal, Graeme},
year = {2007},
month = {03},
pages = {306-317},
title = {What is an elliptic object?},
isbn = {9780521700405},
doi = {10.1017/CBO9780511721489.016}
}

\end{document}